\pdfoutput=1
\RequirePackage{fix-cm}
\documentclass[pdflatex,sn-nature]{sn-jnl}%

\usepackage{graphicx}
\usepackage{amsmath,amssymb,amsfonts}
\usepackage{xcolor}
\usepackage{algorithm}
\usepackage{algorithmicx}
\usepackage{algpseudocode}
\usepackage{listings}

\usepackage{mathtools}
\usepackage{comment}
\usepackage{bbm}
\usepackage{cleveref}
\usepackage[T1]{fontenc}
\usepackage{booktabs}

\newcommand{\secname}[1]{``\nameref{#1}''}
\newcommand{\methref}[1]{\secname{#1} in Methods}
\newcommand{\resref}[1]{\secname{#1} in Results}

\usepackage{soul}%

\hypersetup{bookmarksdepth=subsubsection, colorlinks=true, allcolors=black}%

\graphicspath{{00_arxiv/}{./}}
\usepackage{pdfpages}
\begin{document}

\title[Foundation models for phase-field fracture]{Critical phase-field fracture dynamics learnt by fine-tuning vision transformers with crack driving forces} %

\author[1]{\fnm{Benjamin A.} \sur{Jasperson}}
\author[1]{\fnm{Lohith Saradhi} \sur{Kandukuri}}
\author[1]{\fnm{Youssef} \sur{Shoukry}}
\author[1]{\fnm{Dangli} \sur{Cao}}
\author[1]{\fnm{Jingye (Kira)} \sur{Tan}}
\author[2]{\fnm{Andreas} \sur{Robertson}}
\author[3]{\fnm{R\'emi} \sur{Dingreville}}
\author*[1]{\fnm{Krishna} \sur{Garikipati}}\email{garikipa@usc.edu}

\affil[1]{\orgdiv{Department of Aerospace and Mechanical Engineering}, \orgname{University of Southern California}, \orgaddress{
\city{Los Angeles}, \postcode{90089}, \state{CA}, \country{USA}}}
\affil[2]{\orgdiv{Center for Computing Research}, \orgname{Sandia National Laboratories}, \orgaddress{
    \city{Albuquerque}, \postcode{87123}, \state{NM}, \country{USA}}}
\affil[3]{\orgdiv{Center for Integrated Nanotechnologies}, \orgname{Sandia National Laboratories}, \orgaddress{
    \city{Albuquerque}, \postcode{87123}, \state{NM}, \country{USA}}}

\abstract{

Phase-field models resolve crack propagation, branching and merging through a crack driving force, but their coupled, nonlinear formulation is costly for high-throughput study.
We fine-tune Walrus, a 1.3-billion-parameter vision transformer pretrained on fluid-physics partial differential equations, as an autoregressive surrogate for phase-field fracture, and so reduce the rollout error substantially relative to training the same architecture from scratch. Supplying the thermodynamic crack driving force, the strain-energy history, alongside the damage field makes the predicted spatiotemporal trajectories most accurate in the early dynamics, a regime that could prove critical to fatigue inception; supplying the displacement field instead yields no gain, so the derived driving quantity is more informative than the primal field from which it follows. A latent-space analysis shows that the strain-energy history holds the rollouts closest to their teacher-forced states, and that the fine-tuned model learns phase-field fracture in its transformer blocks rather than its embedding matrices. These results suggest strategies for treating the physical fields when extending vision-transformer foundation models to the nonlinear, coupled physics of solids.
}

\maketitle

Predicting where a crack will nucleate, which path it will follow, and when it will begin to grow is central to the design of damage-tolerant materials and structures~\cite{sabet2024unveiling,zou2024hierarchical}.
Phase-field fracture has become the method of choice for such predictions: it replaces the sharp crack of Griffith's theory~\cite{griffith_phenomena_1920} with a smooth damage field $\phi$, taken here as $\phi=0$ in undamaged and $\phi=1$ in fully damaged material.
The crack evolution follows from minimizing a regularized free energy, $\Psi(\boldsymbol{u},\phi)$, with respect to the displacement $\boldsymbol{u}$ and $\phi$~\cite{francfort_revisiting_1998,bourdin_numerical_2000,bourdin_variational_2008,miehe_thermodynamically_2010}.
Crack initiation, propagation, branching and merging emerge from a single set of partial differential equations (PDEs), without the crack-tracking machinery of discontinuity-resolving methods \cite{armero1996analysis,garikipati2000variational,zi2003new,song2008comparative,rudraraju2012predictions}.

Since the variational reformulation of Griffith's theory by Francfort and Marigo \cite{francfort_revisiting_1998} and its regularized numerical implementation by Bourdin, Francfort and Marigo \cite{bourdin_numerical_2000}, the approach has matured into a broad family of models that shares its roots with phase-field descriptions of microstructure evolution \cite{chen2002phase,kuhn_phase_2008}.
Key developments include tension--compression splits of the strain energy \cite{amor_regularized_2009}, thermodynamically consistent formulations with robust staggered solvers and multi-physics couplings \cite{miehe_phase_2010,miehe_phase_2015}, and alternate degradation functions that control the material response before crack nucleation and propagation \cite{kuhn_degradation_2015,sargado_highaccuracy_2018}. 
A variety of forms has been proposed for the damage-dependent fracture energy \cite{pham_gradient_2011,ambrosio_approximation_1990,wu_unified_2017,bourdin_variational_2008}, extending the framework to mixed fracture modes \cite{freddi_regularized_2010}, brittle and quasi-brittle failure within a unified theory \cite{wu_unified_2017}, and cohesive fracture \cite{suh_phase_2020}.
Phase-field fracture is also closely related to gradient-enhanced continuum damage models \cite{deborst_gradient_2016}, whose numerical treatment has required specialized finite element methods \cite{wells2004discontinuous,molari2006discontinuous}.
Comprehensive reviews of these formulations, their numerical implementation and their comparison with alternative fracture models are available \cite{ambati_review_2015,wu_phasefield_2020,diehl_comparative_2022}.

The same features that make phase-field fracture robust also make it expensive.
The displacement and damage fields are two-way coupled: damage degrades the elastic strain energy, which, redefined as an irreversible history-dependent field, drives further damage.
The underlying free energy density is non-convex even if the formulation is based on linearized elasticity, so monolithic solvers lose convergence guarantees.
Staggered schemes, though robust, converge slowly \cite{miehe_phase_2010,svolos_convexity_2023}.
The diffuse crack must also be resolved on a mesh finer than the regularization length.
When solutions are needed repeatedly---across loads, geometries and initial crack configurations, as in materials design, inverse problems or uncertainty quantification---this cost becomes prohibitive and motivates machine-learned surrogates.

Surrogates for phase-field fracture have followed three broad strategies, distinguished by the learning target.
In the first, a network represents the solution fields and is trained by minimizing the phase-field free energy directly \cite{samaniego2020energy}, in the spirit of physics-informed neural networks \cite{raissi2019physics,karniadakis2021physics}.
For example, Goswami and co-workers~\cite{goswami2020transfer} adopted this approach for phase-field fracture, using the regularized free energy as the loss and exploiting transfer learning to move between successive load steps with computational efficiency.
In the second, the network learns the solution operator, mapping loads, geometries or initial cracks to the resulting crack field.
Deep operator networks \cite{lu2021learning} and Fourier neural operators \cite{li2021fourier} fall in this class, as does the variational DeepONet for crack paths in quasi-brittle solids \cite{goswami2022variational}.
By learning maps between function spaces, such operator networks generalize across initial and boundary value problems with resolution independence \cite{shih2025transformers}.
In a related approach that treats coefficients, boundary conditions and geometry as inputs, Zhang and Garikipati \cite{zhang2023labelfree} trained convolutional encoder--decoder solvers on the weak-form residual of the governing PDEs of steady-state diffusion and of linear and nonlinear elasticity, without labelled field data; these solvers generalize across hundreds of thousands of coefficients, boundary conditions and polygonal geometries, with some capacity for extrapolation beyond the training regime.
In the third, the network represents the free-energy landscape over a reduced set of descriptors, so that equilibrium configurations are found by optimization rather than time integration \cite{teichert2019machine,garikipati2024surrogate}. 
Each of these surrogates, however, is trained for a single PDE system, and in many cases, for a narrow family of boundary value problems.

A distinct strategy seeks generality across PDEs themselves, following the pretraining-then-adaptation paradigm of language and vision: foundation models are pretrained on trajectories from many physical systems and then fine-tuned, with limited data, to systems absent from pretraining.
Multiple Physics Pretraining~\cite{mccabe2024mpp} showed that a single transformer trained on heterogeneous PDEs can match task-specific baselines and transfer to unseen physics.
Walrus \cite{mccabe2025walrus} extends this idea to a cross-domain foundation model for continuum dynamics, pretrained on nineteen systems of PDEs spanning astrophysics, geoscience, rheology, plasma physics, acoustics and classical fluids, with novel contributions to improving forecast stability and to the treatment of varying resolutions and dimensionalities.
Its representations have been shown to transfer even to regimes of physics that are difficult to attain in the laboratory, and lie beyond the pretraining distribution \cite{mukhopadhyay2026emergent}.
A growing family of foundation models shares this character, differing in architecture and how the governing equation is presented to the model: autoregressive transformers over tokenized fields \cite{nguyen2025physix}, adaptive multiscale tokenizations~\cite{zhang2024matey}, computational-graph encodings of the PDE form~\cite{ye2025pdeformer2}, diffusion-transformer backbones~\cite{holzschuh2025pdetransformer}, and factorized attention for scalability to high dimension~\cite{li2023factformer}.
In the geophysical setting, the same paradigm has produced foundation models for weather and climate~\cite{nguyen2023climax} and for Earth systems at large~\cite{bodnar2025aurora}.

Almost all of the above examples of foundation models as PDE solvers concern fluids, transport and geophysical flows.
Solid mechanics---elasticity, plasticity, damage and fracture---has received far less attention, despite sharing the same conservation laws. 
In part, this gap may be traced to the more complex kinematics and constitutive structure of solid mechanics---geometric and material nonlinearities, internal variables with rate laws, hereditary integrals and unilateral constraints, all of which appear in phase-field fracture.
Separately and together, these features introduce model heterogeneity, stiff dynamics and spatiotemporal field structure that render solid-mechanics problems less amenable to some surrogate approaches.
Additionally, field data is expensive to generate for problems of plasticity, damage, phase transformations and fracture.
The few exceptions include codomain attention neural operators for fluid--structure interaction~\cite{rahman2024codano}, the attention-based FieldPerceiver for stress fields and crack geometry~\cite{buehler2022fieldperceiver}, and, most directly relevant here, the fracture foundation model of Marcato et al.~\cite{marcato2025fracture}, which fine-tunes across simulators and materials from as little as a single sample.
That model, like most fracture surrogates, is trained and evaluated on the damage field alone.

Four questions therefore remain open.
First, \emph{does pretraining on fluid dynamics help a foundation model learn fracture?}
A central tenet of foundation models is that pretraining on many physical systems transfers to physics absent from pretraining.
Whether this holds for fracture, whose governing equations appear nowhere in the pretraining data, can be tested directly by comparing fine-tuning with training the same architecture from scratch.
Second, \emph{what physics must the fine-tuned surrogate see, and what aspect of the dynamics does it drive?}
Damage evolution in phase-field fracture is driven by the elastic fields, specifically by the crack driving force in the form of strain-energy history, yet these fields are hidden when a model is trained on damage alone.
Whether supplying them improves any aspect of the spatiotemporal prediction, and whether the primal displacement field or the thermodynamically derived crack driving force is the better input, has not been tested to our knowledge.
Third, \emph{does the latent space harbor further insight?}
The models construct linear embeddings of the input fields followed by nonlinear spatiotemporal attention in transformer blocks. Whether the coupled physics disentangle in the latent space to the benefit of interpretability is a topical question for such large models.
Fourth, \emph{how should fracture surrogates be evaluated?}
Field-averaged measures such as the mean absolute error weight all regions equally and are insensitive to the two quantities that matter most in practice: the crack path and the instant at which propagation begins.

In this paper, we address these questions by fine-tuning Walrus \cite{mccabe2025walrus}, pretrained primarily on fluid and continuum-transport physics, as an autoregressive surrogate for phase-field fracture, and compare it with the same architecture trained from scratch.
Starting from the open dataset of Hill et al.\ \cite{hillMaterialFracturingFailure2025, ryleyg.hillMaterial_fracturing}, we reconstruct the elastic fields consistent with each damage trajectory and fine-tune three models that differ only in their input channels: damage alone ($M_\phi$), damage with displacement ($M_{\phi\boldsymbol{u}}$), and damage with the strain-energy history that drives cracking ($M_{\phi\mathcal{H}}$).
Each is trained both on full trajectories, which include the transition to propagation, and on trajectories pruned to begin at the onset of crack growth.
To evaluate them, we introduce two fracture-specific metrics, the crack path error (CPE) and the propagation instant error (PIE).
We examine the models' latent representations for insight into the encoding of the added physics, and how it affects the stability of long rollouts.

Our results support four conclusions:
(\romannumeral 1\relax) A foundation model pretrained primarily on fluid physics can be fine-tuned to predict crack evolution in solids; the same architecture trained from scratch has 13--25\% higher rollout error, indicating that its pretrained representations transfer to physics absent from pretraining.
(\romannumeral 2\relax) On full trajectories, supplying the strain-energy history---the thermodynamic driving force for fracture---reduces the rollout error relative to predictions from the damage field alone, and does so by resolving the spatial detail during the early stages of crack propagation, a regime that could be critical to fatigue inception under dynamic loading. Furnishing the displacement field instead does not improve on the damage-only prediction: the driving quantity is more effective than the primal field from which it is derived. When training is restricted to the propagation stage, the advantage of the history field disappears and the damage-only model is the most accurate, suggesting that, for the cases explored here, the history field helps through the loading history it accumulates before propagation, which the pruned sequences do not contain.
(\romannumeral 3\relax) In latent space, the history field keeps autoregressive rollouts closest to their teacher-forced counterparts: it drifts less than the damage-only model on 86 and less than the displacement model on 92 out of 100 validation trajectories, the clearest statistical separation between the field sets, while the displacement field does not reduce the drift. (\romannumeral 4\relax) The crack path error discriminates the spatiotemporal detail of phase-field fracture solutions, beyond the global pattern of the crack network alone.
Together, these findings suggest strategies for treating the physical fields when adapting foundation models to fracture and, more broadly, to the nonlinear, coupled problems of solid mechanics.

\section*{Results}\label{sec:results}

\subsection*{Preliminaries}
\label{sec:setup}
 
For our evaluation, we train the Walrus architecture, a vision transformer for spatiotemporal fields (see \methref{sec:walrus}), on phase-field fracture. %
The data are 1000 phase-field fracture trajectories from the dataset of Hill et al.~\cite{hillMaterialFracturingFailure2025}, of which 100 are held out for validation and autoregressive rollout. 
Each trajectory begins from a random network of initial cracks in a square domain under uniaxial tension and records the evolution of the damage field, $0\le\phi(\boldsymbol{x},t)\le 1$, at points $\boldsymbol{x} \in \mathbb{R}^2$ up to failure; the elastic fields that drive this evolution are reconstructed for every frame (see \methref{sec:fracture_data}).

The study isolates four factors: pretrained knowledge and its influence, the physics supplied to the model, the temporal content of the training data, and the metrics by which the predictions are evaluated.
Three field sets fix the physics: the input to $M_\phi$ is the damage field alone ($\phi$); $M_{\phi\boldsymbol{u}}$ adds the two displacement components ($\boldsymbol{u}\in\mathbb{R}^2$) in three channels ($\phi$, $u_1$, $u_2$), the primal unknowns of elasticity; and $M_{\phi\mathcal{H}}$ adds the strain-energy history $\mathcal{H}\in \mathbb{R}_{\ge 0}$, the thermodynamic driving force for damage, in two channels ($\phi$, $\mathcal{H}$). Two sequence types fix the temporal content, both derived from the full trajectories: full-sequence models see entire trajectories, including the quiescent loading stage and the transition to propagation, while pruned-sequence models see only the trajectory from the onset of propagation. Crossing the three field sets with the two sequence types gives six configurations. 

\begin{figure}
    \centering
    \includegraphics[width=1.0\linewidth]{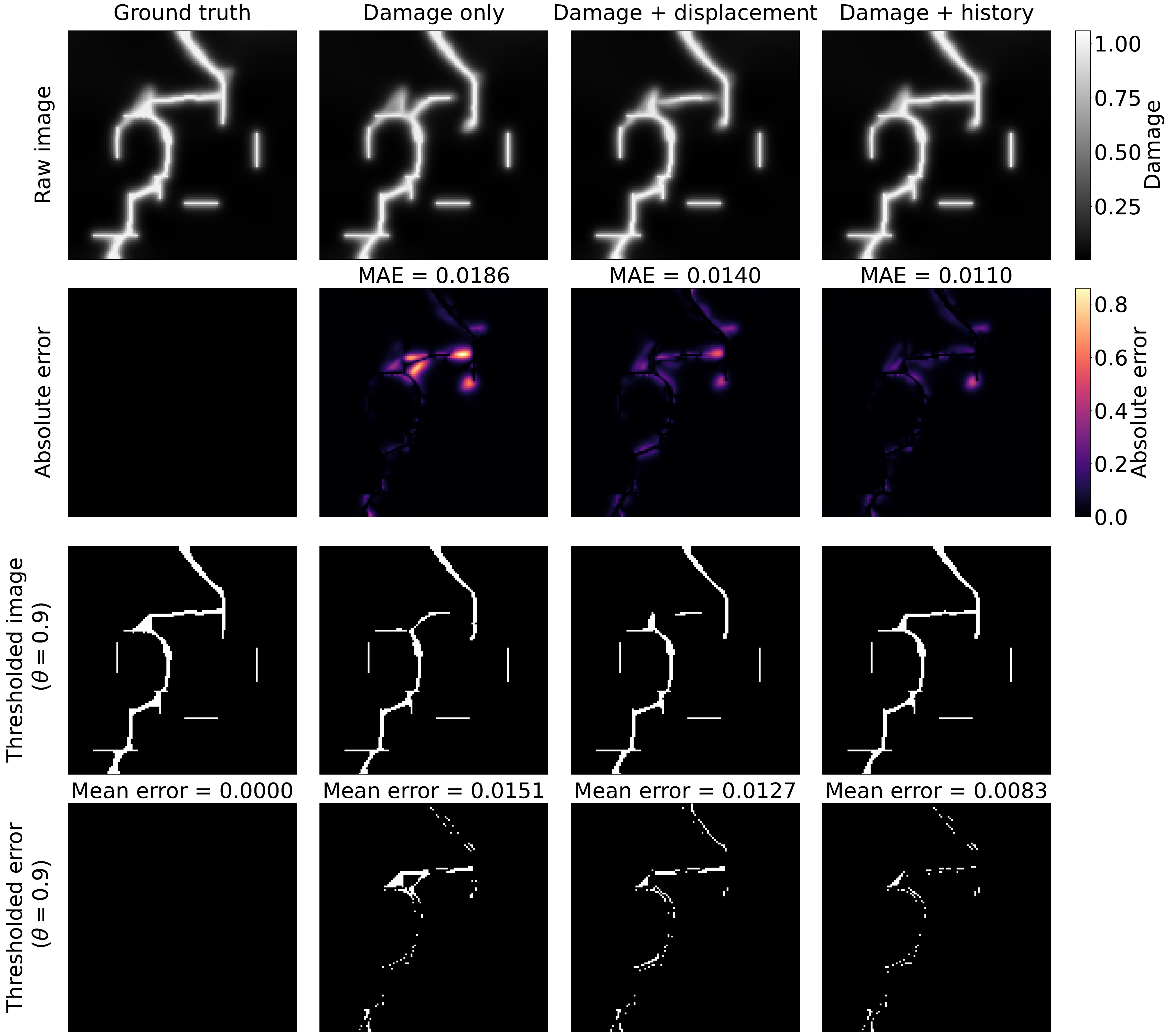}
    \caption{\textbf{Final-frame damage fields predicted by the three field sets.} Columns show the ground truth and the predictions of the full-sequence damage-only ($M_\phi$), damage-and-displacement ($M_{\phi\boldsymbol{u}}$), and damage-and-history ($M_{\phi \mathcal{H}}$) models for one illustrative held-out trajectory (one rollout). Rows show, from top to bottom, the continuous damage field, its absolute error against the ground truth (mean absolute error above each panel), the field binarized at $\theta=0.9$, and the error of the binarized field (crack path error above each panel). For this trajectory the multi-field models, and $M_{\phi \mathcal{H}}$ in particular, have the lower error; over all held-out trajectories the differences between the field sets are smaller (Table~\ref{tab:paired_stats}).}
    \label{fig:final_frame_comparison}
\end{figure}

For each model, we report the absolute error of the damage field predicted by autoregressive rollout, the crack path obtained by binarizing the field at a threshold $\theta$ ($\theta = 0.9$ in Fig.~\ref{fig:final_frame_comparison}; see \methref{sec:cpe}), and the error of that crack path against the ground truth.
Fig.~\ref{fig:final_frame_comparison} illustrates these predictions for one held-out trajectory.
The CPE is evaluated at three binarization thresholds, $\theta\in\{0.6, 0.9, 0.95\}$, with higher thresholds retaining only the regions the model predicts as approaching the fully cracked state.
The propagation instant error (PIE) counts how many time steps early or late a model predicts the onset of crack growth. It fixes when a loaded component would begin to fail, independently of how accurately the subsequent crack path is drawn, and is therefore an important quantity of interest in design or monitoring.

\subsection*{Fine-tuning outperforms training from scratch}
\label{sec:pretrainedsurrogate}
\label{sec:learningdynamics}
\begin{figure}[t!]
\centering
\includegraphics[width=1.0\textwidth]{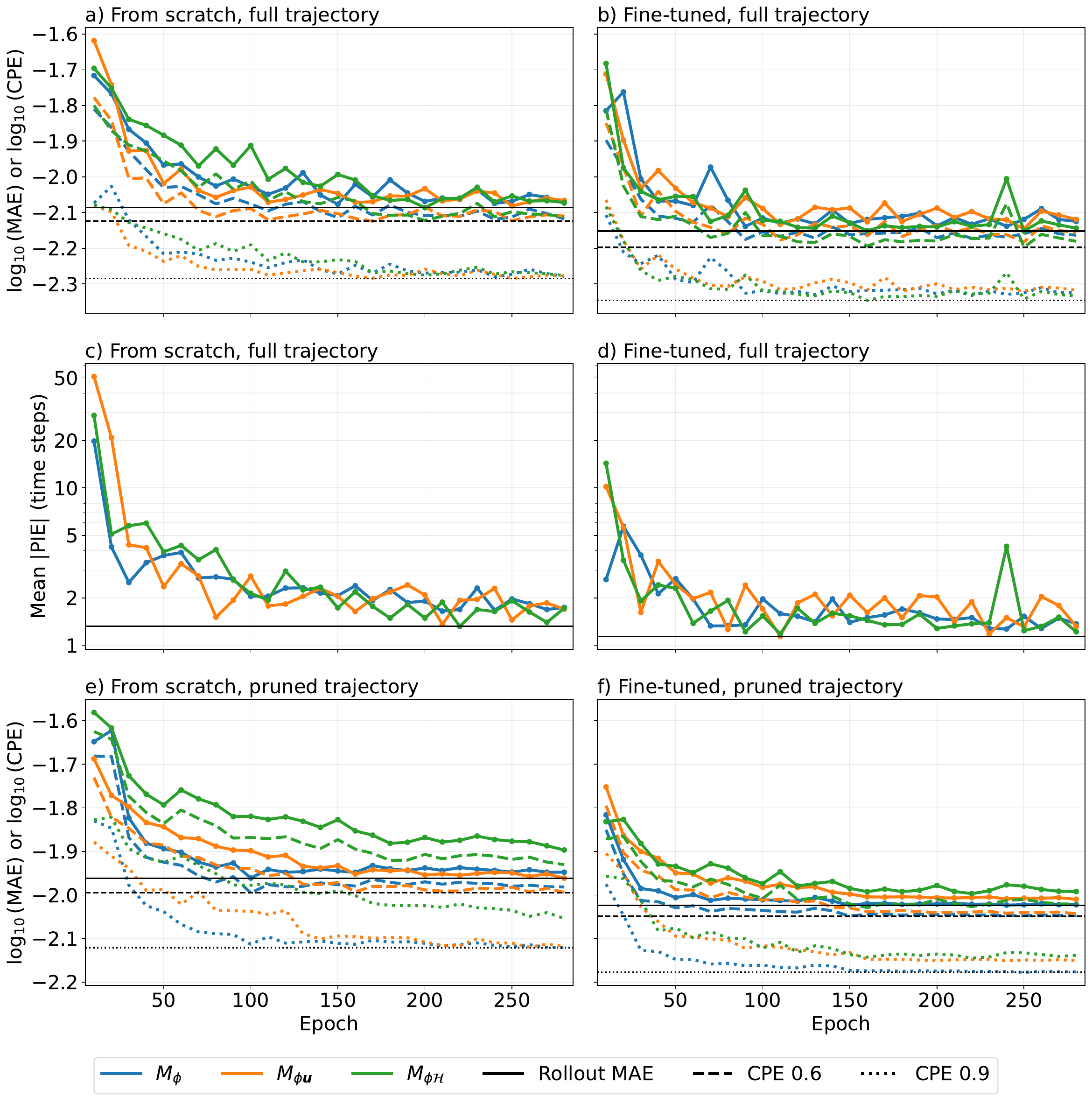}
\caption{
\textbf{Autoregressive rollout errors against training epoch, for models trained from scratch and fine-tuned from the pretrained checkpoint.}
Left column: trained from scratch; right column: fine-tuned.
a,b) Rollout MAE of the damage field (solid) and crack path error at thresholds $0.6$ (dashed) and $0.9$ (dotted), logarithmic scale, on full sequences.
c,d) Mean $|PIE|$ on full sequences (logarithmic scale).
e,f) As a,b, on pruned sequences.
In each panel, thin black horizontal lines mark the lowest value of each group (MAE, CPE $0.6$, and CPE $0.9$ in a,b,e,f, in the matching line style; $|PIE|$ in c,d) over all field sets and epochs.
Each point, every 10 epochs, is the mean over the 100 held-out trajectories of one rollout per trajectory; the epoch-280 values therefore differ slightly from Table~\ref{tab:paired_stats} and Supplementary Table~3, where three-rollout means are reported.
Color denotes the field set: damage only ($M_\phi$), damage and displacement ($M_{\phi\boldsymbol{u}}$), and damage and history ($M_{\phi\mathcal{H}}$).
The training loss and single-step validation MAE appear in Supplementary Fig.~2.}
\label{fig:tl-pruned-full}
\end{figure}

As Fig.~\ref{fig:tl-pruned-full} shows, training the Walrus architecture from scratch using random weight initializations results in higher errors (Fig.~\ref{fig:tl-pruned-full}a, \ref{fig:tl-pruned-full}c, respectively for MAE/CPE and PIE)  than fine-tuning the pretrained Walrus checkpoint~\cite{mccabe2024mpp,mccabe2025walrus} (Fig.~\ref{fig:tl-pruned-full}b, \ref{fig:tl-pruned-full}d, respectively for MAE/CPE and PIE) with the same data, optimizer settings and number of epochs (see \methref{sec:vit_surrogate}).
At epoch 280, the all-frame damage MAE of the from-scratch full-sequence models is 13--25\% higher than that of the fine-tuned full-sequence models, depending on the field set (Supplementary Table~1; Supplementary Note~1).
The fine-tuned models are also more accurate on most held-out trajectories, on the CPE at all thresholds $\theta \in \{0.6,0.9\}$ and the PIE.
Fine-tuning the pretrained checkpoint lowers the error of $M_\phi$ and $M_{\phi\boldsymbol{u}}$ by a similar amount, and that of $M_{\phi\mathcal{H}}$ by more. Comparisons of pruned from-scratch and fine-tuned model MAE/CPE show analogous trends (Fig.~\ref{fig:tl-pruned-full}e, \ref{fig:tl-pruned-full}f, respectively).

The fine-tuning advantage holds for models trained to different epochs.
For $M_\phi,\, M_{\phi\boldsymbol{u}},\,M_{\phi\mathcal{H}}$, the rollout MAE and CPE fall steeply over roughly the first 50 epochs and then fluctuate about a plateau, without a systematic rise at later epochs.
The from-scratch models follow the same pattern but level off at a higher error (Fig.~\ref{fig:tl-pruned-full}a,c,e versus b,d,f).
On full sequences, the three field sets' errors track together across training epochs.
Further analysis shows that the fine-tuned $M_\phi$ model reaches the epoch-280 error of its from-scratch counterpart after about 90 epochs, although with a wide confidence interval (80--270 epochs; Supplementary Fig.~1).

The above results for all six fine-tuned models are driven by stable training, with the loss steadily decreasing over the 280 epochs (Supplementary Fig.~2). The single-step validation error, in which every prediction is made from ground-truth frames (see \methref{sec:rollout}), behaves differently.
It levels off within the first 50 to 100 epochs while the training loss continues to fall (Supplementary Fig.~2), and the rankings it yields do not extend to the rollouts: on pruned sequences $M_{\phi\mathcal{H}}$ has the lowest single-step error but the highest all-frame rollout error (Supplementary Table~4).
We therefore compare models by their rollouts throughout.

\subsection*{The history field lowers rollout error early in propagation}
\label{sec:finalframeresults}

\begin{figure}[ht!]
\centering
\includegraphics[width=1.0\textwidth]{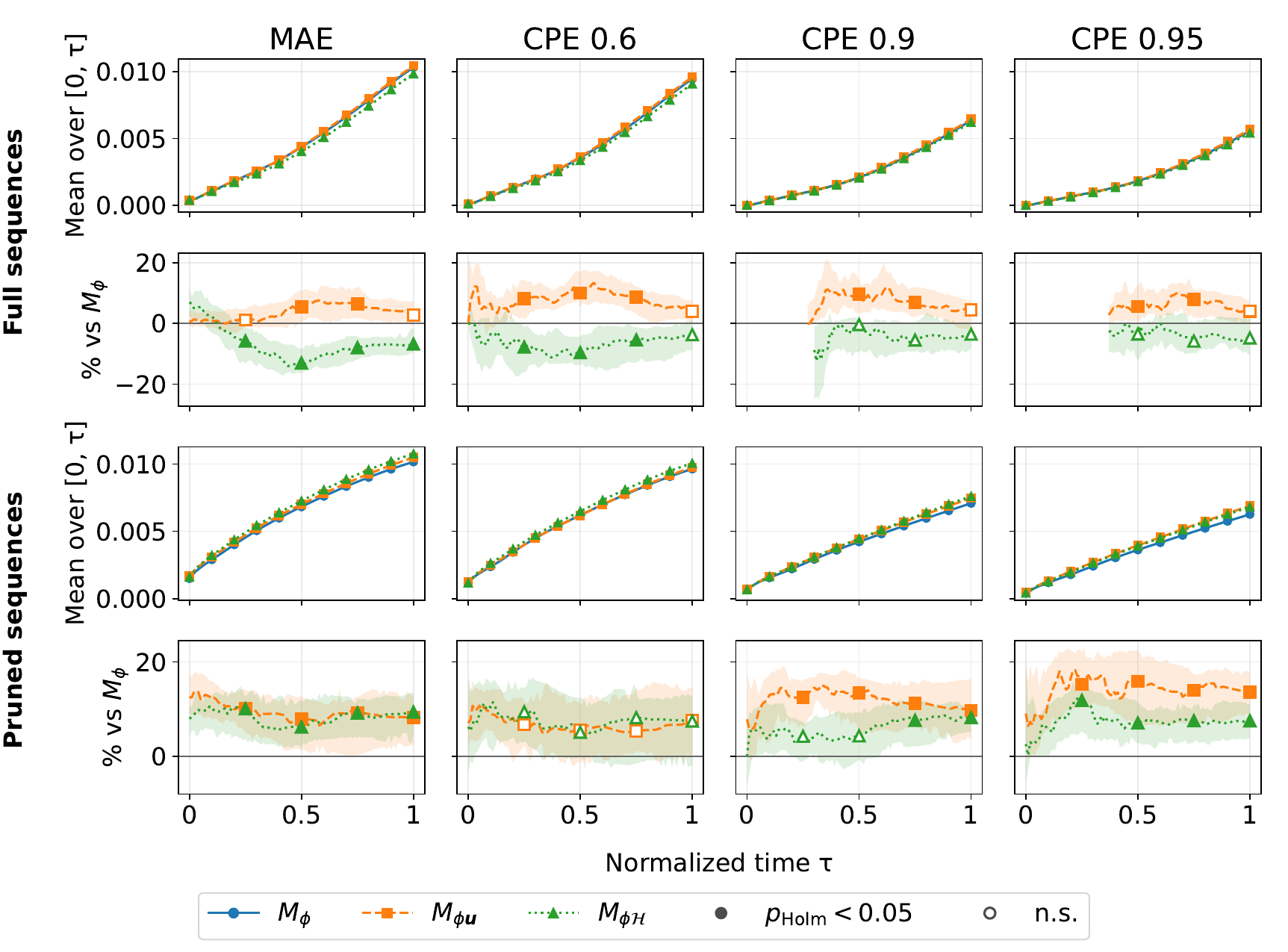}
\caption{\textbf{Cumulative rollout error against normalized time.} Error averaged from the onset of propagation up to each normalized time $\tau$. Columns: damage MAE and CPE at $\theta = 0.6$, $0.9$ and $0.95$. Rows: full sequences, mean error (first) and median per-trajectory change relative to $M_\phi$ (second); pruned sequences, the same (third and fourth). Each row shares its vertical axis. Per-trajectory errors are the means over three rollouts; shaded bands are 95\% bootstrap confidence intervals of the median change, drawn where at least 50 trajectories have a nonzero error, so the relative curves of the high-threshold CPE begin later. Markers at $\tau = 0.25$, $0.5$, $0.75$ and $1$ show the paired tests against $M_\phi$; filled markers indicate statistical significance $p_{\text{Holm}} < 0.05$. Each model has its own color, marker and line style. The instantaneous error at each $\tau$  is shown in Supplementary Fig.~3.}
\label{fig:time-cumulative}
\end{figure}

We study the effect of adding the physics of elasticity, in $M_{\phi\boldsymbol{u}}$ and $M_{\phi\mathcal{H}}$, against the hidden-physics baseline $M_\phi$. We compare errors averaged over the normalized-time intervals $\tau \in (0,0.25),\,(0,0.5),\,(0,0.75),\,(0,1)$, with $\tau = 0$ at the ground-truth onset of propagation and $\tau = 1$ at the final frame, which tests each model's fidelity from the early dynamics through the whole trajectory (Fig.~\ref{fig:time-cumulative}). Model $M_{\phi\boldsymbol{u}}$ has larger MAE and CPE at every threshold than $M_\phi$, but supplying the history directly reverses this in the $M_{\phi\mathcal{H}}$ versus $M_\phi$ comparison. The reversal is statistically significant for the MAE across all intervals and for the CPE at $\theta = 0.6$ in the first three, so the $M_{\phi\mathcal{H}}$ rollouts of the spatiotemporal field and the crack path are most accurate at early times. The loss of significance at higher thresholds $\theta \ge 0.9$ shows that $M_\phi$ tracks the fully cracked path nearly as well as $M_{\phi\mathcal{H}}$ but fails to resolve the detailed spatial distribution of $\phi$, including its lower values $\phi \le 0.6$. This establishes the difference between resolving the physics in the spatiotemporal $\phi$ field and representing only the crack path as a pattern match to $\phi \to 1.0$.

On pruned sequences, $M_\phi$ outperforms $M_{\phi\boldsymbol{u}}$ and $M_{\phi\mathcal{H}}$---a result whose significance holds in the MAE at all intervals and grows in the CPE for $\theta > 0.6$. The instantaneous pairwise comparisons at the same metrics and intervals are in Supplementary Fig.~3.

\begin{table}[h]
\centering
\footnotesize
\setlength{\tabcolsep}{2pt}
\caption{\textbf{Paired comparisons of rollout error between the full-sequence field sets, over all frames and over the course of propagation.} Each multi-field model ($B$) is compared with the damage-only model ($A = M_\phi$) over $n = 100$ paired trajectories; each per-trajectory error is the mean over three rollouts. ``All'' rows average the error over the predicted frames of a rollout; $\tau$ rows give the error averaged from the ground-truth onset of propagation ($\tau = 0$) up to normalized time $\tau$, where $\tau = 1$ is the final frame (Fig.~\ref{fig:time-cumulative}). Means are averages over trajectories with equal weight. ``$B$/$A$/tie'' counts the trajectories on which $B$ had lower error, $A$ had lower error, or the two were equal. Change is the median per-trajectory change in the error of $B$ relative to $A$ (negative: $B$ has lower error), with its 95\% bootstrap confidence interval. $p$ is the two-sided Wilcoxon signed-rank test. For the ``all'' rows, $p_{\text{Holm}}$ is Holm-corrected over the three pairs of field sets for the primary metric (all-frame MAE) and over all secondary comparisons for the CPE (see \methref{sec:stats}). The test is applied to the per-trajectory log ratio of the errors, or to their difference where an error is zero ($^{\ddagger}$; the change is then computed over the trajectories with both errors nonzero), and $p_{\text{Holm}}$ is corrected over the 12 tests (three pairs $\times$ four times) of each metric. Values of $p$ and $p_{\text{Holm}}$ below 0.05 are in bold.}
\label{tab:paired_stats}
\begin{tabular}{llcrrrrrr}
\toprule
Metric & Frames & B & Mean A & Mean B & B/A/tie & Change (95\% CI) & $p$ & $p_{\mathrm{Holm}}$ \\
\midrule
MAE & all & $M_{\phi\boldsymbol{u}}$ & 0.00753 & 0.00757 & 43/57/0 & +2.7\% (-0.5, +7.5) & 0.21 & 0.21 \\
 &  & $M_{\phi\mathcal{H}}$ & 0.00753 & 0.00724 & 60/40/0 & -6.2\% (-8.6, -1.3) & \textbf{0.019} & \textbf{0.037} \\
 & $\tau=0.25$ & $M_{\phi\boldsymbol{u}}$ & 0.00219 & 0.00216 & 44/56/0 & +1.1\% (-1.1, +4.7) & 0.5 & 0.5 \\
 &  & $M_{\phi\mathcal{H}}$ & 0.00219 & 0.00201 & 61/39/0 & -5.8\% (-13.2, -1.6) & \textbf{2.9e-04} & \textbf{0.0017} \\
 & $\tau=0.5$ & $M_{\phi\boldsymbol{u}}$ & 0.00436 & 0.00441 & 40/60/0 & +5.4\% (+0.3, +10.6) & \textbf{0.004} & \textbf{0.016} \\
 &  & $M_{\phi\mathcal{H}}$ & 0.00436 & 0.00403 & 73/27/0 & -13.1\% (-16.2, -8.0) & \textbf{1.8e-07} & \textbf{1.8e-06} \\
 & $\tau=0.75$ & $M_{\phi\boldsymbol{u}}$ & 0.00724 & 0.00737 & 37/63/0 & +6.4\% (+1.8, +11.0) & \textbf{0.0012} & \textbf{0.0061} \\
 &  & $M_{\phi\mathcal{H}}$ & 0.00724 & 0.00682 & 69/31/0 & -8.0\% (-12.0, -4.4) & \textbf{7.4e-05} & \textbf{5.2e-04} \\
 & $\tau=1$ & $M_{\phi\boldsymbol{u}}$ & 0.01034 & 0.01045 & 42/58/0 & +2.8\% (-0.7, +7.7) & 0.06 & 0.12 \\
 &  & $M_{\phi\mathcal{H}}$ & 0.01034 & 0.00986 & 60/40/0 & -6.8\% (-9.8, -2.1) & \textbf{0.0039} & \textbf{0.016} \\
\midrule
CPE 0.6 & all & $M_{\phi\boldsymbol{u}}$ & 0.00691 & 0.00696 & 39/61/0 & +3.8\% (+0.2, +7.8) & 0.14 & 1 \\
 &  & $M_{\phi\mathcal{H}}$ & 0.00691 & 0.00666 & 57/43/0 & -3.2\% (-8.5, +1.3) & 0.18 & 1 \\
 & $\tau=0.25$ & $M_{\phi\boldsymbol{u}}$ & 0.00165 & 0.00163 & 36/64/0 & +8.2\% (+1.7, +14.4) & \textbf{0.0051} & \textbf{0.026} \\
 &  & $M_{\phi\mathcal{H}}$ & 0.00165 & 0.00153 & 60/40/0 & -7.8\% (-16.3, -0.7) & \textbf{0.0013} & \textbf{0.0076} \\
 & $\tau=0.5$ & $M_{\phi\boldsymbol{u}}$ & 0.00357 & 0.00363 & 28/72/0 & +10.0\% (+5.6, +16.9) & \textbf{5.2e-07} & \textbf{5.2e-06} \\
 &  & $M_{\phi\mathcal{H}}$ & 0.00357 & 0.00336 & 65/35/0 & -9.7\% (-13.8, -4.0) & \textbf{0.0095} & \textbf{0.029} \\
 & $\tau=0.75$ & $M_{\phi\boldsymbol{u}}$ & 0.00632 & 0.00646 & 34/66/0 & +8.7\% (+3.2, +12.2) & \textbf{1.0e-04} & \textbf{7.3e-04} \\
 &  & $M_{\phi\mathcal{H}}$ & 0.00632 & 0.00604 & 62/38/0 & -5.4\% (-12.7, -1.2) & \textbf{0.0058} & \textbf{0.026} \\
 & $\tau=1$ & $M_{\phi\boldsymbol{u}}$ & 0.00948 & 0.00961 & 39/61/0 & +4.0\% (+0.3, +7.8) & \textbf{0.036} & 0.073 \\
 &  & $M_{\phi\mathcal{H}}$ & 0.00948 & 0.00910 & 58/42/0 & -3.7\% (-8.7, +0.3) & \textbf{0.044} & 0.073 \\
\midrule
CPE 0.9 & all & $M_{\phi\boldsymbol{u}}$ & 0.00476 & 0.00482 & 43/57/0 & +3.6\% (-1.7, +7.5) & 0.053 & 0.92 \\
 &  & $M_{\phi\mathcal{H}}$ & 0.00476 & 0.00466 & 60/40/0 & -3.3\% (-7.4, -0.0) & 0.18 & 1 \\
 & $\tau=0.25$ & $M_{\phi\boldsymbol{u}}$ & 0.00092 & 0.00092 & 13/19/68 & +0.0\% (+0.0, +9.3)$^{\ddagger}$ & 0.26 & 0.52 \\
 &  & $M_{\phi\mathcal{H}}$ & 0.00092 & 0.00090 & 22/12/66 & -2.9\% (-18.3, +0.0)$^{\ddagger}$ & 0.12 & 0.39 \\
 & $\tau=0.5$ & $M_{\phi\boldsymbol{u}}$ & 0.00209 & 0.00213 & 21/62/17 & +9.6\% (+3.5, +14.7)$^{\ddagger}$ & \textbf{6.5e-05} & \textbf{6.5e-04} \\
 &  & $M_{\phi\mathcal{H}}$ & 0.00209 & 0.00205 & 47/40/13 & -0.4\% (-9.5, +1.2)$^{\ddagger}$ & 0.27 & 0.52 \\
 & $\tau=0.75$ & $M_{\phi\boldsymbol{u}}$ & 0.00397 & 0.00407 & 36/64/0 & +6.9\% (+2.1, +12.1) & \textbf{2.2e-04} & \textbf{0.0018} \\
 &  & $M_{\phi\mathcal{H}}$ & 0.00397 & 0.00390 & 58/42/0 & -5.5\% (-9.4, +1.0) & 0.078 & 0.39 \\
 & $\tau=1$ & $M_{\phi\boldsymbol{u}}$ & 0.00636 & 0.00646 & 44/56/0 & +4.4\% (-1.2, +7.6) & \textbf{0.022} & 0.14 \\
 &  & $M_{\phi\mathcal{H}}$ & 0.00636 & 0.00622 & 60/40/0 & -3.6\% (-8.2, -0.0) & 0.084 & 0.39 \\
\bottomrule
\end{tabular}
\end{table}

Statistical details of these pairwise comparisons averaged over time intervals appear in Table~\ref{tab:paired_stats}. 
The all-frame and final-frame comparisons (Supplementary Table~3 and~4, respectively for full- and pruned sequences) summarize each rollout by one number.   
Comparisons of field sets are by the paired Wilcoxon signed-rank test and Holm-corrected. They apply across sequence type, metric and temporal representation (all frames, cumulative over intervals following propagation, instantaneous and final-frame).
Since at high thresholds, $\theta \ge 0.9$ the CPE is exactly zero for many trajectories at early times, the test uses the paired difference instead of the ratio. 
The trajectories are shared across times; they are not independently sampled.

We call attention to the most relevant statistical results: For full sequences, $M_{\phi\mathcal{H}}$ has 6.2\% lower MAE than $M_\phi$ over all frames, and between 5.8\% and 13.1\% lower when averaged over each time interval---with statistical significance across all these results. In CPE at $\theta = 0.6$, $M_{\phi\mathcal{H}}$ is lower by between 3.7\% and 9.7\% averaged across all time intervals. Beyond these cases, the full-sequence $M_{\phi\mathcal{H}}$ continues to outperform $M_\phi$ in MAE and CPE at $\theta \in \{0.6, 0.9, 0.95\}$, but under the threshold of statistical significance.  

The damage-only $M_\phi$ has lower MAE and CPEs than the displacement-informed $M_{\phi\boldsymbol{u}}$ for full-sequence, all-frame and final-frame results. It also outperforms both physics-enhanced models on pruned sequences across MAE and CPEs for all temporal representations (Supplementary Table~3 and~4).

The paired comparisons of this section are necessary because the differences between the field sets are small relative to the spread across trajectories.
For the full-sequence models, the interquartile ranges (IQRs) of the final-frame MAE and CPE approach coincidence for the three field sets at every threshold (Supplementary Fig.~8, left).
Every held-out trajectory is rolled out by each model, and the per-trajectory errors are compared with the Wilcoxon signed-rank test under Holm correction (see \methref{sec:stats}; paired differences in Supplementary Note~8).

\subsection*{Fine-tuning as a balance between embedding and transformer maps}
\label{sec:fine-tuning_balance}
We next ask how effectively the fine-tuned model's components---its embeddings and transformer blocks---learn the new physics beyond the pretrained representations, and how the labour divides between them.

\subsubsection*{Field embedding alone is insufficient to represent new physics}

We study whether the pretrained Walrus checkpoint already represents the physics of phase-field fracture.
Evaluated without fine-tuning, the publicly released checkpoint has an all-frame damage MAE of about 0.033 on full and 0.029 on pruned sequences for every field set, roughly four and three times that of the fine-tuned models (Supplementary Figs.~5 and~6 show the MAE and CPE growth over normalized time).
The error is the same whether the new field embeddings take the standard initialization or are copied from the fine-tuned models (Supplementary Note~5).
Learned field embeddings alone are therefore insufficient: the transformer blocks must also adapt to the new physics.

\subsubsection*{Fine-tuned model representations are learned in transformer blocks}
\begin{figure}[t!]
\centering
\includegraphics[width=1.0\linewidth]{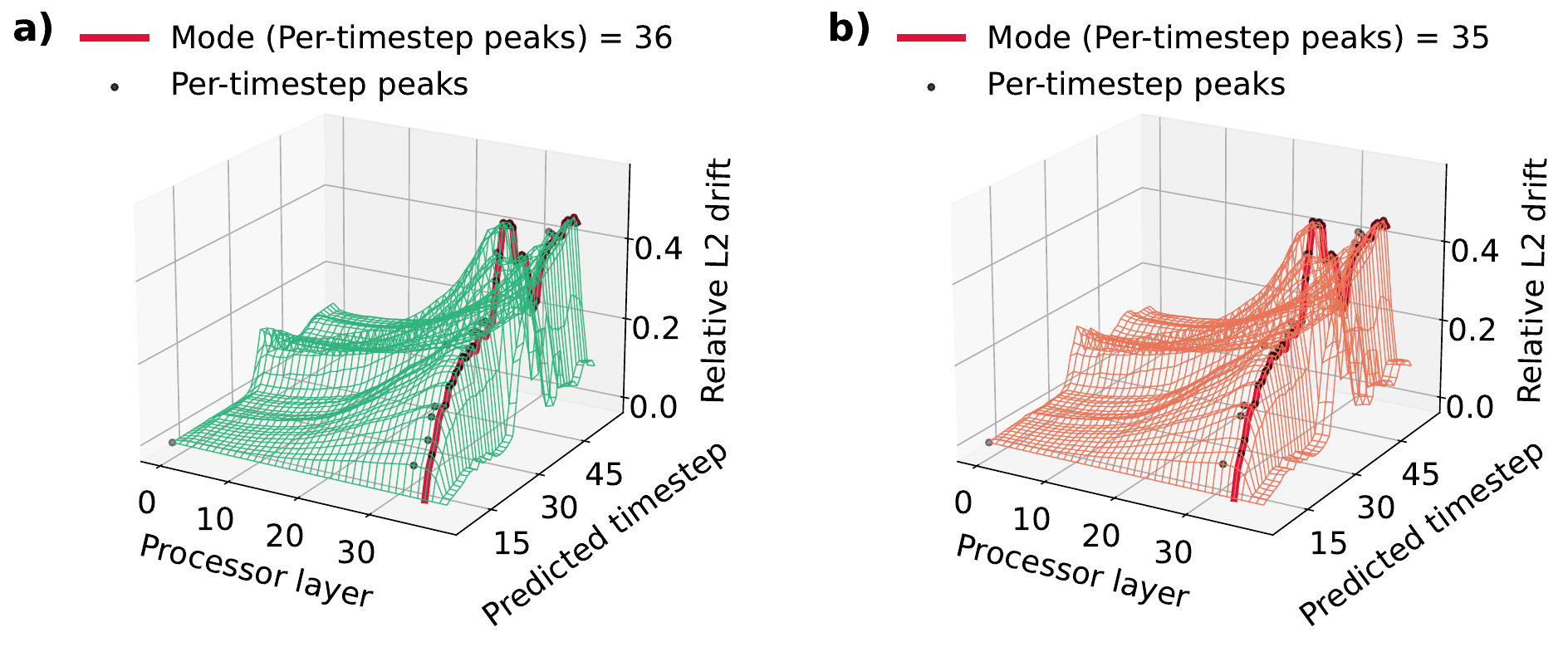}\\
\includegraphics[width=1.0\linewidth]{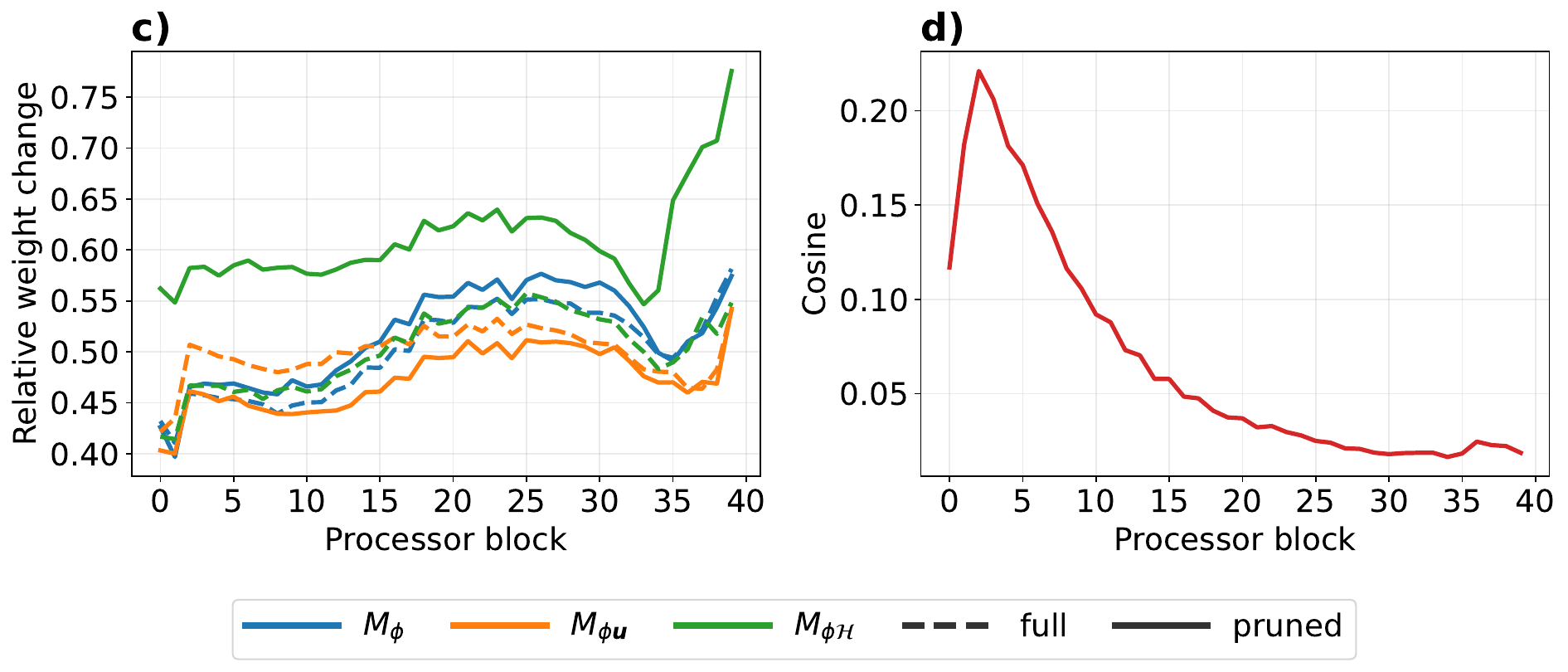}
\caption{\textbf{Latent drift and fine-tuning weight changes across processor blocks.}
Top, a), b): relative drift of the autoregressive from the teacher-forced representation for one held-out trajectory of the full-sequence $M_{\phi\mathcal{H}}$, across processor blocks and predicted timesteps, for the temporal (a, left) and spatial (b, right) attention activations (processor blocks are labelled ``processor layer'' in these two panels). Black markers denote the block with maximum drift at each timestep, and the red line follows the block in which the peak drift occurs most often (mode). c) Relative weight change from the pretrained Walrus model, $\|\Delta\|/\|W_{\mathrm{base}}\|$, per block for the six fine-tuned configurations, denoted by color (field set) and line style (sequence type). d) Cosine between the weight changes of each pair of configurations, averaged over the 15 pairs.}
\label{fig:latent-drift_block-t}
\end{figure}

We find that indeed, fine-tuning to new physics changes every block of the processor, with both the latent drift and the weight changes varying with depth (Fig.~\ref{fig:latent-drift_block-t}).
For one held-out trajectory of the full-sequence $M_{\phi\mathcal{H}}$, the drift of the autoregressive rollout from  teacher-forced activations, in which the model conditions on ground-truth frames and so accumulates no error (see \methref{sec:latent_methods}), grows with depth to a peak at blocks 35--36 and then falls across the final blocks (Fig.~\ref{fig:latent-drift_block-t}a,b).
These final blocks are also where fine-tuning changes the weights the most.
The relative weight change from the pretrained model is 0.40--0.58 per block for five of the six models, and largest at every block for the pruned-sequence $M_{\phi\mathcal{H}}$; after a dip at blocks 33--37, it rises steeply to its maximum, or close to it, at block 39 (Fig.~\ref{fig:latent-drift_block-t}c).
The changes made by the different models diverge with depth: the cosine between the weight changes of each pair of models (1 for changes in the same direction, 0 for orthogonal ones), averaged over all 15 pairs, grows over the first two blocks and then declines nearly monotonically (Fig.~\ref{fig:latent-drift_block-t}d). We thus establish that new physics is learned almost entirely in the transformer blocks rather than by field embedding.

\subsection*{The latent space disentangles trajectories by physics}
\label{sec:latent_space_analysis}

\begin{figure}
    \centering
\includegraphics[width=0.9\linewidth]{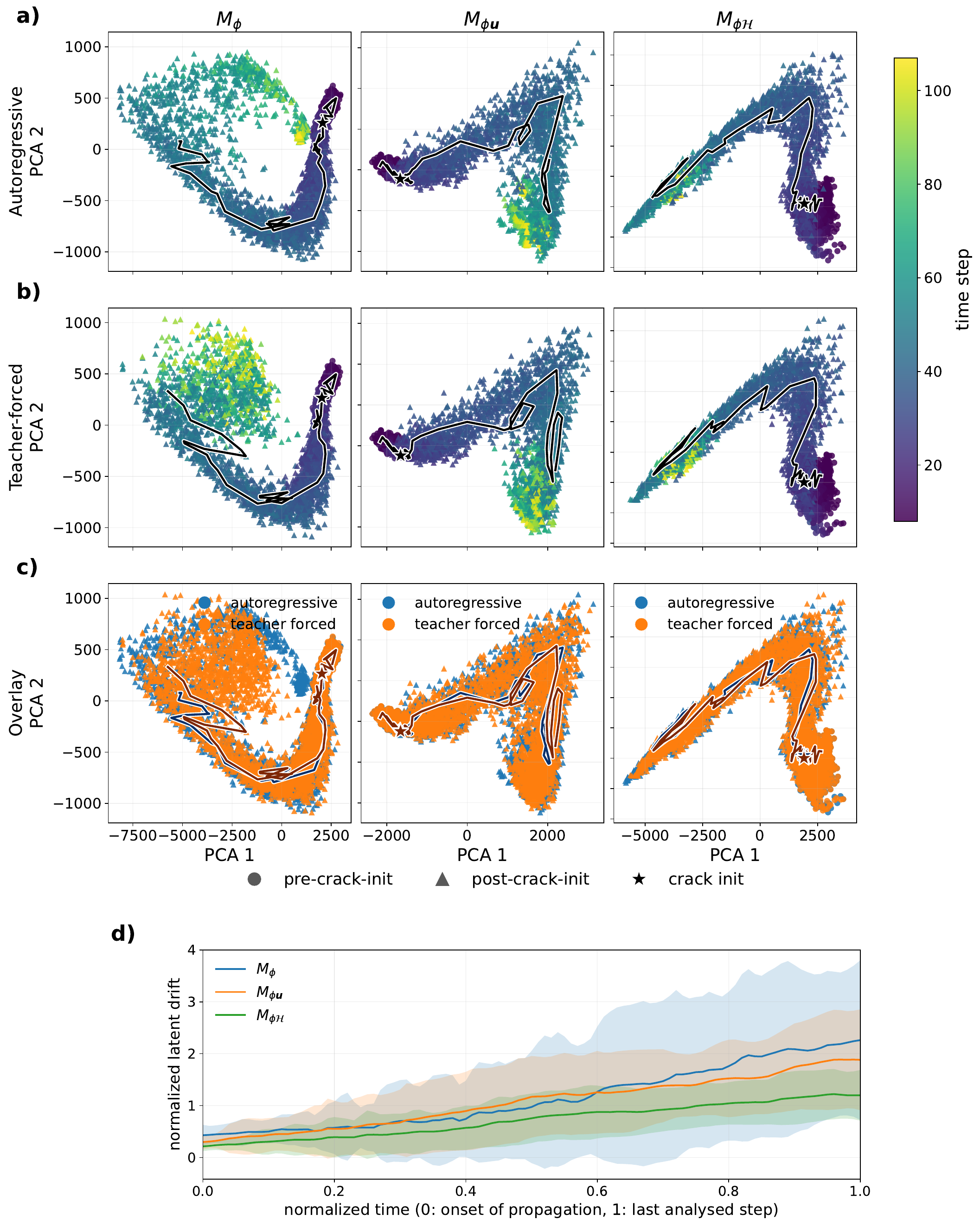}
    \caption{
        \textbf{The history field limits the drift of the latent state during rollout.}
        a)--c): latent states of the full-sequence $M_\phi$, $M_{\phi\boldsymbol{u}}$ and $M_{\phi \mathcal{H}}$ models (columns, left to right) for the 100 held-out trajectories (first 100 predicted steps, one rollout per trajectory), projected onto the first two principal components of each model's teacher-forced latent states; the projections are fitted per model, so their axes are not comparable between models.
        a) Autoregressive rollout and b) teacher forcing, colored by time step;
        c) overlay of the autoregressive (blue) and teacher-forced (orange) states.
        Circles mark states before the onset of propagation, triangles mark states after it, and stars mark the onset (``crack init'' in the legend).
        The outlined curve traces the single trajectory resolved by the processor block in Fig.~\ref{fig:latent-drift_block-t}.
        d) Normalized latent drift, the distance between the autoregressive and teacher-forced latent states, divided by the mean distance between consecutive teacher-forced latent states of that trajectory.
        Solid lines are the mean over the 100 held-out trajectories and shaded bands are $\pm 1$ standard deviation, against time normalized from the onset of propagation (0) to the last analysed step (1).}
    \label{fig:pca}
\end{figure}

To further probe the influence of fine-tuning to the physics of elasticity, we examine the model's latent states.
For each full-sequence model, we compare the latent state of the final processor block during autoregressive rollout with that under teacher forcing.
Projected onto the first two principal components of each model's teacher-forced states, the autoregressive states follow the teacher-forced ones most closely for $M_{\phi\mathcal{H}}$ (Fig.~\ref{fig:pca}a--c). In this two-dimensional slice of the latent space, $M_\phi$ demonstrates the largest drift from teacher forcing. The distance between each model's latent state of the final processor block and that under teacher forcing normalized by the mean distance between consecutive teacher-forced states (the normalized latent drift; Fig.~\ref{fig:pca}d), isolates the effect of the rollout on the internal state of the model.
Per trajectory, the $M_{\phi\mathcal{H}}$ model drifts least.
The median over trajectories of its mean drift is 0.68, against 0.96 for $M_\phi$ and 1.03 for $M_{\phi\boldsymbol{u}}$; it drifts less than either model on most trajectories, while $M_\phi$ and $M_{\phi\boldsymbol{u}}$ do not differ (Supplementary Note~6).
As with the rollout error (Fig.~\ref{fig:time-cumulative} and Supplementary Fig.~3), the separation is larger in the first half of the analysed window (the first 100 predicted steps) than in the second. The nonlinear maps into this latent space separate the models by their physics---hidden in $M_\phi$, supplied to $M_{\phi\boldsymbol{u}}$ and $M_{\phi\mathcal{H}}$---more sharply than the physical-space error trajectories of Fig.~\ref{fig:time-cumulative} and Supplementary Fig.~3.

\section*{Discussion}
\label{sec:discussion}

The Walrus vision transformer foundation model pretrained on a wide range of fluid-physics PDEs and then fine-tuned to phase-field fracture trajectories yields a family of models with lower rollout error than the same architecture trained from scratch, with random weight initialization, on the same set of trajectories; the from-scratch error is 13--25\% higher (\secname{sec:pretrainedsurrogate}, Fig.~\ref{fig:tl-pruned-full}, Supplementary Table~1). The foundation model thus learns the spatiotemporal dynamics of phase-field fracture with interpretable representations of its complexity. That this improvement holds for every physics-differentiated model---$M_\phi,\, M_{\phi\boldsymbol{u}},\, M_{\phi\mathcal{H}}$---and across the MAE, CPE and PIE metrics indicates that fine-tuning reliably learns the new physics of phase-field fracture. We note that both the gradient-flow form, Eq.~(\ref{eq:strongformdam-rate}), that the Allen-Cahn phase-field fracture equation follows and the conservation form that the equations of elasticity, Eq.~(\ref{eq:weakform_elast}), conform to are included in the pretraining, and likely support transfer learning.
This answers the first question posed in the Introduction: pretraining on fluid dynamics does help the model learn fracture, but fine-tuning is essential. Furthermore, and with possible generalization to physics beyond fracture, the linear embedding brings the representation into a space that is by itself not adequate to represent new physics (Supplementary Figs.~5 and~6). The nonlinear transformations through transformer layers are where the new physics representations are learnt during fine-tuning, and more so in their final blocks (see \secname{sec:fine-tuning_balance} and Fig.~\ref{fig:latent-drift_block-t}).

The second question concerned the inclusion of physics and the spatiotemporal dynamics it reveals. On full trajectories, supplying the maximum of the strain energy density attained over the loading history directly lowers the rollout error, whereas supplying the primal displacement field does not (\secname{sec:finalframeresults}, Fig.~\ref{fig:time-cumulative}, Supplementary Fig.~3, Table~\ref{tab:paired_stats}). We read the rollout errors of $M_\phi$ relative to $M_{\phi\boldsymbol{u}}$ and $M_{\phi \mathcal{H}}$ (Table~\ref{tab:paired_stats}) in terms of the added channels: the displacement $\boldsymbol{u} \in \mathbb{R}^2$ in $M_{\phi\boldsymbol{u}}$, and the history $\mathcal{H} \in \mathbb{R}_{\ge 0}$ in $M_{\phi \mathcal{H}}$, from which the two models learn representations of the crack driving force. As shown in \methref{sec:phase_field_fracture_theory}, $\boldsymbol{u}$ satisfies the governing PDEs of damage-degraded ($\phi$) elasticity, and $\mathcal{H}$  the running maximum in time of the strain energy density is a quadratic function of $\nabla\boldsymbol{u}$, and of $\phi$  through the degraded equilibrium elastic state that determines $\boldsymbol{u}$. We hypothesize that $M_{\phi\boldsymbol{u}}$ must learn this dependence in its latent representation, whereas $M_{\phi \mathcal{H}}$ receives the driving force $\mathcal{H}$ directly and need not infer it from the history of $\nabla\boldsymbol{u}$. 
This information proves sufficient for $M_{\phi \mathcal{H}}$ to attain lower errors than $M_\phi$ on full sequences. However, for $M_{\phi\boldsymbol{u}}$, the added learning burden, we hypothesize, leaves it with less representation capacity, and its errors are greater than the baseline $M_\phi$ model. Unlike direct numerical simulation, a surrogate admits a choice of representation for the driving physics: the primal field $\boldsymbol{u}$, the derived quantity $\mathcal{H}$, or alternatives such as strain or stress. On full sequences, as the physics would lead one to expect, the driving quantity gives the better predictions over the baseline and displacement-augmented models.

As the full-sequence results in \secname{sec:finalframeresults} show, $M_{\phi\mathcal{H}}$ outperforms the baseline $M_\phi$ in all error metrics and temporal resolutions, and with strong statistical significance during early dynamics in the MAE and CPE at lower thresholds $\theta \le 0.6$ (Fig.~\ref{fig:time-cumulative}, Supplementary Fig.~3, Table~\ref{tab:paired_stats}, Supplementary Table~3). Furnishing the driving force delivers higher accuracy early in crack propagation---a result with importance to detection of fatigue crack growth at its inception, if it extends to dynamic loading. The loss of formal statistical significance of the lower CPE of the $M_{\phi\mathcal{H}}$ over the $M_\phi$ model at higher CPE thresholds (Table~\ref{tab:paired_stats}, Supplementary Table~3) indicates that the baseline $M_\phi$ model performs closer to the level of the history-informed $M_{\phi\mathcal{H}}$ at predicting the pattern of the crack network, characterized by maximum damage $\phi\to 1$. However, it under-performs in predicting the  full spatial field, especially at lower $\phi$ values. Resolution of this physics needs the added crack driving force field in $M_{\phi\mathcal{H}}$.

Notably, on pruned sequences, the baseline $M_\phi$ model with only the damage field outperforms the physics-enriched $M_{\phi\boldsymbol{u}}$ and $M_{\phi\mathcal{H}}$ across metrics and temporal resolutions. Since every field is both input and output, $M_{\phi\boldsymbol{u}}$ and $M_{\phi\mathcal{H}}$ must also predict $\boldsymbol{u}$ or $\mathcal{H}$, and errors in these predictions are fed back during rollout. On full sequences with the driving force directly furnished, this cost is outweighed by the loading history that $\mathcal{H}$ accumulates before propagation.
Consistent with this interpretation the advantage of $M_{\phi\mathcal{H}}$ is largest early in propagation (Fig.~\ref{fig:time-cumulative}, Supplementary Fig.~3). On pruned sequences, which begin at crack propagation, that benefit is largely absent, and the added source of error favors $M_\phi$. The trade-off is therefore apparent: training on pruned sequences yields lower errors precisely because the models need not learn the onset of propagation, but those lower errors are of limited use for predicting the full phase-field fracture trajectories.

That the damage-only model can predict the onset of crack propagation at all likely depends on the fracture model behind the data. The dataset of Hill et al.~\cite{hillMaterialFracturingFailure2025} uses a quadratic smooth fracture energy (see \methref{sec:phase_field_fracture_theory}, and $f(\phi)$ in Eq. (\ref{eq:crack_energy_generalized})), which admits damage at arbitrarily low loads~\cite{svolos_convexity_2023,livingston2025inference}, so the training data carry non-vanishing damage $\phi(\boldsymbol{x},t) > 0$ in the quiescent stage, and $M_\phi$ learns the transition to propagation from this precursor field. The PIE bears this out: inferring the onset from small precursor damage, $M_\phi$ predicts it as accurately as the models that receive the elastic fields (Supplementary Table~3). Other formulations, such as the linear smooth fracture energy, give $\phi(\boldsymbol{x},t) = 0$ in the quiescent stage, a purely elastic response \cite{mandalLengthScaleMesh2019}. On such a dataset we expect the damage-only $M_\phi$ to struggle to learn the transition to propagation, while $M_{\phi\boldsymbol{u}}$ and $M_{\phi\mathcal{H}}$, carrying $\boldsymbol{u}$ and $\mathcal{H}$, would still receive a signal of the approaching onset from the elasticity solution. Future studies will test this conjecture.

Our third question asked whether the latent space held insight. For the full-sequence models, the final-block latent trajectories differ distinctly between $M_\phi,\, M_{\phi\boldsymbol{u}}$ and $M_{\phi\mathcal{H}}$ (Fig.~\ref{fig:pca}). The strain energy history field keeps the autoregressive latent trajectory closest to its teacher-forced counterpart, whereas the drift of $M_{\phi\boldsymbol{u}}$ is  similar to that of $M_\phi$.
The lower drift of $M_{\phi\mathcal{H}}$ is most pronounced in the first half of the trajectory, where its rollout error is also lowest relative to the other models. 
This is consistent with the hypothesis that having to infer the driving force from $\boldsymbol{u}$ leaves $M_{\phi\boldsymbol{u}}$ with the greater drift. Notably, Fig.~\ref{fig:pca}a--d show that the latent space displays a greater disentanglement of the three full-sequence models by the physics they represent than the physical space (first rows of Fig.~\ref{fig:time-cumulative} and Supplementary Fig.~3). Opportunities for analysis of novel physics injected into phase-field fracture models may be best realized in the latent space with its amplification of model differences.

For one arbitrarily chosen trajectory of the best-performing $M_{\phi\mathcal{H}}$, Fig.~\ref{fig:latent-drift_block-t} shows that the relative latent drift grows over the first 36 blocks and falls over the final ones, where the relative weight change also rises (panel c). These could be the most potent blocks for fine-tuning in a selective protocol. The cross-model cosine of the weight changes in panel (d) is largest in the first blocks and decreases with depth, so the changes made by the different models become increasingly dissimilar with depth. Every block, however, changes by a large fraction of its pretrained norm (Supplementary Note~4), so whether fine-tuning only some blocks would suffice---especially the final ones---remains open.

The fourth question was how fracture surrogates should be evaluated. Single-step validation error levels off and does not predict rollout accuracy (see \resref{sec:learningdynamics}), so rollout metrics are required, and they must be compared trajectory by trajectory. The differences between $M_\phi,\, M_{\phi\boldsymbol{u}}$ and $M_{\phi\mathcal{H}}$ are small against the spread across trajectories, appear in paired comparisons and, resolved in time, early in propagation. The CPE, which filters the error in the raw phase-field $\phi$ to reveal the predicted crack network, reaches a feature more directly relevant to design against failure. For all three full-sequence models it decreases as $\theta \to 1$; in part simply because fewer pixels exceed a higher threshold (first rows of Fig.~\ref{fig:time-cumulative} and Supplementary Fig.~3). The CPE disadvantage of the full-sequence $M_{\phi}$ relative to the full-sequence $M_{\phi\mathcal{H}}$ decreases below statistical significance as the threshold $\theta\to 1$, suggesting that it reproduces the crack network pattern (the levelset $\phi\to 1$ being the fracture surface) but not the spatial detail of damage at lower $\phi$. Comparison across CPE thresholds thus exposes models that represent crack patterns but not the underlying physics. It thus serves as a discriminator of physics representations. The PIE did not yield discerning conclusions except to highlight the poor performance of the from-scratch trained models (Supplementary Table~1). As already alluded to above, the strong performance of the baseline $M_\phi$ model was likely due to the growth of damage from low loads with the quadratic smooth fracture energy. With the linear smooth fracture energy, our understanding of phase-field fracture leads us to conjecture that PIE would also prove to be a  discriminator of the physics in $M_{\phi\boldsymbol{u}}$ and $M_{\phi\mathcal{H}}$ relative to $M_\phi$.

Several limitations bear on these results. First, the dataset of Hill et al.~\cite{hillMaterialFracturingFailure2025} provides only the damage field $\phi$, so the elastic fields had to be computed; we used a brittle fracture model, which introduces some error, as Hill et al. used elastoplasticity in their phase-field computations. However, given a damage field $\phi$, the elastic fields are fully consistent. This arrangement of fields would be obtained with a staggered scheme that did a single pass solving the phase-field equation followed by elasticity.
Second, we restricted the study to initial crack networks whose segments align with the boundaries of the square domain. The full dataset includes arbitrarily oriented cracks that can be incorporated. We note that the predicted crack paths nonetheless develop at all orientations (Fig.~\ref{fig:final_frame_comparison}, Supplementary Fig.~11--Supplementary Fig.~15). It is only generalization to other initial crack orientations that was not tested. We used uniaxial loading of a single material (steel, one batch of the dataset) only, so generalization across boundary conditions remains to be shown. Third, each model was trained once, with learning-rate schedules that differ after epoch 150. However, the loss returned to its previous level within one epoch of resuming, so the learning rate change did not result in significant differences in training convergence (see Supplementary Note~12). All evaluations use held-out trajectories from the distribution of the training data, so there is no out-of-distribution test set.

In closing, we return to the questions of the Introduction: Pretraining transfers to fracture, but only through fine-tuning. While the damage-only model is competitive, the driving force in the form of strain energy history $\mathcal{H}$ improves the rollouts, most critically early in propagation with important implications for detection of fatigue crack growth at its inception if it proves reproducible under dynamic loading. Supplying the full displacement field $\boldsymbol{u}$ taxes that model's learning of the driving force, and we hypothesize that it compromises its representation capacity relative to the damage-only and strain energy history-enriched models. The onset of propagation is learned from the damage field alone for the specific smooth fracture energy used to generate the synthetic dataset. In latent space, which is effective at disentangling the models with regard to their physics, the history field keeps the autoregressive rollouts closest to their teacher-forced counterparts. The crack path error proves to be a useful discriminator of models that predict the spatial and temporal fields as well as patterns of crack networks from those that replicate only the patterns. Phase-field fracture, with its coupled, history-dependent fields and the practical value of fast crack prediction, makes a demanding test of foundation models. We have sought interpretability from the standpoint of physics, together with insight into how the model learns and rolls out in physical and latent space, and we hope this pairing will guide the adaptation of foundation models to the broader coupled problems of solid mechanics. Such a surrogate solver of phase-field fracture, with the interpretability we have aimed to endow it with, could in turn serve as a platform for mesoscale studies of emergent material response, as proposed by Boyce et al.~\cite{boyce2026materials}.

\section*{Methods}
\label{sec:methods}

\subsection*{The theory of phase-field fracture}
\label{sec:phase_field_fracture_theory}

\begin{figure}[ht!]
    \centering
    \includegraphics[width=0.5\linewidth]{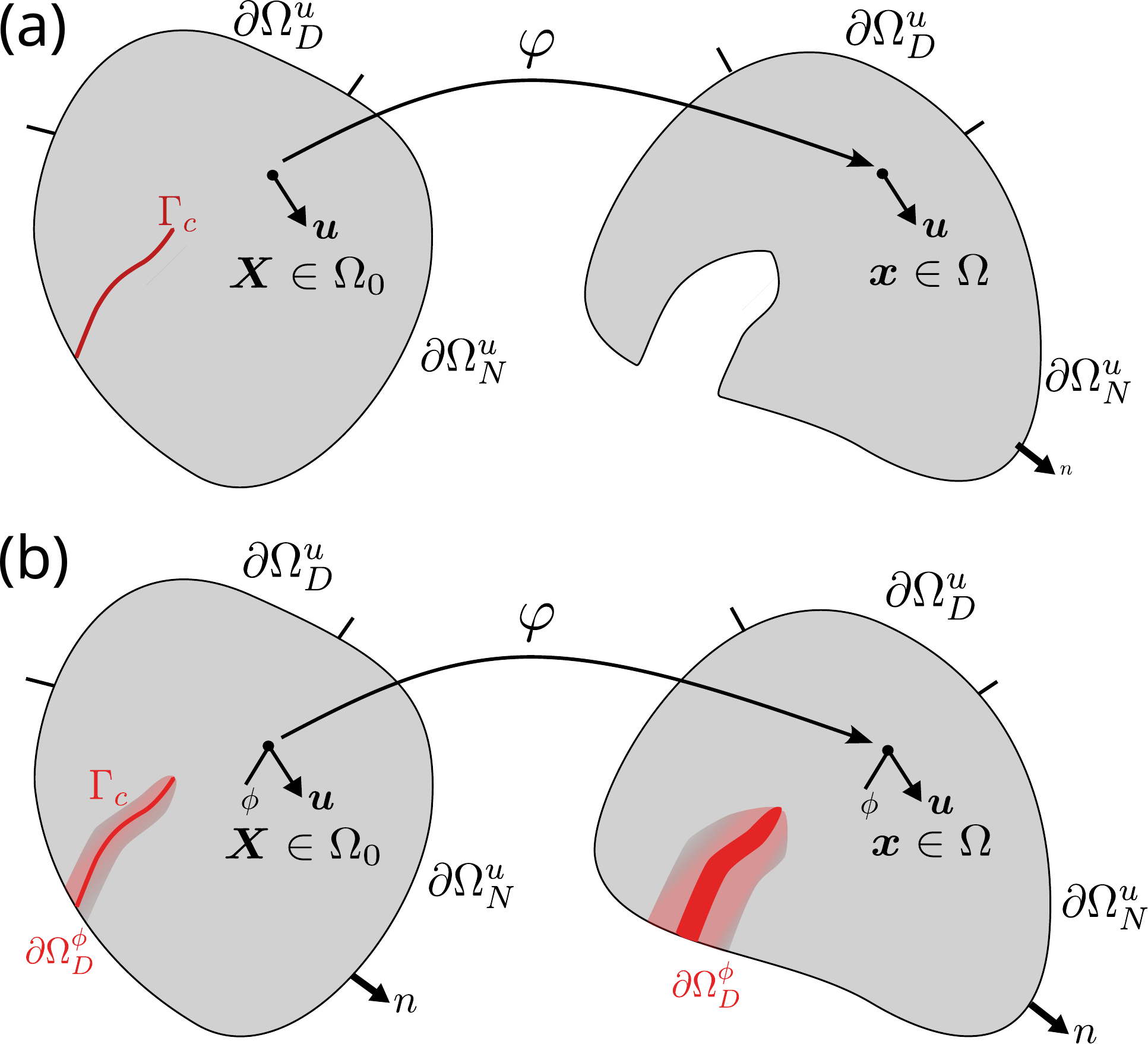}
    \caption{\textbf{Sharp and phase-field representations of a crack, with the fields of interest and their boundary conditions.} a) A sharp crack $\Gamma_c \subset \Omega_0$. b) The same crack smoothed by the phase-field $\phi$. The figure also illustrates the discontinuous deformation across the sharp crack and its smeared representation by the phase-field.}
    \label{fig:pff_potato}
\end{figure}

In the classical treatment of fracture, a sharp crack set $\Gamma_c\subset\mathbb{R}^{n-1}$ is a discontinuity within a solid body $\Omega\subset\mathbb{R}^n$. The displacement $\boldsymbol{u}:\Omega\rightarrow \mathbb{R}^n$, $\boldsymbol{u}(\boldsymbol{X},t)\in BD(\Omega)$, lies in the space of bounded deformations, in which every component of the strain is a bounded measure. The boundary $\partial\Omega$, with unit outward normal $\boldsymbol{n}$, is split into disjoint subsets $\partial\Omega_D^u$ and $\partial\Omega_N^u$ with Dirichlet and Neumann boundary conditions, respectively (Figure~\ref{fig:pff_potato}a). The same figure shows the deformation from the reference configuration, with material points $\boldsymbol{X}\in\Omega_0$, to the current configuration $\boldsymbol{x}\in\Omega$, $\boldsymbol{x} = \boldsymbol{\varphi}(\boldsymbol{X}) = \boldsymbol{X} + \boldsymbol{u}(\boldsymbol{X},t)$, a one-to-one mapping, Eq.~(\ref{eq:deformation_map}).

\begin{equation}
    \varphi:\Omega_0 \mapsto \mathbb{R}^n,\quad \text{where } \Omega_0,\Omega\subset\mathbb{R}^n
    \label{eq:deformation_map}
\end{equation}

As noted in the Introduction, the scalar damage field $\phi$ is governed by a differential equation distinct from those of elasticity, with its own Dirichlet boundary conditions on $\partial\Omega_D^\phi$ (Figure~\ref{fig:pff_potato}(b)). The regularization introduced by $\phi$ returns the displacement to the Sobolev space of square-integrable functions and gradients, $\boldsymbol{u}(\boldsymbol{x},t)\in\boldsymbol{H}^1(\Omega)$. We restrict attention to infinitesimal strains, defined as
\begin{equation}
    \boldsymbol{\varepsilon} = \frac{1}{2}\left(\nabla\boldsymbol{u} + (\nabla\boldsymbol{u})^\top\right)
\end{equation}

The free energy density follows Griffith's theory of brittle fracture~\cite{griffith_phenomena_1920}, combining a bulk elastic energy density and a fracture energy density:
\begin{equation}
    \psi(\boldsymbol{\varepsilon}, \phi) = \underbrace{g(\phi)  \psi_0(\boldsymbol{\varepsilon})}_{\text{bulk energy in damaged material}} + \underbrace{g_c \gamma(\phi, \nabla \phi)}_{\text{regularized fracture energy density}}
    \label{eq:energy_density}
\end{equation}
The first term is the elastic energy of the undamaged material, $\psi_0(\boldsymbol{\varepsilon})$, decayed by the degradation function $g(\phi)$. In the second, $g_c$ is the critical energy release rate, or fracture toughness, $\gamma(\phi,\nabla \phi)$ is the crack density functional, and their product $g_c\gamma$ is the regularized fracture energy density. The two contributions are detailed in the following subsections.

\subsubsection*{Strain energy density of the damaged material}

For a linearly elastic isotropic solid, the elastic strain energy density is

\begin{equation}
    \psi_0(\boldsymbol{\varepsilon}) = \frac{1}{2}\lambda(\varepsilon_1+\varepsilon_2+\varepsilon_3)^2 + \mu(\varepsilon_1^2+\varepsilon_2^2+\varepsilon_3^2)
    \label{eq:strain_energy_linear}
\end{equation}
with Lam\'e parameters $\lambda$ and $\mu$. The principal strains $\{\varepsilon_a\}_{a=1,2,3}$ and their directions $\{n_a\}_{a=1,2,3}$ give the strain tensor $\boldsymbol{\varepsilon} = \sum_{a=1}^3 \varepsilon_a n_a\otimes n_a$.

Evaluating the elastic energy in Eq.~(\ref{eq:energy_density}) with the full strain tensor produces unphysical crack initiation and growth under compression. An additive split of the elastic energy into tensile ($\psi_0^+$) and compressive ($\psi_0^-$) parts, with the degradation applied only to the tensile part, removes the damage-induced degradation of the compressive energy.

\begin{equation}
    \psi(\boldsymbol{\varepsilon},\phi) = g(\phi)\psi_0^+(\boldsymbol{\varepsilon}) + \psi_0^-(\boldsymbol{\varepsilon})
    \label{eq:energy_decomposition}
\end{equation}

Following Miehe et al.\cite{miehe_phase_2010}, the tensile and compressive components are:

\begin{equation}
    \psi_0^\pm(\boldsymbol{\varepsilon}) = \frac{1}{2}\lambda\langle\varepsilon_1+\varepsilon_2+\varepsilon_3\rangle_\pm^2 + \mu(\langle\varepsilon_1\rangle_\pm^2 + \langle\varepsilon_2\rangle_\pm^2 + \langle\varepsilon_3\rangle_\pm^2)
    \label{eq:energy_compressive_tensile_split}
\end{equation}
where the Macaulay bracket is $\langle\bullet\rangle_\pm = (\vert\bullet\vert \pm \bullet)/2$.

The degradation function $g(\phi)$ in the first term of Eq. (\ref{eq:energy_density}) is continuous and has the  properties:
\begin{equation}
   g(0) = 1, \hspace{2em} g(1) = 0, \hspace{2em} g'(1) = 0
\label{eq:degradation_function_properties}
\end{equation}

The first two conditions ensure that the elastic energy is undegraded when the damage vanishes ($\phi=0$) and vanishes entirely in a fully damaged material ($\phi=1$); the third, $g'(1)=0$, imposes continuous differentiability and a vanishing crack driving term at $\phi = 1$. Svolos et al.~\cite{svolos_convexity_2023} survey functions with these properties. We adopt the quadratic degradation function, $g(\phi) = (1-\phi)^2$.

\subsubsection*{Regularized fracture energy density}
\label{sec:regularize_fracture_energy}

The second term in Eq.~(\ref{eq:energy_density}) is the regularized fracture energy density $\gamma(\phi,\nabla \phi)$, written in Eq.~(\ref{eq:crack_energy_generalized}) with the smooth fracture energy density $f(\phi)$ and a unit coefficient on the gradient term $\vert\nabla \phi\vert^2$, which penalizes the damage-field gradients that form near the crack.

\begin{equation}
    \gamma(\phi,\nabla \phi) = c_s \left(\beta f(\phi) + \frac{1}{2} |\nabla \phi|^2 \right)
    \label{eq:crack_energy_generalized}
\end{equation}

\label{sec:smooth_fracture_function}

The dataset in Hill et al.~\cite{hillMaterialFracturingFailure2025} that is employed for all training and fine-tuning uses the quadratic smooth fracture energy density $f(\phi) = \phi^2$~\cite{ambrosio_approximation_1990}, whose convexity improves the stability of the formulation, at the cost of damage initiating, $\phi > 0$, at vanishingly small elastic strain energy; the linear form $f(\phi)=\phi$ instead admits an elastic regime before the onset of damage: $\phi = 0$.

The coefficients $c_s$ and $\beta$ in Eq.~(\ref{eq:crack_energy_generalized}) balance the gradient term $\frac{1}{2}|\nabla \phi|^2$ against the smooth fracture energy $f(\phi)$, and so set the size of the diffuse damage region. 
Together they define the phase-field length scale $\ell$, the width of the transition from undamaged ($\phi = 0$) to fully damaged ($\phi =1$) material. 
In a discretized method (finite elements or finite differences), $\ell$ sets an upper bound on the grid size needed to resolve this transition~\cite{amor_regularized_2009}.

\subsubsection*{Damage evolution}
\label{sec:damage_evolution}

In the absence of external body forces and traction (Neumann) boundary conditions on the elastic problem, the total free energy of the system is:
\begin{equation}
    \Psi(\boldsymbol{u},\phi) = \int_{\Omega} g(\phi)\psi_0(\boldsymbol{\varepsilon}) dV + \int_{\Omega} g_c \gamma(\phi,\nabla \phi) dV
    \label{eq:total_energy}
\end{equation}

The governing equations are obtained via variational arguments. Variations $\boldsymbol{u}_\xi = \boldsymbol{u}+\xi\boldsymbol{w}_{\boldsymbol{u}}$ and $\phi_\xi = \phi + \xi w_\phi$ are introduced, where $\boldsymbol{w}_{\boldsymbol{u}} \in V_{\boldsymbol{u}}$ and $w_{\phi} \in V_\phi$, with the spaces $V_{\boldsymbol{u}}$ and $V_\phi$ defined as:

\begin{align*}
    V_{\boldsymbol{u}}&=\{\boldsymbol{w}_{\boldsymbol{u}}:\Omega\rightarrow\mathbb{R}^n \ \vert \boldsymbol{w}_{\boldsymbol{u}} \in [H^1(\Omega)]^n, \quad \boldsymbol{w}_{\boldsymbol{u}}\vert_{\partial \Omega^{\boldsymbol{u}}_D} = \boldsymbol{0}\} \\
    V_\phi&=\{w_{\phi}:\Omega\rightarrow\mathbb{R} \hspace{0.9em} \vert w_{\phi} \in H^1(\Omega),\quad w_{\phi}\vert_{\partial\Omega^\phi_D}=0\}
\end{align*}
We use the variational derivatives of $\Psi$: 

\begin{align}
        \delta_{\boldsymbol{u}}\Psi(\boldsymbol{u},\phi) = \frac{\mathrm{d}}{\mathrm{d}\xi}\Psi(\boldsymbol{u}_\xi,\phi)\bigg\vert_{\xi = 0}&= \int_\Omega g(\phi) \frac{\partial\psi_0(\boldsymbol{\varepsilon})}{\partial\boldsymbol{\varepsilon}}:\nabla \boldsymbol{w}_{\boldsymbol{u}} \mathrm{d}V, &
        \label{eq:euler_lagrange-elasticity} \\
    \delta_\phi\Psi(\boldsymbol{u},\phi) = \frac{\mathrm{d}}{\mathrm{d}\xi}\Psi(\boldsymbol{u},\phi_\xi)\bigg\vert_{\xi = 0} &= \int_\Omega g'(\phi)w_{\phi} \psi_0(\boldsymbol{\varepsilon}) \ \mathrm{d}V \nonumber\\
    &\phantom{=}+ \int_\Omega g_c c_s \left( \beta f'(\phi)w_{\phi} + \nabla w_{\phi} \cdot \nabla \phi \ \right) \mathrm{d}V.
        \label{eq:euler_lagrange-damage}
\end{align}
The variation with respect to the displacement is standard; that with respect to the damage field uses integration by parts and the vanishing normal gradient $\nabla \phi \cdot n = 0$ on the boundary.

Since elasticity is an equilibrium problem the Euler-Lagrange equation is obtained by requiring $\delta_{\boldsymbol{u}}\Psi = \boldsymbol{0}$. This is the weak form of the governing equation for  elasticity:

\begin{align}
    \int_\Omega g(\phi) \frac{\partial\psi_0(\boldsymbol{\varepsilon})}{\partial\boldsymbol{\varepsilon}}:\nabla \boldsymbol{w}_{\boldsymbol{u}} \mathrm{d}V &= 0
    \label{eq:weakform_elast}
\end{align}
The Dirichlet boundary conditions are applied incrementally in a quasistatic implementation of displacement-controlled mechanics.

The damage field, in general, is not at equilibrium but evolves by a gradient flow, written in weak form in Eq.~(\ref{eq:gradient_flow}), in which the variational derivative of Eq.~(\ref{eq:euler_lagrange-damage}) is the thermodynamic driving force. A Macaulay bracket enforces the irreversibility of damage:

\begin{equation}
   \int_\Omega \eta\frac{\partial\phi}{\partial t} w_{\phi} \mathrm{d}V = \left\langle - \delta_\phi \Psi(\boldsymbol{u},\phi)\right\rangle_+
    \label{eq:gradient_flow}
\end{equation}
The  viscosity parameter $\eta$ controls the kinetics of damage evolution. 
To dispense with the Macaulay bracket, a ``yield-like'' strain energy density history field $\mathcal{H}$ is introduced as the crack driving force. Following Miehe et al.~\cite{miehe_phase_2010}, it is the maximum tensile strain energy density (Eq.~(\ref{eq:energy_compressive_tensile_split})) attained up to and including the current time, evaluated with the undamaged elastic moduli at the strain of the damaged solid:
 \begin{equation}
    \mathcal{H}(\boldsymbol{X}, t) = \max_{s\in [0,t]} \psi_0^+\big(\boldsymbol{\varepsilon}(\boldsymbol{X},s)\big) \geq 0,
    \label{eq:history_update}
\end{equation}
establishing a history-dependent threshold for the strain energy density, which has been referred to as the ``history'' and is central to the Results and Discussion sections.
In discrete time, $\mathcal{H}_n = \max\left(\mathcal{H}_{n-1},\, \psi_0^+(\boldsymbol{\varepsilon}_n)\right)$. Using Eq. (\ref{eq:euler_lagrange-damage}) in Eq. (\ref{eq:gradient_flow}), with the tensile split of Eq. (\ref{eq:energy_decomposition}) and $\mathcal{H}$ substituted for $\psi_0^+$, leads to the rate-dependent, gradient flow weak form for damage evolution:
\begin{equation}
    \int_\Omega \eta \frac{\partial\phi}{\partial t} w_{\phi} \mathrm{d}V + \int_\Omega g'(\phi) \ \mathcal{H}(\boldsymbol{X},t) w_{\phi} \mathrm{d}V + \int_\Omega g_c c_s \left( \beta f'(\phi) w_{\phi} + \nabla w_{\phi}\cdot \nabla \phi \right) \mathrm{d}V = 0
    \label{eq:weakformdamage}
\end{equation}
With vanishing damage gradient boundary conditions $\nabla\phi\cdot\boldsymbol{n} = 0$ on $\partial\Omega$, the strong form is obtained as a gradient flow equation of the Allen-Cahn type \cite{allen1979microscopic}:
\begin{equation}
    \eta\frac{\partial\phi}{\partial t} = -g'(\phi)\mathcal{H}(\boldsymbol{X},t) - g_c c_s (\beta f'(\phi) - \nabla^2 \phi)
    \label{eq:strongformdam-rate}
\end{equation}

In this work, we use the steady state limit of Eq. (\ref{eq:strongformdam-rate}), $\partial\phi/\partial t = 0$. In this form of the damage phase-field equation, $\phi$ evolves if the driving force, $\mathcal{H}$, exceeds its previous threshold in Eq. (\ref{eq:history_update}), which itself can be controlled by boundary conditions on the elasticity problem.

\subsection*{Fracture data generation}
\label{sec:fracture_data}

We fine-tuned Walrus on the publicly available phase-field fracture dataset of Hill et al.~\cite{hillMaterialFracturingFailure2025,ryleyg.hillMaterial_fracturing}, hosted on Hugging Face, and summarize here the aspects relevant to this work, referring to that paper for the rest.
The dataset was produced by simulations of fracture and structural failure for five materials by two independent methods---the phase-field formulation of Ambrosio and Tortorelli~\cite{ambrosio_approximation_1990} and the combined finite--discrete element method (FDEM)---for randomized initial crack configurations under several loading conditions.
From the above sources, we used the phase-field fracture  simulations data subset for steel (batch 000, $g_c = 2.5 \times 10^5\text{ J/m}^2$, $\ell = 4\text{ mm}$), consisting of 1000 trajectories, each on a $0.25\text{ m}\times0.25\text{ m}$ domain discretized by a $128\times128$ grid ($h\approx1.95\text{ mm}$, so $\ell\approx 2h$).
Each trajectory is pre-seeded with initial cracks, loaded in uniaxial tension by displacing the top and bottom edges outward at $1\text{ m/s}$ each, and run until fracture.
Here we rotated the domains through $90^{\circ}$, so the tensile loading is in the horizontal direction.
We randomly reserved 100 trajectories for validation, leaving 900 for training.
The 100 held-out trajectories gave the single-step validation error monitored during training and were used for all rollout evaluations.
They were not used for checkpoint selection, and the final-epoch checkpoint was evaluated for every model.

The dataset provides only the damage field $\phi$, and does not include any information on the elasticity problem. As derived in \secname{sec:phase_field_fracture_theory}, the elastic equilibrium problem has the displacement $\boldsymbol{u}$ as its primal field, from which the strain $\boldsymbol{\varepsilon}$, the strain energy densities $\psi_0^\pm$, and the history field $\mathcal{H}$ follow. 
Since the simulations used an elastoplastic model and stored only $\phi$, we reconstructed these fields by incorporating each damage trajectory, with $\phi$ prescribed, in a quasi-static, isotropic, damage-degraded linear-elastic solver.
The reconstructed fields therefore approximate, but do not reproduce, the mechanical state that drove the original damage phase-field.
Since the elasticity problem was solved with the specified damage phase-field, $\phi$, its augmentation by $\boldsymbol{u}$ and $\mathcal{H}$ leading to the combined dataset $(\phi, \boldsymbol{u}, \mathcal{H})$ is consistent and sufficient for this work.
For each trajectory, the $128\times128$ grid was mapped onto the $0.25\text{ m}$ square domain and meshed with one bilinear quadrilateral finite element per grid cell, so that the nodal degrees of freedom coincide with the grid points.
The isotropic elastic stiffness, with Young's modulus $E=200\text{ GPa}$ and Poisson's ratio $\nu=0.3$ under plane strain, was degraded by $g(\phi) = (1-\phi)^2 + k_{\mathrm{res}}$, where the residual stiffness $k_{\mathrm{res}}=10^{-8}$ prevents loss of stability in fully damaged regions. These material properties are identical to those used by Hill et al.~\cite{hillMaterialFracturingFailure2025} for steel.
In the original orientation of the dataset, the bottom edge was fixed vertically, the left edge was fixed horizontally to eliminate rigid-body motion, and the top edge was given a vertical displacement that grows linearly in time at $1\text{ m/s}$, with no body forces.
Because the original simulations displace both loaded edges, this choice halves the rate at which the edges separate; since the elasticity problem is linear for a prescribed $\phi$, the reconstructed displacement equals half that of the original loading up to a rigid translation, and $\mathcal{H}$ is reduced by a factor of four.
The same convention was applied to every training and validation trajectory, and the per-sample normalization of the model inputs (see \methref{sec:walrus}) removes the constant scale factor.
At every stored time step, the linear equilibrium problem was solved independently by direct LU factorization with DOLFINx and PETSc.
From the displacement, we computed the small-strain tensor, split it spectrally into tensile and compressive parts, $\boldsymbol{\varepsilon}^{+}$ and $\boldsymbol{\varepsilon}^{-}$, and evaluated the corresponding energy densities $\psi_0^{\pm}$ with the same elastic constants.
The history field $\mathcal{H}$ was accumulated as the pointwise running maximum of the tensile energy density $\psi_0^{+}$, evaluated with the undamaged elastic moduli at the strain of the damaged solid, over the trajectory, including the current step, Eq.~\eqref{eq:history_update}.
The reconstruction omits plasticity and anisotropy, so the elastic fields are those of an isotropic, damage-degraded linear-elastic solid conditioned on the recorded damage phase-field $\phi$.

To generate the pruned datasets, each expanded trajectory was cropped in time, after the history field had been accumulated over the full trajectory, such that it starts when damage begins to grow quickly.
Starting from the trajectory beginning, we computed the largest pointwise change in damage $\phi(\boldsymbol{x})$ across the domain, $\Delta_n = \max_{\boldsymbol{x}} | \phi_{n+1}(\boldsymbol{x}) - \phi_n(\boldsymbol{x})|$. 
We then found the first step $n$ at which $\Delta_n$ exceeded a threshold of $\delta_\text{prune} = 0.05$, and kept steps $n+1$ through the end of the simulation. 
This removes the early loading phase, during which damage changes very little. 
The same time indices were applied to every time-varying field, so all fields stay aligned in time: the scalar fields ($\phi$, $\mathcal{H}$, $\psi_0^{+}$, $\psi_0^{-}$), the displacement $\boldsymbol{u}$, and the tensor fields ($\boldsymbol{\varepsilon}^{+}$, $\boldsymbol{\varepsilon}^{-}$). 

\subsection*{The Walrus foundation model}
\label{sec:walrus}

Walrus~\cite{mccabe2025walrus} (further described in the Introduction) is a vision transformer-based foundation model, pretrained on 19 PDE systems (fluids, astrophysics, plasma, acoustics, and others), to predict the next state of a physical system from a short history of its fields.
Pretraining details, including the optimizer and learning-rate schedule, are given in~\cite{mccabe2025walrus}.
To our knowledge, none of the pretraining data involve solid mechanics or fracture, so fine-tuning tests transfer to physics absent from pretraining.

We left the Walrus architecture unchanged and extended it only through our adapter \texttt{walrus-tusk}.
Given a context length $n_\text{input}=8$ consecutive frames (pretraining used 6 for 2D data), the model predicts the change in each field over the next step, which is added to the last input frame to form the predicted next state.
Normalization is reversible and recomputed for every prediction from the context window alone. 
For each channel $c$, the inputs are divided by their root-mean-square (RMS) value $\sigma_c$ over the $n_\text{input}$ context frames, and the model outputs a normalized increment $\widehat{\Delta}_c$, whose scale is set by the RMS $\delta_c$ of the frame-to-frame increments within the same window. 
The predicted next state is therefore $\hat{x}_{t+1,c} = x_{t,c} + \delta_c\,\widehat{\Delta}_c$.

The encoder and decoder are two-layer (transposed) convolutional networks whose strides are chosen from the input resolution, so that a 2D field is mapped to approximately $32\times32$ tokens regardless of its grid size.
Each input frame is divided into spatial patches, and the encoder embeds each patch as a single token.
The input for each model, $M_\phi,\, M_{\phi\boldsymbol{u}}, M_{\phi\mathcal{H}}$ with its physical fields carried in distinct channels  as $\phi,\, (\phi,u_1,u_2), (\phi,\mathcal{H})$, respectively, is projected into the common embedding space. 
Accordingly, every token carries a joint representation of all supplied fields from the first layer onward.
The processor is a stack of 40 transformer blocks with hidden width 1408 and 16 attention heads that alternate attention over space within a frame and attention over time across the frames of the context window.
The decoder maps the final tokens back to fields on the original grid.

\subsection*{Fine-tuning Walrus}
\label{sec:vit_surrogate}

We started from the publicly released pretrained checkpoint (\texttt{polymathic-ai/walrus} on Hugging Face), which has $1.3\times10^{9}$ parameters.
We fine-tuned all weights of the pretrained model by supervised learning on simulated trajectories, with the training loss computed entirely in the normalized increment space. 
As the processor is causal in time, the model predicts the next increment at every position $k$ of the context window.
The loss is the mean absolute error between these predictions and the simulated increments (scaled by the same factor $\delta_c$):
\begin{equation}
\mathcal{L} = \frac{\lambda}{C\,K\,|I|}\sum_{c=1}^{C}\sum_{k=2}^{n_\text{input}}\sum_{i\in I}\left| \widehat{\Delta}_{k,c}(\boldsymbol{x}_i) - \frac{x_{k+1,c}(\boldsymbol{x}_i) - x_{k,c}(\boldsymbol{x}_i)}{\delta_c} \right|,
\end{equation}
where $K = n_\text{input}-1$ is the number of positions with at least one frame of context, $x_{n_\text{input}+1}$ is the target frame, and $\lambda=100$ is a constant multiplier retained from the Walrus defaults. 
It compares fields only: the governing equations of \secname{sec:phase_field_fracture_theory} do not enter the training objective, so the model learns the coupling between damage and elasticity as $(\phi,\boldsymbol{u})$ or $(\phi,\mathcal{H})$ from the data.

The experiments vary two aspects of the input data: which fields the model sees, and which portion of each trajectory it is trained on.
Three field sets define the models $M_\phi$ (damage only, one channel), $M_{\phi\boldsymbol{u}}$ (damage and displacement, three channels) and $M_{\phi\mathcal{H}}$ (damage and history, two channels).
In each case, all fields are both input and output, so $M_{\phi\boldsymbol{u}}$ and $M_{\phi\mathcal{H}}$ must predict the evolution of $\boldsymbol{u}$ or $\mathcal{H}$ as well as of $\phi$.
Each field set was trained on the full trajectories and, separately, on pruned trajectories that begin at the onset of rapid damage growth (see \secname{sec:fracture_data}), giving six models in total.

To measure the effect of pretraining, the three full-sequence field sets were also trained from a random initialization (from scratch), with the same architecture, data, optimizer settings and number of epochs (Supplementary Note~1).

Fine-tuning, rollout and latent extraction were all run through this adapter, which translates a compact experiment specification into a Walrus configuration and runs these steps from the command line.

\subsubsection*{Training details}
\label{sec:training_details}

All six models were fine-tuned with the same optimizer settings and for the same number of epochs, so that differences between them can be attributed to the fields and trajectories they were trained on. Their learning-rate schedules are identical up to epoch 150 and differ after it, and the full-sequence $M_{\phi\boldsymbol{u}}$ was started from the checkpoint of an earlier, cancelled run on the same training data, so it received additional training before its 280 epochs; both are detailed in Supplementary Note~12.
The training loss is the normalized-increment MAE (defined above).
The optimizer was AdamW with peak learning rate $3\times10^{-4}$, weight decay $10^{-4}$ and $\epsilon=10^{-10}$.
The learning rate rose linearly from $0.1\times$ the peak over the first 10 epochs, decayed as the inverse square root of the epoch, and was reduced to $10^{-3}\times$ the peak over the final 10 epochs.
Gradients were clipped at a global norm of 10, and stochastic depth with rate 0.05 was applied in the processor.
Each GPU processed 1 sample per step with 2 gradient-accumulation steps.
An epoch was a fixed budget of 512 samples per GPU, drawn independently at random on each GPU from the training set, giving 24{,}576 samples and 256 optimizer steps per epoch; an epoch is therefore not a single pass over the training data.
Each training sample is a window of $n_\text{input}+1$ frames taken at a random temporal stride of one to four stored time steps; rollouts advance one stored time step at a time.
Unlike pretraining, which used full fp32 precision, we trained in mixed precision.
Under hybrid sharded data parallelism the parameters and gradient reductions were held in float16, and the forward computation ran under bfloat16 autocast.
Training was distributed over 48 NVIDIA A100 GPUs (4 per node on 12 nodes) of the Perlmutter supercomputer at the National Energy Research Scientific Computing Center (NERSC) with hybrid sharded data parallelism (HSDP), giving a global batch of 96 samples per optimizer step.
Each model was trained for 280 epochs, by which point the single-step validation MAE had leveled off for all models, although the training loss was still decreasing slowly (Supplementary Fig.~2); the final-epoch checkpoint was used for all evaluations.
One epoch took approximately 15 min, so each model required approximately 71 h of wall-clock time, or about $3.4\times10^{3}$ GPU-hours.
The fine-tuning resources and settings are summarized in Supplementary Table~5 (Supplementary Note~11).

\subsection*{Rollout and teacher forcing}
\label{sec:rollout}

We evaluated each model's rollout on the 100 held-out validation trajectories. The number of rollout steps per trajectory is the number required to reach the end of that trajectory, set by the original dataset, and so varies between trajectories.
Each model is run in two modes, which differ by whether the model's own predictions are fed back to it.
In both modes described below (and unlike during training), each predicted increment is converted \emph{back} to physical units and added to the last input frame before evaluation. 
All evaluation metrics (MAE, CPE and PIE) are computed on the reconstructed physical damage field $\phi$, not on normalized increments.
In \emph{autoregressive rollout}, the model is started from the first $n_\text{input}$ ground-truth frames and thereafter conditioned on its own predictions until the end of the trajectory.
This is the mode in which the model would be used as a surrogate for a direct numerical simulation, and it is the basis of the rollout, time averaged (only following crack propagation), all-frame (from the start of the trajectory to its end), final-frame and latent-space results.
Every rollout therefore reaches the end of the trajectory after the first $n_\text{input}=8$ frames (the held-out trajectories have 36--941 frames on full sequences and 9--915 on pruned sequences).
Rollouts were computed in full fp32 precision.
Because Walrus applies random patch jittering at inference, rollouts are stochastic.
Each model was rolled out three times with different random seeds for jittering, and every metric was averaged over the three rollouts of a trajectory before models were compared.
We report each metric  for the final frame, averaged over all predicted frames of the rollout (all-frame), and time averages from crack propagation to the trajectory's end.
On full sequences the all-frame average includes the frames before the onset of propagation.
In \emph{teacher-forced} prediction, every step is conditioned on $n_\text{input}$ ground-truth frames, so model prediction errors do not compound.
Teacher-forced prediction on the held-out trajectories gives the single-step validation MAE reported during training. 
It differs from the training loss in three respects. 
It is evaluated (i) on held-out trajectories, (ii) only on the final position of the context window, and (iii) on the physical damage field after denormalization (rather than on normalized increments averaged over all positions and output channels).

\subsection*{Latent representation extraction across processor blocks}
\label{sec:latent_methods_bw_blocks}

To localize where in the processor autoregressive error enters the latent state, we registered forward hooks on the temporal-mixing and spatial-mixing sublayers of each of the 40 processor blocks of the fine-tuned full-sequence $M_{\phi\mathcal{H}}$.
For a single, random held-out trajectory (Index 0000001), the activations $\mathbf{h}_s(b,t)$ at block $b$, mixing stage $s\in\{\mathrm{temporal},\mathrm{spatial}\}$ and predicted timestep $t$ were recorded in both the autoregressive and teacher-forced modes (see \secname{sec:rollout}).
Unlike the final-block analysis below, the activations were not pooled.
The relative latent drift $D_s(b,t)=\|\mathbf{h}^{\mathrm{AR}}_s(b,t)-\mathbf{h}^{\mathrm{TF}}_s(b,t)\|_2/\|\mathbf{h}^{\mathrm{TF}}_s(b,t)\|_2$ was computed over the full activation tensor (temporal, channel and spatial dimensions).
At each timestep we recorded the block of maximum drift, $b^*_s(t)=\arg\max_b D_s(b,t)$, and the block in which the peak occurs most often (mode) over all timesteps.
Because $D_s$ is normalized by the per-step activation norm rather than by the mean distance between consecutive teacher-forced latent states, its magnitude is not directly comparable to the final-block latent drift defined below.
Full definitions and the corresponding results for $M_\phi$ and $M_{\phi\boldsymbol{u}}$ are given in Supplementary Note~7.

\subsection*{Latent representation extraction at the final processor block}
\label{sec:latent_methods}

Latent trajectories were obtained by hooking the output of the final processor block of the fine-tuned Walrus model (before the field decoder) and spatially mean-pooling it to a single vector per rollout step.
Latent states were extracted for the first 100 predicted steps of every rollout (one rollout per trajectory).
This was repeated for each full-sequence fine-tuned configuration---$M_\phi$, $M_{\phi \boldsymbol{u}}$, and $M_{\phi \mathcal{H}}$---evaluated on the same 100 held-out validation trajectories.
The full-sequence version of each model was chosen to include the learning and representation of temporal dynamics.
For every trajectory we extracted two parallel latent streams: an \emph{autoregressive} stream, in which the model consumes its own prior predictions to roll forward, and a \emph{teacher-forced} stream, in which the model is instead given the ground-truth field history at every step, so this stream never accumulates rollout error. 
The instant of crack propagation for a given trajectory was defined as the first timestep at which the maximum frame-to-frame change in the damage field (over the spatial domain) exceeded a fixed threshold of 0.02, the definition of Eq.~(\ref{eq:tau}); this timestep was used to temporally align trajectories that fracture at different rollout times.

At each autoregressive rollout step we computed the Euclidean distance between the model's free-running latent vector and the teacher-forced latent vector at the same step---the divergence induced purely by feeding the model its own error-carrying history rather than the ground truth---which we call the \emph{latent drift}.
Distances were normalized per trajectory by the mean distance between consecutive teacher-forced latent states of that trajectory, computed over all of its steps, including the loading stage. A normalized drift of 1 therefore means that the autoregressive state is as far from the teacher-forced state as the teacher-forced state typically moves in one step. 
Trajectories were aligned to their onset of propagation, and drift is reported against time normalized from the onset of propagation (0) to the last analyzed step (1) of each trajectory, aggregated across trajectories (mean $\pm$ s.d.). %

The pooled latent vectors (embedding dimension equal to the processor's hidden width) were subjected to principal component analysis (PCA). For each model, the principal components were computed from the teacher-forced latents only, and both the teacher-forced and the autoregressive latents were projected onto the first two of them for visualization.
The pre-/post-onset markers assign every latent point in a trajectory to ``pre-crack-prop'' or ``post-crack-prop'' according to whether its timestep precedes or follows that trajectory's instant of crack propagation (defined above).
This makes visible whether the latent manifold separates into distinct pre- and post-breakdown regions rather than evolving continuously---i.e., whether the instant of crack propagation corresponds to a qualitative transition in the model's internal state rather than a smooth drift.

\subsection*{Error metrics definitions}
\label{sec:error_metrics}
The default Walrus training loop evaluates performance by the mean absolute error (MAE) and the variance-normalized root-mean-square error (VRMSE). These metrics do not capture the physical and topological features of phase-field fracture prediction, for two reasons:

\begin{enumerate}
\item \textbf{Crack path.} The MAE, evaluated on the continuous damage field $\phi$, is imprecise about geometric fidelity, here the predicted crack network. To measure it we introduce the crack path error (CPE), binarizing the $\phi$ field of the ground truth and the prediction at a threshold $\theta$ to localize the crack network; the CPE is used for evaluation, not training.

\item \textbf{Instant of crack propagation.} Averaging the error frame by frame weights the  rollout trajectory uniformly, so the standard metrics do not capture the instant at which crack propagation begins, which is of central interest in the study of quasi-static crack propagation and design of materials against fracture.
\end{enumerate}

\subsubsection*{Mean absolute error (MAE)}
\label{sec:mae}
The MAE of a predicted damage field at time $t$ is
\begin{equation}
MAE(\phi_T(\boldsymbol{x}_i,t), \phi_P(\boldsymbol{x}_i,t))=\frac{1}{|I|}\sum_{i\in I}\left| \phi_T(\boldsymbol{x}_i,t) - \phi_P(\boldsymbol{x}_i,t) \right|,
\end{equation}
where $\phi_T$ and $\phi_P$ are the ground-truth and predicted damage phase-fields, evaluated at the location $\boldsymbol{x}_i$ of pixel $i$ in an image with $I$ total pixels.
All reported MAE values are for the damage field alone, since the other channels differ between models.

\subsubsection*{Crack path error (CPE)}
\label{sec:cpe}
The crack path error maps the damage phase-field  to a discrete representation of the crack network. Applying a threshold $\theta$ converts the continuous field into a binary indicator mask that isolates the crack path. The CPE is the mean absolute error over these binarized fields:
\begin{equation}
CPE_\theta(\phi_T(\boldsymbol{x}_i,t), \phi_P(\boldsymbol{x}_i,t))=\frac{1}{|I|}\sum_{i\in I}\left| \mathbbm{1}[\phi_T(\boldsymbol{x}_i,t)>\theta] - \mathbbm{1}[\phi_P(\boldsymbol{x}_i,t)>\theta] \right|
\end{equation}
where $\phi_T(\boldsymbol{x}_i,t)$ and $\phi_P(\boldsymbol{x}_i,t)$ are, respectively the ground-truth and predicted damage phase-fields evaluated at the location $\boldsymbol{x}_i$ of pixel $i$ in an image with $I$ total pixels,  and $\mathbbm1[\cdot]$ is the indicator function. 
Evaluated on the Boolean crack pattern obtained by the binary indicator mask, the CPE measures the accuracy of the crack network. 
We evaluated it at three thresholds, $\theta \in \{0.6, 0.9, 0.95\}$.

\subsubsection*{Propagation instant error}
To capture the onset of fracture, we define the propagation-instant time $\tau(S)$ as the first time step at which the maximum point-wise change in the damage phase-field, $\phi(\boldsymbol{x},t_n)$ for $n\in 0,\dots,N_S$ being a trajectory $S$ of $N_S+1$ frames exceeds a threshold:

\begin{equation}
\tau(S) =\min\left\{ n\in\{0,\dots,N_S-1\} \text{ s.t.} \max_{\boldsymbol{x}}\vert \phi(\boldsymbol{x},t_{n+1}) - \phi(\boldsymbol{x},t_n) \vert>0.02{}\right\}
\label{eq:tau}
\end{equation}
The threshold of $0.02$ was set by inspection to distinguish evolution of $\phi$ from numerical noise. The propagation-instant error (PIE) is the difference between the propagation instants of the ground-truth trajectory $S_T$ and a predicted trajectory $S_P$:
\begin{equation}
PIE(S_P, S_T)=\tau(S_P)-\tau(S_T)
\label{eq:pie}
\end{equation}

Unlike a frame-averaged error, which spreads temporal inaccuracy across the rollout, the PIE isolates the instant of crack propagation and measures the fidelity of the model in predicting the time step at which propagation begins.
A positive PIE means that the model predicts the onset of propagation late, and a negative PIE that it predicts it early.
Supplementary Fig.~8 shows the signed PIE.
The paired comparisons (Supplementary Table~3) use its magnitude, $|PIE|$, since an early and a late prediction are equally wrong.

\subsection*{Statistical analysis}
\label{sec:stats}
All models were evaluated on the same $n = 100$ held-out trajectories, so their per-trajectory errors form paired samples; each error $e_i$ is the mean over the three rollouts of trajectory $i$.
We compared each pair of models $(A,B)$ with a two-sided Wilcoxon signed-rank test \cite{wilcoxonIndividualComparisonsRanking1945}, which does not assume normally distributed errors.
We computed the difference $d_i = e_i^A - e_i^B$ on every trajectory, dropped ties ($d_i = 0$), ranked the remaining $|d_i|$, and compared the rank sums of the trajectories on which each model had the lower error.
The comparisons followed a fixed analysis plan.
The primary metric was the all-frame damage MAE, and its pairwise comparisons were Holm-corrected \cite{holmSimpleSequentiallyRejective1979} over the three pairs of field sets.
The secondary metrics (all-frame CPE at the three thresholds, $|PIE|$, and the final-frame MAE and CPE) were Holm-corrected together over all of their pairwise comparisons.
Comparisons of fine-tuned with from-scratch models were corrected in the same way, over the field sets.
We report the corrected value, $p_{\text{Holm}}$, and assess significance at $\alpha = 0.05$.
As the effect size we report the median over trajectories of the relative change $e_i^B/e_i^A - 1$ (for $|PIE|$, the median difference in time steps), with a 95\% bootstrap confidence interval, together with the number of trajectories on which each model had the lower error.
Each bootstrap resample draws 100 trajectories with replacement from the 100 held-out trajectories and recomputes the median; the interval spans the 2.5th to 97.5th percentiles of 10{,}000 such resampled medians. 
The same procedure gives the intervals of the additional analyses, with the matching epoch recomputed for each resample in the training-speed comparison (Supplementary Note~1) and 1{,}000 resamples for the confidence bands of the time-resolved comparison (Supplementary Note~3).
Analyses beyond this plan are identified in the text as additional analyses.

\subsection*{Use of AI tools}
\label{sec:ai_use}
Claude Code (Anthropic) and Codex (OpenAI) were used to edit human-written text and auditing the analysis and evaluation code, and preparing computing-job scripts.
All code, results and text were reviewed and verified by the authors, who take full responsibility for the content of this article.

\backmatter

\bmhead{Data availability}
The phase-field fracture trajectories used in this study are from the publicly available dataset of Hill et al.~\cite{hillMaterialFracturingFailure2025,ryleyg.hillMaterial_fracturing}. 
The data generated in this study will be made available at publication: the reconstructed elastic fields, with scripts to assemble the training and validation datasets from the source data, the weights of the fine-tuned and from-scratch models analysed, the predicted and reference fields of every rollout with their error metrics, the latent embeddings, the weight-change results and the training logs. 
The per-trajectory metrics and statistical results underlying the tables are also included in the code repository.

\bmhead{Code availability}
The code used in this study, including the training and rollout configurations and the scripts that regenerate every figure and table, will be made available at publication on GitHub at~\url{https://github.com/mirage-scidac/walrus-phase-field-fracture}. 
Fine-tuning, rollout and latent extraction use the walrus-tusk adapter to Walrus~\cite{mccabe2025walrus}, which will be made available at publication on GitHub at \url{https://github.com/mirage-scidac/walrus-tusk}.

\bmhead{Acknowledgements}
B.A.J, D.C., J.T., A.E.R., R.D., and K.G. are supported by the U.S\@.~Department of Energy, Office of Science, Office of Advanced Scientific Computing Research and Office of Basic Energy Sciences, Scientific Discovery through Advanced Computing (SciDAC) program under the MIRAGE project, award DE-SCL0000066.
This research used resources of the National Energy Research Scientific Computing Center (NERSC), a Department of Energy User Facility using NERSC award BES-ERCAP0035465.
This article has been authored by an employee of National Technology and Engineering Solutions of Sandia, LLC under Contract No\@.~DE-NA0003525 with the U.S\@.~Department of Energy (DOE).
The employee owns all right, title, and interest in and to the article and is solely responsible for its contents. The United States Government retains and the publisher, by accepting the article for publication, acknowledges that the United States Government retains a non-exclusive, paid-up, irrevocable, world-wide license to publish or reproduce the published form of this article or allow others to do so, for United States Government purposes.
The DOE will provide public access to these results of federally sponsored research in accordance with the DOE Public Access Plan (\url{https://www.energy.gov/downloads/doe-public-access-plan}).

\bmhead{Author contributions}
B.A.J.: Conceptualization, Methodology, Software, Validation, Formal analysis, Investigation, Data curation, Writing - original draft, Writing - review \& editing;
L.S.K.: Formal analysis, Data curation, Writing - original draft, Writing - review \& editing;
Y.S.: Formal analysis, Data curation, Writing - original draft, Writing - review \& editing;
D.C.: Formal analysis, Data curation;
J.T.: Methodology, Software, Validation, Formal analysis, Data curation, Writing - review \& editing;
A.E.R.: Methodology, Writing - review \& editing;
R.D.: Conceptualization, Methodology, Investigation, Resources, Writing - review \& editing, Supervision, Project administration, Funding acquisition;
K.G: Conceptualization, Methodology, Investigation, Formal analysis, Resources, Writing - original draft, Writing - review \& editing, Supervision, Project administration, Funding acquisition.

\bmhead{Competing interests}
The authors declare that they have no known competing financial interests or personal relationships that could have appeared to influence the work reported in this paper.

\bmhead{Supplementary information}
Supplementary Information covers training from scratch (Supplementary Note~1), additional rollouts and training curves (Supplementary Note~13), layer-wise weight changes of the fine-tuned models (Supplementary Note~4), population statistics of the latent drift (Supplementary Note~6), layer- and time-resolved latent drift (Supplementary Note~7), the paired statistical analysis (Supplementary Note~8), the pretrained model without fine-tuning (Supplementary Note~5), the resources used for fine-tuning (Supplementary Note~11, Supplementary Table~5), the learning-rate schedules (Supplementary Note~12), and a time-resolved comparison of the field sets (Supplementary Note~3).

\bibliography{references}

\clearpage


\section*{Supplementary material}

# Supplementary Information for: Critical phase-field fracture dynamics learnt by fine-tuning vision transformers with crack driving forces


Benjamin A. Jasperson[1], Lohith Saradhi Kandukuri[1], Youssef Shoukry[1], Dangli Cao[1], Jingye (Kira) Tan[1], Andreas Robertson[2], Rémi Dingreville[3], Krishna Garikipati[1*]

[1*]Department of Aerospace and Mechanical Engineering, University of Southern California, Los Angeles, 90089, CA, USA.
[2]Center for Computing Research, Sandia National Laboratories, Albuquerque, 87123, NM, USA.
[3]Center for Integrated Nanotechnologies, Sandia National Laboratories, Albuquerque, 87123, NM, USA.

*Corresponding author(s). E-mail(s): garikipa@usc.edu;


## Supp Note 1: Training from scratch

To measure the effect of pretraining, the full-sequence field sets were also trained from a random initialization, with the architecture, data, optimizer settings and number of epochs of the fine-tuned models (Methods; schedules in Supp Note 12). Supp Table 1 compares each from-scratch model with its fine-tuned counterpart at epoch 280 on the 100 held-out trajectories, with the statistics of the main text (Methods, “Statistical analysis”). The fine-tuned model is more accurate on every metric. The all-frame MAE of the from-scratch model is higher by 16.3% for $M_{\phi}$, 12.6% for $M_{\phi \boldsymbol{u}}$ and 25.4% for $M_{\phi \mathcal{H}}$, its final-frame MAE by 10.4%, 11.7% and 18.5%, and its mean $|PIE|$ is 1.79, 1.78 and 1.75 time steps, against 1.38, 1.31 and 1.30. The per-trajectory gain from pretraining, the logarithm of the ratio of the from-scratch to the fine-tuned all-frame MAE, does not differ between $M_{\phi}$ and $M_{\phi \boldsymbol{u}}$ ($p = 0.25$); it is larger for $M_{\phi \mathcal{H}}$ than for $M_{\phi \boldsymbol{u}}$ ($p_{\text{Holm}} = 4 \times 10^{-4}$) and than for $M_{\phi}$, although not significantly after correction ($p = 0.026$, $p_{\text{Holm}} = 0.052$). Among the secondary metrics, the gain in the all-frame CPE at $\theta = 0.95$ is larger for $M_{\phi}$ than for $M_{\phi \boldsymbol{u}}$ ($p_{\text{Holm}} = 0.004$). Trained from scratch,

the three field sets do not differ from each other in the primary metric (Supp Table 2; all-frame MAE, $p_{\mathrm{Holm}} = 1$ for every pair); among the secondary metrics, the all-frame CPE at $\theta = 0.95$ is lower for $M_{\phi\mathcal{H}}$ than for $M_\phi$ ($p_{\mathrm{Holm}} = 0.013$).

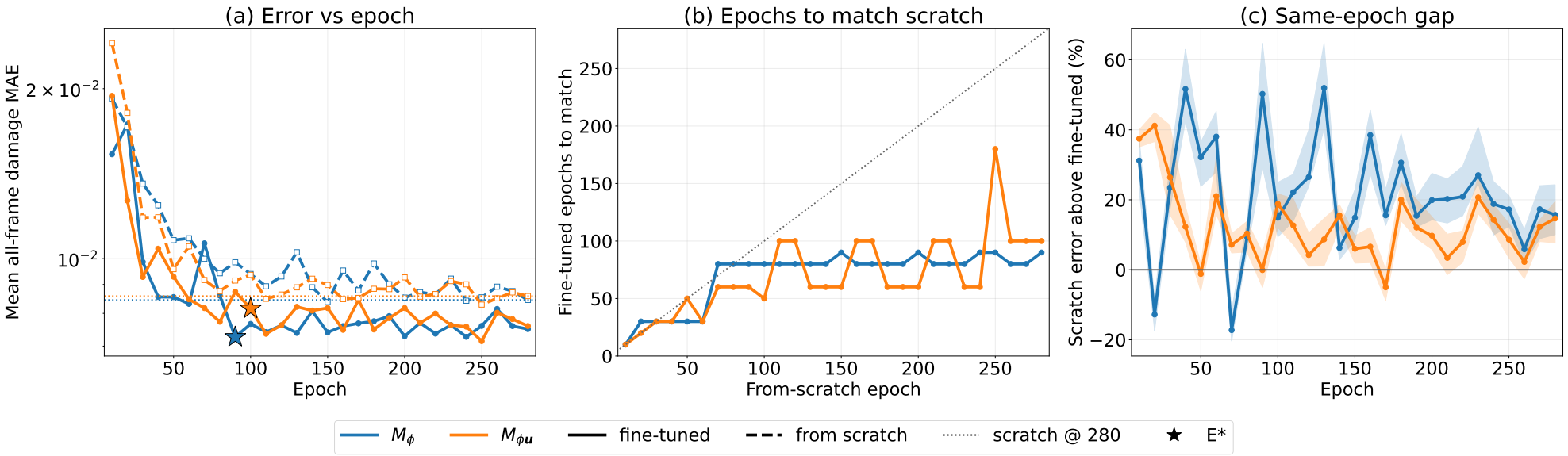


**Supp Fig. 1**: **Training speed of the fine-tuned and from-scratch models (additional analysis).** Full-sequence $M_\phi$ and $M_{\phi\boldsymbol{u}}$, all-frame damage MAE on the 100 held-out trajectories, one rollout per trajectory, every 10 epochs. (a) Mean error against epoch for the fine-tuned (solid) and from-scratch (dashed) models; dotted lines mark the from-scratch error at epoch 280, and stars the first fine-tuned epoch from which the error stays at or below it. (b) For each from-scratch epoch, the number of fine-tuning epochs needed to reach and stay at its error; the dotted diagonal means no speed-up. (c) Same-epoch gap: median per-trajectory percentage by which the from-scratch error exceeds the fine-tuned error, with its 95% bootstrap confidence interval. The fine-tuned models include the cool-down at epochs 151–160 (Supp Note 12); omitting epoch 160 leaves the matching epochs unchanged. The comparison is based on $M_\phi$; $M_{\phi\boldsymbol{u}}$, which started from a partially trained checkpoint (Supp Note 12), is shown for completeness. See Supp Note 1.

In an additional analysis (Supp Fig. 1), we asked how much training the pretrained starting point saves. Every 10 epochs, we compared the all-frame MAE of the fine-tuned and from-scratch models, with one rollout per trajectory. We base this comparison on $M_\phi$; $M_{\phi\boldsymbol{u}}$ is shown in Supp Fig. 1 for completeness. The fine-tuned $M_\phi$ reaches the epoch-280 error of its from-scratch counterpart, and stays at or below it from then on, at epoch 90 (95% CI 80–270, bootstrap over trajectories), at the same cost per epoch and not counting the cost of pretraining. At the same epoch, the from-scratch $M_\phi$ has the higher error at 26 of the 28 evaluated epochs (median gap 20%). The confidence interval of the matching epoch is wide because both error curves level off close to the from-scratch value.

## Supp Note 2: Fine-tuned model training curves

Fig. 2 records the training and single-step validation curves of the fine-tuned models.

**Supp Table 1**: **Fine-tuned versus from-scratch models, full sequences, epoch 280.** Columns and corrections as in Supp Table 3; for each field set, $A$ is the fine-tuned and $B$ the from-scratch model, so a positive change means that the from-scratch model has the higher error. $p_{\text{Holm}}$ is corrected over the field sets for the primary metric (all-frame MAE) and over all comparisons of the secondary metrics. Values of $p$ and $p_{\text{Holm}}$ below 0.05 are in bold.

| Metric | Field set | Mean A | Mean B | B/A/tie | Change (95% CI) | $p$ | $p_{\text{Holm}}$ |
| --- | --- | --- | --- | --- | --- | --- | --- |
| all-frame MAE | $M_{\phi}$ | 0.00753 | 0.00846 | 19/81/0 | +16.3% (+11.1, +22.7) | **4.5e-08** | **9.0e-08** |
| | $M_{\phi\boldsymbol{u}}$ | 0.00757 | 0.00864 | 24/76/0 | +12.6% (+8.2, +17.6) | **8.5e-08** | **9.0e-08** |
| | $M_{\phi\mathcal{H}}$ | 0.00724 | 0.00841 | 16/84/0 | +25.4% (+20.1, +30.7) | **2.9e-10** | **8.6e-10** |
| all-frame CPE 0.6 | $M_{\phi}$ | 0.00691 | 0.00763 | 25/75/0 | +14.4% (+8.7, +19.5) | **2.5e-07** | **3.8e-06** |
| | $M_{\phi\boldsymbol{u}}$ | 0.00696 | 0.00782 | 27/73/0 | +9.1% (+4.6, +15.6) | **4.1e-06** | **4.6e-05** |
| | $M_{\phi\mathcal{H}}$ | 0.00666 | 0.00767 | 18/82/0 | +23.9% (+17.9, +29.6) | **6.6e-09** | **1.5e-07** |
| all-frame CPE 0.9 | $M_{\phi}$ | 0.00476 | 0.00527 | 21/79/0 | +10.9% (+8.5, +17.8) | **6.8e-09** | **1.5e-07** |
| | $M_{\phi\boldsymbol{u}}$ | 0.00482 | 0.00530 | 23/77/0 | +7.0% (+4.0, +12.2) | **3.2e-07** | **4.4e-06** |
| | $M_{\phi\mathcal{H}}$ | 0.00466 | 0.00526 | 20/80/0 | +15.8% (+10.3, +25.7) | **1.1e-08** | **2.4e-07** |
| all-frame CPE 0.95 | $M_{\phi}$ | 0.00421 | 0.00476 | 17/83/0 | +15.5% (+8.9, +21.0) | **2.2e-10** | **5.4e-09** |
| | $M_{\phi\boldsymbol{u}}$ | 0.00429 | 0.00463 | 29/71/0 | +7.3% (+3.7, +9.7) | **2.1e-05** | **1.7e-04** |
| | $M_{\phi\mathcal{H}}$ | 0.00409 | 0.00455 | 23/77/0 | +17.3% (+10.4, +20.3) | **1.6e-07** | **2.6e-06** |
| all-frame $\lvert\text{PIE}\rvert$ | $M_{\phi}$ | 1.38 | 1.79 | 14/45/41 | +0.00 (+0.00, +0.33) | **1.4e-04** | **7.1e-04** |
| | $M_{\phi\boldsymbol{u}}$ | 1.31 | 1.78 | 17/46/37 | +0.00 (+0.00, +0.33) | **1.9e-04** | **7.1e-04** |
| | $M_{\phi\mathcal{H}}$ | 1.30 | 1.75 | 18/42/40 | +0.00 (+0.00, +0.33) | **6.8e-04** | **7.1e-04** |
| final-frame MAE | $M_{\phi}$ | 0.02161 | 0.02401 | 31/69/0 | +10.4% (+5.6, +14.9) | **2.2e-05** | **1.7e-04** |
| | $M_{\phi\boldsymbol{u}}$ | 0.02160 | 0.02427 | 29/71/0 | +11.7% (+5.5, +17.2) | **1.2e-05** | **1.1e-04** |
| | $M_{\phi\mathcal{H}}$ | 0.02115 | 0.02466 | 22/78/0 | +18.5% (+12.7, +22.9) | **1.3e-08** | **2.6e-07** |
| final-frame CPE 0.6 | $M_{\phi}$ | 0.02112 | 0.02322 | 34/65/1 | +11.5% (+3.2, +16.0) | **1.7e-04** | **7.1e-04** |
| | $M_{\phi\boldsymbol{u}}$ | 0.02121 | 0.02367 | 33/67/0 | +10.9% (+4.9, +14.5) | **2.0e-04** | **7.1e-04** |
| | $M_{\phi\mathcal{H}}$ | 0.02065 | 0.02382 | 26/74/0 | +14.8% (+11.1, +20.3) | **1.5e-06** | **1.8e-05** |
| final-frame CPE 0.9 | $M_{\phi}$ | 0.01667 | 0.01824 | 24/76/0 | +10.3% (+6.6, +14.2) | **3.3e-07** | **4.4e-06** |
| | $M_{\phi\boldsymbol{u}}$ | 0.01668 | 0.01809 | 27/73/0 | +6.6% (+4.2, +9.2) | **8.9e-06** | **8.9e-05** |
| | $M_{\phi\mathcal{H}}$ | 0.01623 | 0.01841 | 25/75/0 | +15.0% (+8.3, +19.6) | **9.3e-08** | **1.7e-06** |
| final-frame CPE 0.95 | $M_{\phi}$ | 0.01499 | 0.01668 | 21/79/0 | +14.5% (+9.6, +18.8) | **2.0e-08** | **3.9e-07** |
| | $M_{\phi\boldsymbol{u}}$ | 0.01511 | 0.01610 | 31/69/0 | +6.1% (+2.2, +10.0) | **8.5e-05** | **5.1e-04** |
| | $M_{\phi\mathcal{H}}$ | 0.01441 | 0.01617 | 24/76/0 | +12.3% (+7.0, +17.0) | **9.7e-08** | **1.7e-06** |

# Supp Note 3: Instantaneous rollout errors: comparison between fine-tuned models

Fig. 3 presents instantaneous rollout errors, offering details beyond the cumulative time results of Fig. 3 in the main text.

# Supp Note 4: Layer-wise weight changes during fine-tuning

To see if fine-tuning changes the network uniformly or mainly in particular blocks, we compared the fine-tuned weights of each configuration with the pretrained ones. For each processor block, we computed the change $\Delta = W - W_{\text{base}}$ over all of its trainable weights and the relative change $\|\Delta\|/\|W_{\text{base}}\|$, shown for every block in panel c of the latent-drift figure in the main text (Fig. 4).

Over all trainable weights of the network combined, the relative weight change of the six configurations is 0.47–0.60 (per block, 0.40–0.58 for five of them; main text,

**Supp Table 2**: **Paired comparison of the field sets trained from scratch, full sequences, epoch 280.** Both models are trained from scratch. Columns and corrections as in Supp Table 3. Values of $p$ and $p_{\mathrm{Holm}}$ below 0.05 are in bold.

| Metric | A vs B | Mean A | Mean B | B/A/tie | Change (95% CI) | $p$ | $p_{\mathrm{Holm}}$ |
|---|---|---|---|---|---|---|---|
| all-frame MAE | $M_{\phi}$ vs $M_{\phi\boldsymbol{u}}$ | 0.00846 | 0.00864 | 50/50/0 | +0.0% (-4.5, +3.5) | 0.72 | 1 |
| | $M_{\phi}$ vs $M_{\phi\mathcal{H}}$ | 0.00846 | 0.00841 | 56/44/0 | -1.6% (-4.5, +1.9) | 0.59 | 1 |
| | $M_{\phi\boldsymbol{u}}$ vs $M_{\phi\mathcal{H}}$ | 0.00864 | 0.00841 | 51/49/0 | -0.1% (-2.9, +3.8) | 0.9 | 1 |
| all-frame CPE 0.6 | $M_{\phi}$ vs $M_{\phi\boldsymbol{u}}$ | 0.00763 | 0.00782 | 50/50/0 | -0.1% (-4.6, +3.9) | 0.98 | 1 |
| | $M_{\phi}$ vs $M_{\phi\mathcal{H}}$ | 0.00763 | 0.00767 | 48/52/0 | +0.2% (-3.3, +3.2) | 0.95 | 1 |
| | $M_{\phi\boldsymbol{u}}$ vs $M_{\phi\mathcal{H}}$ | 0.00782 | 0.00767 | 52/48/0 | -0.4% (-4.8, +3.4) | 0.9 | 1 |
| all-frame CPE 0.9 | $M_{\phi}$ vs $M_{\phi\boldsymbol{u}}$ | 0.00527 | 0.00530 | 57/43/0 | -1.2% (-4.5, +0.4) | 0.24 | 1 |
| | $M_{\phi}$ vs $M_{\phi\mathcal{H}}$ | 0.00527 | 0.00526 | 59/41/0 | -2.5% (-4.2, +0.3) | 0.22 | 1 |
| | $M_{\phi\boldsymbol{u}}$ vs $M_{\phi\mathcal{H}}$ | 0.00530 | 0.00526 | 51/49/0 | -0.1% (-3.3, +3.3) | 0.73 | 1 |
| all-frame CPE 0.95 | $M_{\phi}$ vs $M_{\phi\boldsymbol{u}}$ | 0.00476 | 0.00463 | 67/33/0 | -4.7% (-7.7, -1.9) | **0.0075** | 0.16 |
| | $M_{\phi}$ vs $M_{\phi\mathcal{H}}$ | 0.00476 | 0.00455 | 67/33/0 | -8.3% (-10.6, -3.3) | **5.2e-04** | **0.013** |
| | $M_{\phi\boldsymbol{u}}$ vs $M_{\phi\mathcal{H}}$ | 0.00463 | 0.00455 | 53/47/0 | -0.9% (-3.9, +2.0) | 0.71 | 1 |
| all-frame $\lvert\mathrm{PIE}\rvert$ | $M_{\phi}$ vs $M_{\phi\boldsymbol{u}}$ | 1.79 | 1.78 | 33/35/32 | +0.00 (+0.00, +0.00) | 0.82 | 1 |
| | $M_{\phi}$ vs $M_{\phi\mathcal{H}}$ | 1.79 | 1.75 | 36/32/32 | +0.00 (+0.00, +0.00) | 0.52 | 1 |
| | $M_{\phi\boldsymbol{u}}$ vs $M_{\phi\mathcal{H}}$ | 1.78 | 1.75 | 40/30/30 | +0.00 (-0.17, +0.00) | 0.49 | 1 |
| final-frame MAE | $M_{\phi}$ vs $M_{\phi\boldsymbol{u}}$ | 0.02401 | 0.02427 | 53/47/0 | -1.0% (-4.4, +4.2) | 0.76 | 1 |
| | $M_{\phi}$ vs $M_{\phi\mathcal{H}}$ | 0.02401 | 0.02466 | 47/53/0 | +0.7% (-3.2, +6.2) | 0.5 | 1 |
| | $M_{\phi\boldsymbol{u}}$ vs $M_{\phi\mathcal{H}}$ | 0.02427 | 0.02466 | 43/57/0 | +4.5% (-1.0, +8.9) | 0.21 | 1 |
| final-frame CPE 0.6 | $M_{\phi}$ vs $M_{\phi\boldsymbol{u}}$ | 0.02322 | 0.02367 | 50/50/0 | +0.1% (-4.6, +5.1) | 0.91 | 1 |
| | $M_{\phi}$ vs $M_{\phi\mathcal{H}}$ | 0.02322 | 0.02382 | 47/53/0 | +0.4% (-2.1, +4.8) | 0.53 | 1 |
| | $M_{\phi\boldsymbol{u}}$ vs $M_{\phi\mathcal{H}}$ | 0.02367 | 0.02382 | 47/53/0 | +2.1% (-3.8, +8.3) | 0.59 | 1 |
| final-frame CPE 0.9 | $M_{\phi}$ vs $M_{\phi\boldsymbol{u}}$ | 0.01824 | 0.01809 | 56/44/0 | -2.0% (-6.2, +1.7) | 0.24 | 1 |
| | $M_{\phi}$ vs $M_{\phi\mathcal{H}}$ | 0.01824 | 0.01841 | 51/47/2 | -0.2% (-4.4, +4.2) | 0.85 | 1 |
| | $M_{\phi\boldsymbol{u}}$ vs $M_{\phi\mathcal{H}}$ | 0.01809 | 0.01841 | 44/56/0 | +2.6% (-2.6, +6.1) | 0.18 | 1 |
| final-frame CPE 0.95 | $M_{\phi}$ vs $M_{\phi\boldsymbol{u}}$ | 0.01668 | 0.01610 | 65/33/2 | -4.6% (-8.1, -1.6) | **0.0036** | 0.083 |
| | $M_{\phi}$ vs $M_{\phi\mathcal{H}}$ | 0.01668 | 0.01617 | 66/34/0 | -7.5% (-9.7, -2.5) | **0.015** | 0.32 |
| | $M_{\phi\boldsymbol{u}}$ vs $M_{\phi\mathcal{H}}$ | 0.01610 | 0.01617 | 50/50/0 | +0.0% (-3.4, +4.7) | 0.71 | 1 |

Fig. 4c). This means the weights of every block change by a large fraction of their pretrained norm, not only those of a few blocks. The absolute change per weight, $\mathrm{RMS}(\Delta)$, grows with depth; it is 1.30–1.51 times larger in the last eight blocks than in the first eight (Supp Fig. 4, left). The pretrained weights also grow with depth, by a factor of 1.28 over the same blocks (Supp Fig. 4, right). Because every block has the same number of parameters, most of the growth in $\mathrm{RMS}(\Delta)$ reflects the larger pretrained weights. After normalizing by the pretrained weights, the relative change increases only by a factor of 1.02–1.18 from the first to the last eight blocks, with the sharpest rise in the final few blocks.

The direction of the change is shared across configurations only in the earliest blocks. The cosine between the weight changes of each pair of configurations, averaged over the 15 pairs, peaks at 0.22 near block 2 and falls to 0.019 by block 39 (main text, Fig. 4d). The six models thus make similar adjustments to the early blocks and diverge with depth; the pruned-sequence $M_{\phi\mathcal{H}}$ changes most at every block (main text, Fig. 4c).

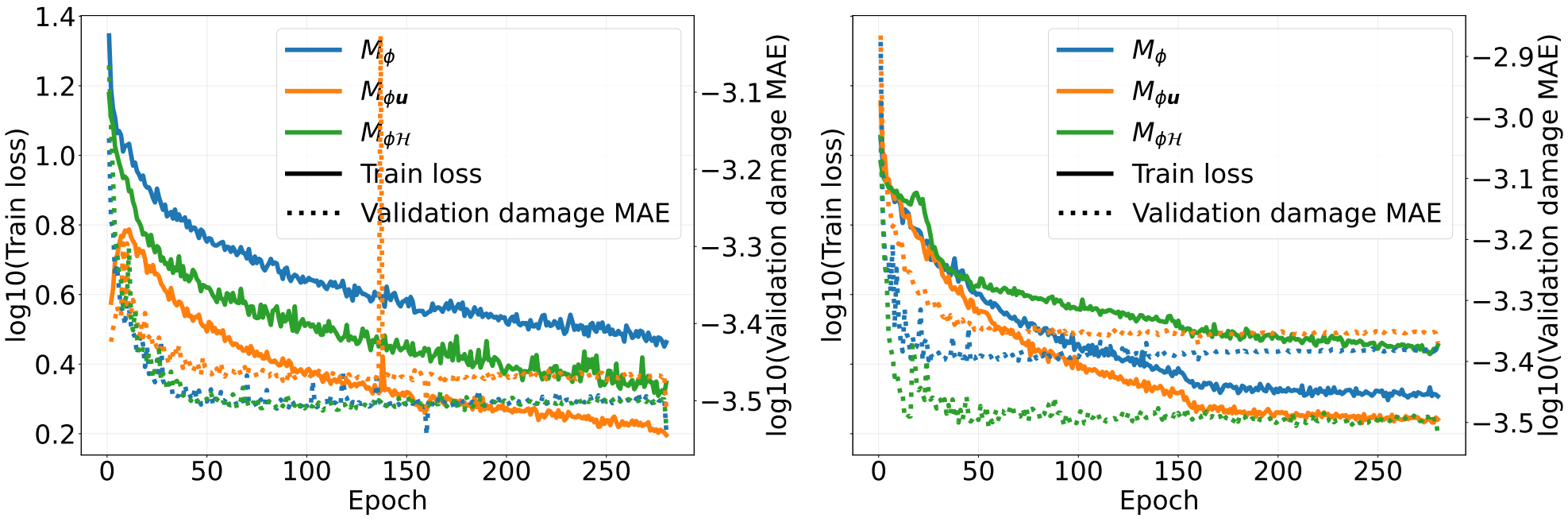


**Supp Fig. 2**: **Training loss and single-step validation MAE against training epoch.** For the full-sequence (left) and pruned-sequence (right) regimes: the training loss (solid, left axis; MAE between normalized increments over all output channels, scaled by $\lambda = 100$) and the single-step held-out validation MAE of the physical damage field (dashed, right axis). Because the training loss is averaged over all predicted channels in normalized increment space, its absolute value is not comparable across field sets or with the validation MAE. Color denotes the field set: damage only ($M_{\phi}$), damage and displacement ($M_{\phi \boldsymbol{u}}$), and damage and history ($M_{\phi \mathcal{H}}$).

# Supp Note 5: Performance of the pretrained model without fine-tuning

The base pretrained Walrus model does not natively support any of the physical fields considered here, including the damage field $\phi$. Consequently, each evaluated model is constructed by augmenting the base checkpoint with a new field-embedding layer. The three configurations embed the damage field alone, $M_{\phi}$; the damage and displacement fields, $M_{\phi \boldsymbol{u}}$; or the damage and history fields, $M_{\phi \mathcal{H}}$. The remaining model parameters are initialized from the same base pretrained Walrus checkpoint.

We consider two initialization strategies for the newly introduced field-embedding layer. In the first experiment, shown in Supp Fig. 5, the embedding layer for each field configuration is initialized using the model's standard weight-initialization procedure. The augmented models are then evaluated directly, without fine-tuning. Because none of the physical-field embeddings has been trained, this experiment measures how the pretrained backbone behaves when it receives the new physical inputs through randomly initialized projections.

In the second experiment, shown in Supp Fig. 6, the newly introduced field-embedding layer is initialized using the corresponding weights from the fully fine-tuned $M_{\phi}$, $M_{\phi \boldsymbol{u}}$, or $M_{\phi \mathcal{H}}$ checkpoint. All remaining parameters are retained from the base pretrained Walrus checkpoint, and inference is again performed without additional training.

The comparison between these experiments isolates the contribution of the learned physical-field embeddings from adaptation elsewhere in the network. In practice, however, the difference between the standard-initialization and transplanted-embedding

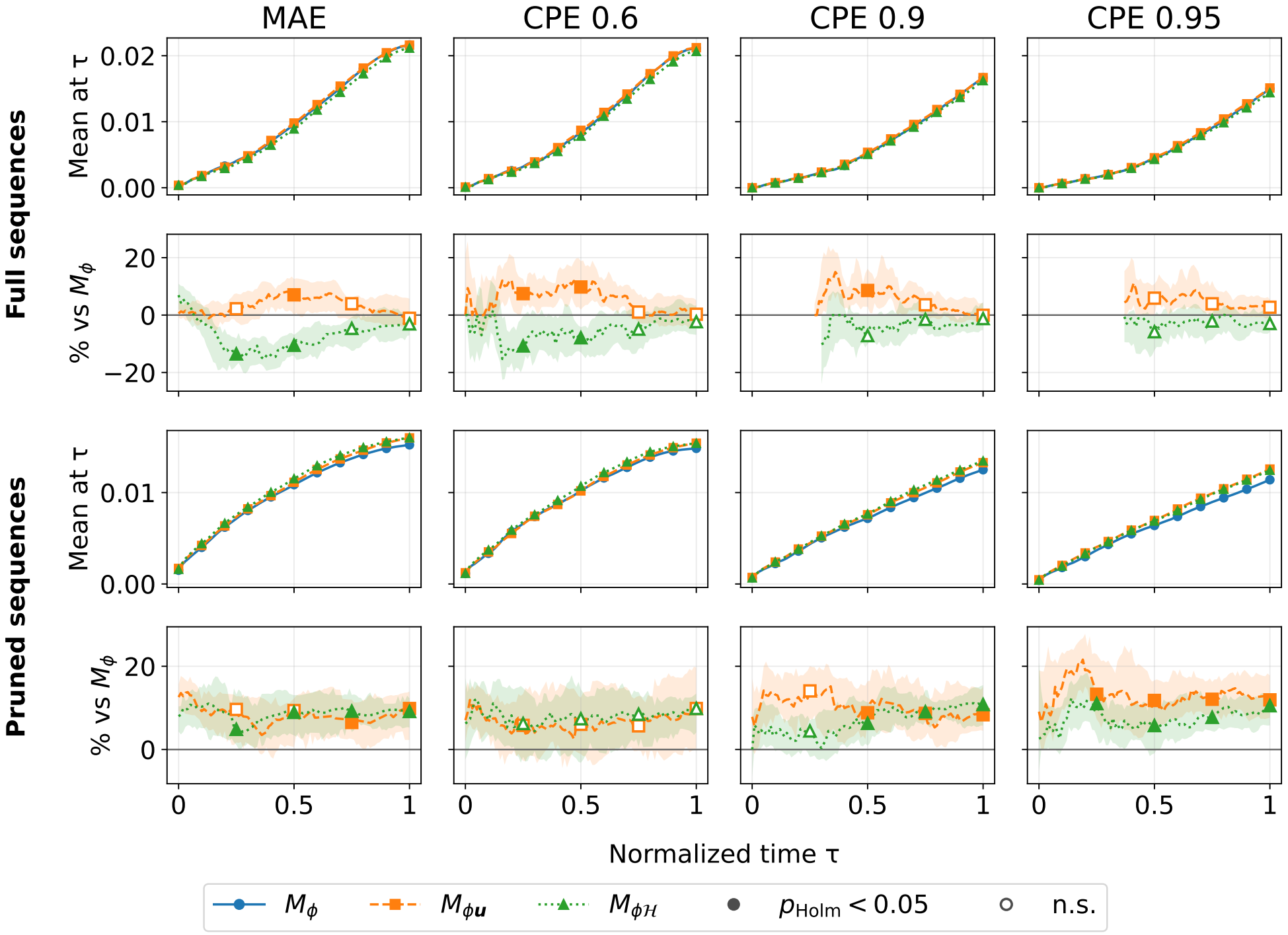


**Supp Fig. 3**: **Instantaneous rollout error against normalized time.** Columns: damage MAE and CPE at $\theta = 0.6$, 0.9 and 0.95. Rows: full sequences, mean error (first) and median per-trajectory change relative to $M_\phi$ (second); pruned sequences, the same (third and fourth). Each row shares its vertical axis. Per-trajectory errors are the means over three rollouts; shaded bands are 95% bootstrap confidence intervals of the median change, drawn where at least 50 trajectories have a nonzero error, so the relative curves of the high-threshold CPE begin later. Markers at $\tau = 0.25$, 0.5, 0.75 and 1 show the paired tests against $M_\phi$; filled markers indicate $p_{\mathrm{Holm}} < 0.05$. Each model has its own color, marker and line style.

experiments is negligible: the corresponding error curves are virtually indistinguishable between Supp Figs. 5 and 6. For every field set and both strategies, the all-frame damage MAE is about 0.033 on full and 0.029 on pruned sequences, roughly four and three times that of the fine-tuned models. In both cases, the models converge to a persistence prediction, in which the current damage state is propagated nearly unchanged. The pretrained Walrus model has not learned the dynamics of damage evolution that represents crack propagation. Because the two initialization strategies consequently produce nearly identical predictions, they also yield nearly identical error metrics. This result indicates that transplanting the learned field-embedding weights alone is insufficient to recover the behavior of the fully fine-tuned models. Effective use of the physical fields therefore requires co-adaptation of the field embedding and the downstream processor blocks.

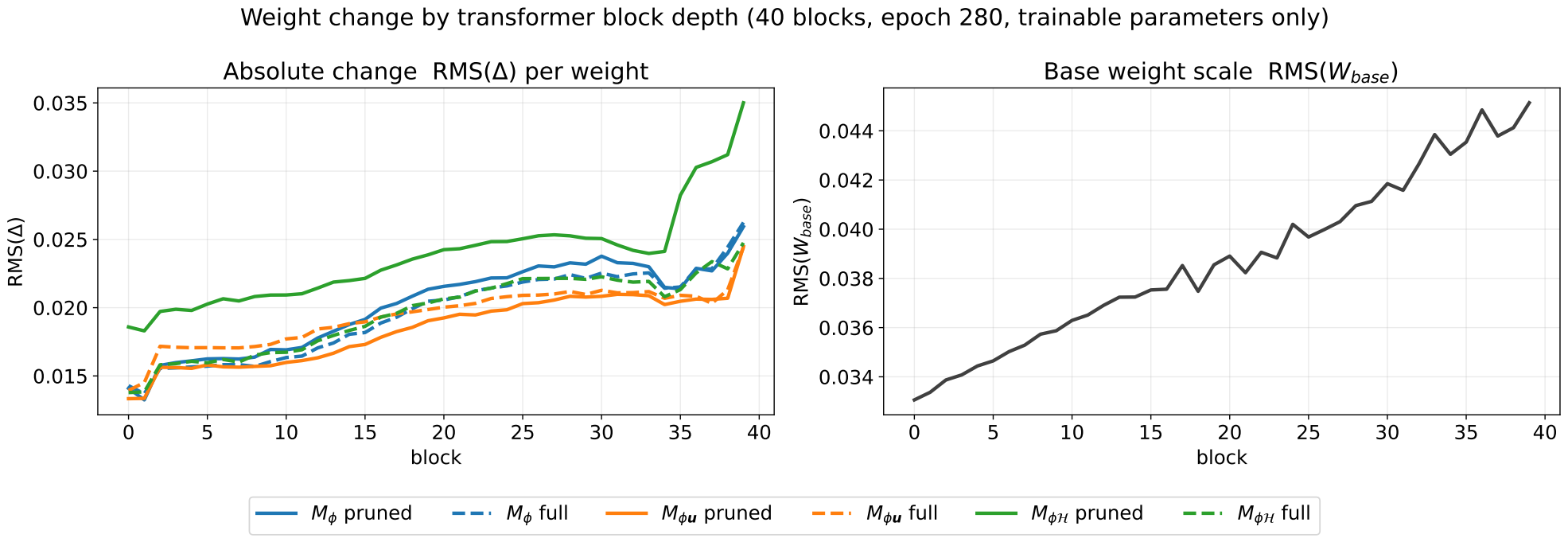


**Supp Fig. 4**: **Weight changes from fine-tuning, by processor block.** Left: root-mean-square change per weight, $\mathrm{RMS}(\Delta)$, between the pretrained and the fine-tuned (epoch 280) weights of each block, for the six configurations; color denotes the field set and line style the sequence type. Right: root-mean-square of the pretrained weights, $\mathrm{RMS}(W_{\mathrm{base}})$, by block. Only trainable parameters are included.

## Supp Note 6: Population statistics of the latent drift

For each full-sequence model and each of the 100 held-out trajectories, the normalized latent drift of the final processor block (main text, Fig. 5d) is averaged over the analysed window, the first 100 predicted steps, and over its first and second halves. Pairs of models are compared with the paired Wilcoxon signed-rank test, Holm-corrected over five comparisons: the three pairs of field sets and, for $M_{\phi}$ and $M_{\phi \boldsymbol{u}}$, fine-tuned versus from scratch. Over the whole window, the median of the per-trajectory mean drift is 0.68 for $M_{\phi \mathcal{H}}$, 0.96 for $M_{\phi}$ and 1.03 for $M_{\phi \boldsymbol{u}}$. $M_{\phi \mathcal{H}}$ drifts less than $M_{\phi}$ on 86 and less than $M_{\phi \boldsymbol{u}}$ on 92 of the 100 trajectories ($p_{\mathrm{Holm}} = 6 \times 10^{-13}$ and $7 \times 10^{-16}$); $M_{\phi}$ and $M_{\phi \boldsymbol{u}}$ do not differ ($p_{\mathrm{Holm}} = 0.92$). The separation between $M_{\phi \mathcal{H}}$ and $M_{\phi}$ is larger in the first half of the window, where $M_{\phi \mathcal{H}}$ drifts less on 93 trajectories, than in the second half (78 trajectories); both remain significant ($p_{\mathrm{Holm}} \leq 2 \times 10^{-9}$).

## Supp Note 7: Layer- and time-resolved latent drift

Supp Fig. 7 compares the processor representations obtained during autoregressive rollout with those obtained under teacher forcing. For each predicted timestep $t$, processor block $b$, and mixing stage $s \in \{\text{temporal}, \text{spatial}\}$, we compute the relative $L_2$ drift

$$D_s(b,t) = \frac{\left\| \boldsymbol{h}_s^{\mathrm{AR}}(b,t) - \boldsymbol{h}_s^{\mathrm{TF}}(b,t) \right\|_2}{\left\| \boldsymbol{h}_s^{\mathrm{TF}}(b,t) \right\|_2}, \tag{1}$$

where $\boldsymbol{h}_s^{\mathrm{AR}}(b,t)$ and $\boldsymbol{h}_s^{\mathrm{TF}}(b,t)$ denote the autoregressive and teacher-forced activations, respectively. The norms are evaluated over the entire stored activation tensor, including its batch, temporal, channel, and spatial dimensions. The wireframes show $D_s(b,t)$ as a function of processor block and predicted timestep for the temporal-mixing and spatial-mixing activations. The black markers identify the block with the largest drift

at each timestep,

$$b_s^*(t) = \underset{b}{\arg\max}\, D_s(b,t), \tag{2}$$

while the red curve follows the drift of the block that is the mode of the peak drift maxima,

$$\widehat{b}_s = \underset{t}{\mathrm{mode}}[b_s^*(t)]\,. \tag{3}$$

Across all three models, block 36 is the mode of the peak drift maxima for the temporal-mixing activations and block 35 is the mode of the peak drift maxima for the spatial-mixing activations.

Several trends are apparent in Supp Fig. 7. First, for this trajectory, $M_{\phi}$ exhibits greater latent drift from the teacher-forced latents than $M_{\phi \boldsymbol{u}}$ and $M_{\phi \mathcal{H}}$. Over all 100 held-out trajectories, at the final processor block, $M_{\phi \mathcal{H}}$ drifts least and $M_{\phi}$ and $M_{\phi \boldsymbol{u}}$ do not differ (main text, Fig. 5), so the single-trajectory ordering of $M_{\phi}$ and $M_{\phi \boldsymbol{u}}$ should not be generalized.

Second, the drift is generally smaller at earlier predicted timesteps and in earlier processor blocks. The timestep dependence is expected: at the beginning of a rollout, there is practically no change in the damage field, leaving less opportunity for autoregressive errors to accumulate. The relatively small drift in the early processor blocks may reflect their role in extracting more general or low-level features that are shared between teacher-forced and autoregressive inputs. In contrast, later blocks may encode increasingly complex task- and rollout-specific representations and are therefore more sensitive to accumulated prediction errors.

Third, the drift increases sharply near the onset of propagation. This coincidence indicates that the transition from the pre-crack regime to active crack propagation constitutes a substantial distributional change in the latent dynamics. Once fracture begins, small differences between predicted and reference states can be amplified through autoregressive feedback, producing the observed rapid separation from the teacher-forced representations.

Finally, the mode of the maximum drift is near blocks 35–36 and the drift then decreases markedly over the remaining blocks, particularly blocks 36–39. This behavior is consistent with the weight-delta analysis in Supp Fig. 4, where the final blocks undergo the largest absolute parameter updates, although relative to the pretrained weights the change grows only modestly with depth. Taken together, these observations suggest that much of the task-specific adaptation is concentrated in the final processor blocks. In particular, the reduction in latent drift after its late-block maximum is consistent with the final layers learning transformations that partially reconcile the autoregressive representations with the teacher-forced representation manifold. This interpretation should be viewed as a mechanistic hypothesis rather than direct evidence that larger parameter updates necessarily correspond to better learning.

# Supp Note 8: Paired analysis across validation trajectories

The distributions of the final-frame error of the three field sets are shown in Supp Fig. 8. For each of the 100 held-out trajectories, we computed the paired differences in final-frame error between the three field sets (Supp Fig. 9). Each per-trajectory error is the mean over three rollouts. On full sequences the paired final-frame differences are centered near zero for all three pairs and all metrics, in agreement with Supp Table 3, in which no final-frame comparison is significant. The differences between the full-sequence field sets appear in the all-frame errors (Supp Table 3: $M_{\phi\mathcal{H}}$ lower than $M_{\phi}$ by 6.2% and than $M_{\phi\boldsymbol{u}}$ by 8.0%). On pruned sequences the differences of $M_{\phi}$ from the two multi-field models are mostly negative, that is, $M_{\phi}$ has the lower error on most trajectories, most clearly in the CPE at $\theta = 0.9$ and 0.95 (Supp Table 4), while $M_{\phi\boldsymbol{u}}$ and $M_{\phi\mathcal{H}}$ do not differ. The propagation instant is predicted equally well by the three field sets on full sequences, and is exact for almost every pruned trajectory.

The box plots also show that, as the threshold rises from $\theta = 0.6$ to 0.9 and 0.95, the CPE and its spread decrease for every model. Part of this decrease is expected, since fewer pixels exceed a higher threshold. The rest of the decrease shows that the errors are concentrated in partially damaged regions, at intermediate values of $\phi$, rather than in the fully cracked domain.

Among the secondary metrics, $M_{\phi\mathcal{H}}$ has a lower all-frame CPE than $M_{\phi\boldsymbol{u}}$ at all three thresholds, but none separates $M_{\phi\mathcal{H}}$ from $M_{\phi}$. In particular, their all-frame CPE at $\theta = 0.9$ and 0.95 does not differ detectably, so we find no evidence that the lower MAE of $M_{\phi\mathcal{H}}$ comes from placing the crack differently. At the final frame, no comparison is significant (Supp Table 3).

The statistical test summarized in Table 1 of the main text and in Supp Table 3, the Wilcoxon signed-rank test with Holm correction, is described in “Statistical analysis” in the Methods of the main text.

# Supp Note 9: Learning the onset of propagation: full and pruned sequences

All three full-sequence models reproduce the loading stage (Fig. 10, left column): before the onset of propagation the MAE remains close to zero and the CPE is zero at every threshold. The MAE departs from zero shortly after onset, and the CPE follows slightly later, since a misplaced crack appears in the binarized field only once its damage exceeds $\theta$. The mean errors then grow steadily over the propagation stage to the final frame, while the maximum errors rise steeply early in propagation and then somewhat flatten. The full-sequence rollout error therefore arises only once propagation begins, and accumulates throughout it.

The three PIE distributions are similar (Supp Fig. 8, left): the IQRs lie within about two time steps of the true onset, and the PIE is mostly positive, so all three models tend to predict the onset slightly late. In the paired comparison, the three full-sequence models predict the onset of propagation equally well, within about 1.3–1.4 time steps on average (Supp Table 3).

**Supp Table 3**: **Paired comparisons of rollout error between the full-sequence field sets, all metrics and pairs, epoch 280.** Pairwise comparisons over $n = 100$ paired trajectories; each per-trajectory error is the mean over three rollouts. All-frame errors are averaged over the predicted frames of a rollout, final-frame errors are those of its last frame, and $|PIE|$ is the magnitude of the propagation instant error in time steps. Means are averages over trajectories with equal weight. “$B/A$/tie” counts the trajectories on which the second model ($B$) had lower error, the first model ($A$) had lower error, or the two were equal. Change is the median per-trajectory change in the error of $B$ relative to $A$ (negative: $B$ has lower error; for $|PIE|$, the difference in time steps), with its 95% bootstrap confidence interval. $p$ is the two-sided Wilcoxon signed-rank test; $p_{\text{Holm}}$ is Holm-corrected over the three pairs for the primary metric (all-frame MAE) and over all comparisons of the secondary metrics. Table 1 of the main text lists a subset of these rows, together with the same comparisons at four normalized times; the pruned-sequence comparisons are in Supp Table 4. Values of $p$ and $p_{\text{Holm}}$ below 0.05 are in bold.

| Metric | A vs B | Mean A | Mean B | B/A/tie | Change (95% CI) | $p$ | $p_{\text{Holm}}$ |
|---|---|---|---|---|---|---|---|
| all-frame MAE | $M_{\phi}$ vs $M_{\phi\boldsymbol{u}}$ | 0.00753 | 0.00757 | 43/57/0 | +2.7% (-0.5, +7.5) | 0.21 | 0.21 |
| | $M_{\phi}$ vs $M_{\phi\mathcal{H}}$ | 0.00753 | 0.00724 | 60/40/0 | -6.2% (-8.6, -1.3) | **0.019** | **0.037** |
| | $M_{\phi\boldsymbol{u}}$ vs $M_{\phi\mathcal{H}}$ | 0.00757 | 0.00724 | 71/29/0 | -8.0% (-12.7, -3.9) | **1.1e-04** | **3.4e-04** |
| all-frame CPE 0.6 | $M_{\phi}$ vs $M_{\phi\boldsymbol{u}}$ | 0.00691 | 0.00696 | 39/61/0 | +3.8% (+0.2, +7.8) | 0.14 | 1 |
| | $M_{\phi}$ vs $M_{\phi\mathcal{H}}$ | 0.00691 | 0.00666 | 57/43/0 | -3.2% (-8.5, +1.3) | 0.18 | 1 |
| | $M_{\phi\boldsymbol{u}}$ vs $M_{\phi\mathcal{H}}$ | 0.00696 | 0.00666 | 73/27/0 | -8.3% (-12.6, -2.9) | **1.7e-04** | **0.004** |
| all-frame CPE 0.9 | $M_{\phi}$ vs $M_{\phi\boldsymbol{u}}$ | 0.00476 | 0.00482 | 43/57/0 | +3.6% (-1.7, +7.5) | 0.053 | 0.92 |
| | $M_{\phi}$ vs $M_{\phi\mathcal{H}}$ | 0.00476 | 0.00466 | 60/40/0 | -3.3% (-7.4, -0.0) | 0.18 | 1 |
| | $M_{\phi\boldsymbol{u}}$ vs $M_{\phi\mathcal{H}}$ | 0.00482 | 0.00466 | 68/32/0 | -6.6% (-10.0, -4.4) | **7.1e-04** | **0.016** |
| all-frame CPE 0.95 | $M_{\phi}$ vs $M_{\phi\boldsymbol{u}}$ | 0.00421 | 0.00429 | 40/60/0 | +3.6% (+0.0, +6.6) | **0.036** | 0.7 |
| | $M_{\phi}$ vs $M_{\phi\mathcal{H}}$ | 0.00421 | 0.00409 | 59/41/0 | -4.6% (-9.8, +1.5) | 0.11 | 1 |
| | $M_{\phi\boldsymbol{u}}$ vs $M_{\phi\mathcal{H}}$ | 0.00429 | 0.00409 | 73/26/1 | -7.4% (-10.1, -4.5) | **1.7e-04** | **0.004** |
| all-frame $\lvert\text{PIE}\rvert$ | $M_{\phi}$ vs $M_{\phi\boldsymbol{u}}$ | 1.38 | 1.31 | 23/27/50 | +0.00 (+0.00, +0.00) | 0.5 | 1 |
| | $M_{\phi}$ vs $M_{\phi\mathcal{H}}$ | 1.38 | 1.30 | 27/27/46 | +0.00 (+0.00, +0.00) | 0.57 | 1 |
| | $M_{\phi\boldsymbol{u}}$ vs $M_{\phi\mathcal{H}}$ | 1.31 | 1.30 | 32/25/43 | +0.00 (+0.00, +0.00) | 0.47 | 1 |
| final-frame MAE | $M_{\phi}$ vs $M_{\phi\boldsymbol{u}}$ | 0.02161 | 0.02160 | 54/46/0 | -1.1% (-5.0, +5.7) | 0.78 | 1 |
| | $M_{\phi}$ vs $M_{\phi\mathcal{H}}$ | 0.02161 | 0.02115 | 56/44/0 | -3.1% (-7.4, +1.4) | 0.14 | 1 |
| | $M_{\phi\boldsymbol{u}}$ vs $M_{\phi\mathcal{H}}$ | 0.02160 | 0.02115 | 64/36/0 | -4.3% (-6.8, -1.4) | 0.051 | 0.92 |
| final-frame CPE 0.6 | $M_{\phi}$ vs $M_{\phi\boldsymbol{u}}$ | 0.02112 | 0.02121 | 49/50/1 | +0.3% (-3.7, +5.1) | 0.89 | 1 |
| | $M_{\phi}$ vs $M_{\phi\mathcal{H}}$ | 0.02112 | 0.02065 | 57/43/0 | -2.3% (-7.1, +3.3) | 0.32 | 1 |
| | $M_{\phi\boldsymbol{u}}$ vs $M_{\phi\mathcal{H}}$ | 0.02121 | 0.02065 | 62/36/2 | -4.2% (-9.5, -0.4) | **0.035** | 0.7 |
| final-frame CPE 0.9 | $M_{\phi}$ vs $M_{\phi\boldsymbol{u}}$ | 0.01667 | 0.01668 | 50/50/0 | -0.1% (-3.1, +4.1) | 0.75 | 1 |
| | $M_{\phi}$ vs $M_{\phi\mathcal{H}}$ | 0.01667 | 0.01623 | 52/48/0 | -1.2% (-5.2, +4.4) | 0.22 | 1 |
| | $M_{\phi\boldsymbol{u}}$ vs $M_{\phi\mathcal{H}}$ | 0.01668 | 0.01623 | 59/41/0 | -4.7% (-7.5, +0.7) | 0.063 | 0.95 |
| final-frame CPE 0.95 | $M_{\phi}$ vs $M_{\phi\boldsymbol{u}}$ | 0.01499 | 0.01511 | 43/56/1 | +2.7% (-0.9, +5.6) | 0.2 | 1 |
| | $M_{\phi}$ vs $M_{\phi\mathcal{H}}$ | 0.01499 | 0.01441 | 55/43/2 | -2.9% (-6.0, +0.7) | 0.051 | 0.92 |
| | $M_{\phi\boldsymbol{u}}$ vs $M_{\phi\mathcal{H}}$ | 0.01511 | 0.01441 | 63/37/0 | -4.4% (-9.6, -1.2) | **0.0052** | 0.11 |

The pruned-sequence distributions also overlap substantially (Supp Fig. 8, right), and, as for the full sequences, the CPE and its spread decrease for each model as $\theta$ increases. Here, however, $M_{\phi}$ has the lowest median and upper quartile of the MAE and of the CPE at $\theta = 0.9$ and 0.95. For the pruned sequences the ground-truth onset of propagation is prior to the first predicted frame, so the PIE cannot be negative; it is zero for every trajectory except one, for which $M_{\phi\boldsymbol{u}}$ predicts the onset about four time steps late.

**Supp Table 4**: **Paired comparisons of rollout error between the pruned-sequence field sets.** Columns and corrections as in Supp Table 3: $n = 100$ trajectories, each error the mean over three rollouts; change is the median per-trajectory change of $B$ relative to $A$ with its 95% bootstrap confidence interval; $p_{\mathrm{Holm}}$ is corrected over the three pairs for the primary metric (all-frame MAE) and over all comparisons of the secondary metrics. On pruned sequences the ground-truth onset is the first predicted frame, so $|PIE|$ is zero for almost every trajectory. Values of $p$ and $p_{\mathrm{Holm}}$ below 0.05 are in bold.

| Metric | A vs B | Mean A | Mean B | B/A/tie | Change (95% CI) | $p$ | $p_{\mathrm{Holm}}$ |
|---|---|---|---|---|---|---|---|
| all-frame MAE | $M_{\phi}$ vs $M_{\phi\boldsymbol{u}}$ | 0.00953 | 0.00983 | 36/64/0 | +8.0% (+3.7, +13.3) | **0.01** | **0.025** |
| | $M_{\phi}$ vs $M_{\phi\mathcal{H}}$ | 0.00953 | 0.01009 | 35/65/0 | +9.6% (+2.7, +13.5) | **0.0084** | **0.025** |
| | $M_{\phi\boldsymbol{u}}$ vs $M_{\phi\mathcal{H}}$ | 0.00983 | 0.01009 | 48/52/0 | +0.7% (-3.7, +6.1) | 0.88 | 0.88 |
| all-frame CPE 0.6 | $M_{\phi}$ vs $M_{\phi\boldsymbol{u}}$ | 0.00902 | 0.00913 | 38/62/0 | +8.9% (+1.7, +15.3) | 0.073 | 0.93 |
| | $M_{\phi}$ vs $M_{\phi\mathcal{H}}$ | 0.00902 | 0.00942 | 41/59/0 | +7.5% (-0.8, +13.6) | 0.074 | 0.93 |
| | $M_{\phi\boldsymbol{u}}$ vs $M_{\phi\mathcal{H}}$ | 0.00913 | 0.00942 | 44/56/0 | +2.6% (-3.6, +6.3) | 0.77 | 1 |
| all-frame CPE 0.9 | $M_{\phi}$ vs $M_{\phi\boldsymbol{u}}$ | 0.00671 | 0.00707 | 36/64/0 | +9.4% (+4.9, +15.5) | **0.0012** | **0.02** |
| | $M_{\phi}$ vs $M_{\phi\mathcal{H}}$ | 0.00671 | 0.00720 | 27/73/0 | +8.2% (+4.7, +10.7) | **1.5e-04** | **0.0031** |
| | $M_{\phi\boldsymbol{u}}$ vs $M_{\phi\mathcal{H}}$ | 0.00707 | 0.00720 | 54/46/0 | -1.5% (-3.5, +3.0) | 0.95 | 1 |
| all-frame CPE 0.95 | $M_{\phi}$ vs $M_{\phi\boldsymbol{u}}$ | 0.00595 | 0.00655 | 28/72/0 | +14.5% (+8.8, +18.0) | **1.1e-07** | **2.6e-06** |
| | $M_{\phi}$ vs $M_{\phi\mathcal{H}}$ | 0.00595 | 0.00648 | 29/71/0 | +7.8% (+4.8, +11.3) | **1.6e-05** | **3.4e-04** |
| | $M_{\phi\boldsymbol{u}}$ vs $M_{\phi\mathcal{H}}$ | 0.00655 | 0.00648 | 59/41/0 | -3.8% (-8.2, +0.7) | 0.12 | 1 |
| all-frame $\lvert\mathrm{PIE}\rvert$ | $M_{\phi}$ vs $M_{\phi\boldsymbol{u}}$ | 0.00 | 0.04 | 0/1/99 | +0.00 (+0.00, +0.00) | 0.32 | 1 |
| | $M_{\phi}$ vs $M_{\phi\mathcal{H}}$ | 0.00 | 0.00 | 0/0/100 | +0.00 (+0.00, +0.00) | 1 | 1 |
| | $M_{\phi\boldsymbol{u}}$ vs $M_{\phi\mathcal{H}}$ | 0.04 | 0.00 | 1/0/99 | +0.00 (+0.00, +0.00) | 0.32 | 1 |
| final-frame MAE | $M_{\phi}$ vs $M_{\phi\boldsymbol{u}}$ | 0.01507 | 0.01582 | 34/66/0 | +10.0% (+3.4, +14.0) | **0.011** | 0.17 |
| | $M_{\phi}$ vs $M_{\phi\mathcal{H}}$ | 0.01507 | 0.01585 | 32/68/0 | +9.1% (+5.1, +12.6) | **0.0063** | 0.1 |
| | $M_{\phi\boldsymbol{u}}$ vs $M_{\phi\mathcal{H}}$ | 0.01582 | 0.01585 | 48/52/0 | +2.6% (-3.7, +6.0) | 0.77 | 1 |
| final-frame CPE 0.6 | $M_{\phi}$ vs $M_{\phi\boldsymbol{u}}$ | 0.01469 | 0.01525 | 39/61/0 | +11.3% (+0.4, +20.0) | 0.071 | 0.93 |
| | $M_{\phi}$ vs $M_{\phi\mathcal{H}}$ | 0.01469 | 0.01524 | 34/66/0 | +10.0% (+3.5, +13.5) | **0.014** | 0.2 |
| | $M_{\phi\boldsymbol{u}}$ vs $M_{\phi\mathcal{H}}$ | 0.01525 | 0.01524 | 49/49/2 | +0.0% (-7.5, +7.4) | 0.99 | 1 |
| final-frame CPE 0.9 | $M_{\phi}$ vs $M_{\phi\boldsymbol{u}}$ | 0.01237 | 0.01315 | 35/65/0 | +9.1% (+4.7, +15.1) | **5.2e-04** | **0.0093** |
| | $M_{\phi}$ vs $M_{\phi\mathcal{H}}$ | 0.01237 | 0.01333 | 29/71/0 | +10.9% (+6.3, +15.4) | **3.6e-04** | **0.0068** |
| | $M_{\phi\boldsymbol{u}}$ vs $M_{\phi\mathcal{H}}$ | 0.01315 | 0.01333 | 51/49/0 | -0.9% (-4.7, +3.4) | 0.82 | 1 |
| final-frame CPE 0.95 | $M_{\phi}$ vs $M_{\phi\boldsymbol{u}}$ | 0.01129 | 0.01246 | 26/73/1 | +12.5% (+7.8, +17.8) | **1.2e-07** | **2.7e-06** |
| | $M_{\phi}$ vs $M_{\phi\mathcal{H}}$ | 0.01129 | 0.01233 | 28/71/1 | +10.7% (+6.1, +13.4) | **1.1e-05** | **2.4e-04** |
| | $M_{\phi\boldsymbol{u}}$ vs $M_{\phi\mathcal{H}}$ | 0.01246 | 0.01233 | 59/39/2 | -4.4% (-8.7, +0.0) | 0.17 | 1 |

The pruned sequences reverse the ranking (Supp Table 4). The damage-only model has the lowest all-frame MAE, that of $M_{\phi\boldsymbol{u}}$ and $M_{\phi\mathcal{H}}$ being higher by 8.0% and 9.6%, and is also more accurate in the CPE at $\theta = 0.9$ and 0.95, over all frames and at the final frame, while the two multi-field models do not differ. This ranking emerges early in training: $M_{\phi}$ has the lowest rollout MAE and CPE from the first few tens of epochs onward (main text, Fig. 2f).

The errors grow from the first predicted frame to the last, a little faster at first, without leveling off. At late times $M_{\phi}$ has a slightly lower mean error than the multi-field models, the reverse of the full-sequence ranking (as in Supp Table 4), though the three overlap within one standard deviation; in the paired comparison $M_{\phi}$ is the most accurate at every normalized time (Supp Note 3). The pruned- and full-sequence errors are not directly comparable, since normalized time spans different parts of the trajectory in the two cases and the pruned models start from ground-truth frames of propagation.

# Supp Note 10: Time-normalized errors of fine-tuned models

The null result at the final frame reflects timing, highlighting that the advantage of the history field is confined to early propagation. We track the damage MAE and the CPE at every predicted step, with time normalized for each trajectory from the ground-truth onset of propagation, $\tau(S_T)$ (Eq. (20) of the main text), at 0 to the final frame at 1 (Fig. 10). The mean curves of the three models nearly coincide at this scale, and their differences emerge only trajectory by trajectory.

# Supp Note 11: Fine-tuning resources

Supp Table 5 summarizes the model, data, hardware, software and optimization settings used to fine-tune the six models ($M_{\phi}$, $M_{\phi\boldsymbol{u}}$ and $M_{\phi\mathcal{H}}$, each on full and pruned sequences) reported in the main text. All six models share these settings and differ only in their input fields and trajectories, and in their learning-rate schedules after epoch 150 (Supp Note 12).

# Supp Note 12: Training schedules

Every model was trained for 280 epochs with the schedule of Supp Table 5, ending with the same cool-down over epochs 271–280. Every model was evaluated at epoch 280. The schedules are identical up to epoch 150 and differ after it, as follows.

- Full-sequence and pruned-sequence $M_{\phi}$ and $M_{\phi\boldsymbol{u}}$ were first trained under a 160-epoch plan, with a cool-down over epochs 151–160, and then resumed to epoch 280 at the learning rate of the 280-epoch schedule. Despite this, the loss returned to its previous level within one epoch of resuming, so the episode has no lasting effect.
- Full-sequence $M_{\phi\boldsymbol{u}}$ was started from the checkpoint of an earlier, cancelled run on the same training data, in which each epoch covered the whole training set, so its fine-tuning began with a head start. The validation loss of every run levels off by about epoch 100, well before epoch 280.

# Supp Note 13: Additional rollouts

Supp Figs. 11–15 show arbitrarily chosen sample trajectories, with the MAE and CPE of their rollouts.

**Supp Table 5**: **Resources and settings used to fine-tune Walrus for phase-field fracture.** The same settings were used for all six models; their learning-rate schedules differ after epoch 150 (Supp Note 12).

| Item | Value |
| --- | --- |
| *Model* | |
| Base checkpoint | `polymathic-ai/walrus` (Hugging Face) |
| Parameters | $1.3 \times 10^9$ (all weights fine-tuned) |
| Processor | 40 blocks, hidden width 1408, 16 attention heads |
| Context length $n_{\mathrm{input}}$ | 8 frames |
| Input/output channels | 1 ($M_{\phi}$), 3 ($M_{\phi \boldsymbol{u}}$), 2 ($M_{\phi \mathcal{H}}$) |
| *Data* | |
| Source | Hill et al. phase-field fracture, steel, batch 000 |
| Trajectories | 900 training / 100 validation |
| Spatial grid | $128 \times 128$ |
| Sequence variants | Full and pruned ($\delta_{\mathrm{prune}} = 0.05$) |
| *Hardware and parallelism* | |
| GPUs | 48 NVIDIA A100 (4 per node, 12 nodes) |
| Parallelism | Hybrid sharded data parallel (HSDP) |
| Precision | Training: float16 parameters and reductions (FSDP), bfloat16 autocast; rollouts: fp32 |
| Computing facility | Perlmutter, NERSC |
| Time per epoch† | 15.3 min (13.9 min training, 1.2 min validation, 0.2 min checkpointing) |
| Wall-clock time per model† | ≈71 h (280 epochs) |
| GPU-hours per model† | ≈3,400 (≈855 node-hours) |
| GPU-hours, all six models‡ | ≈20,500 |
| *Software* | |
| Training framework | Walrus with the `walrus-tusk` adapter |
| *Optimization* | |
| Loss | Normalized-increment MAE, $\lambda = 100$ |
| Optimizer | AdamW, weight decay $10^{-4}$, $\epsilon = 10^{-10}$ |
| Peak learning rate | $3 \times 10^{-4}$ |
| Schedule | Linear warm-up from $0.1\times$ peak (10 epochs), inverse-sqrt decay, cool-down to $10^{-3}\times$ peak (final 10 epochs); differences after epoch 150: Supp Note 12 |
| Batch | 1 sample/GPU, 2 accumulation steps, global batch 96 |
| Gradient clipping | Global norm 10 |
| Stochastic depth | 0.05 |
| Samples per epoch | 512 per GPU, 24,576 total (256 optimizer steps) |
| Epochs | 280 (final-epoch checkpoint evaluated) |

†Measured for the full-sequence $M_{\phi \mathcal{H}}$ run. ‡Estimated by assuming the same per-epoch time for all six models.

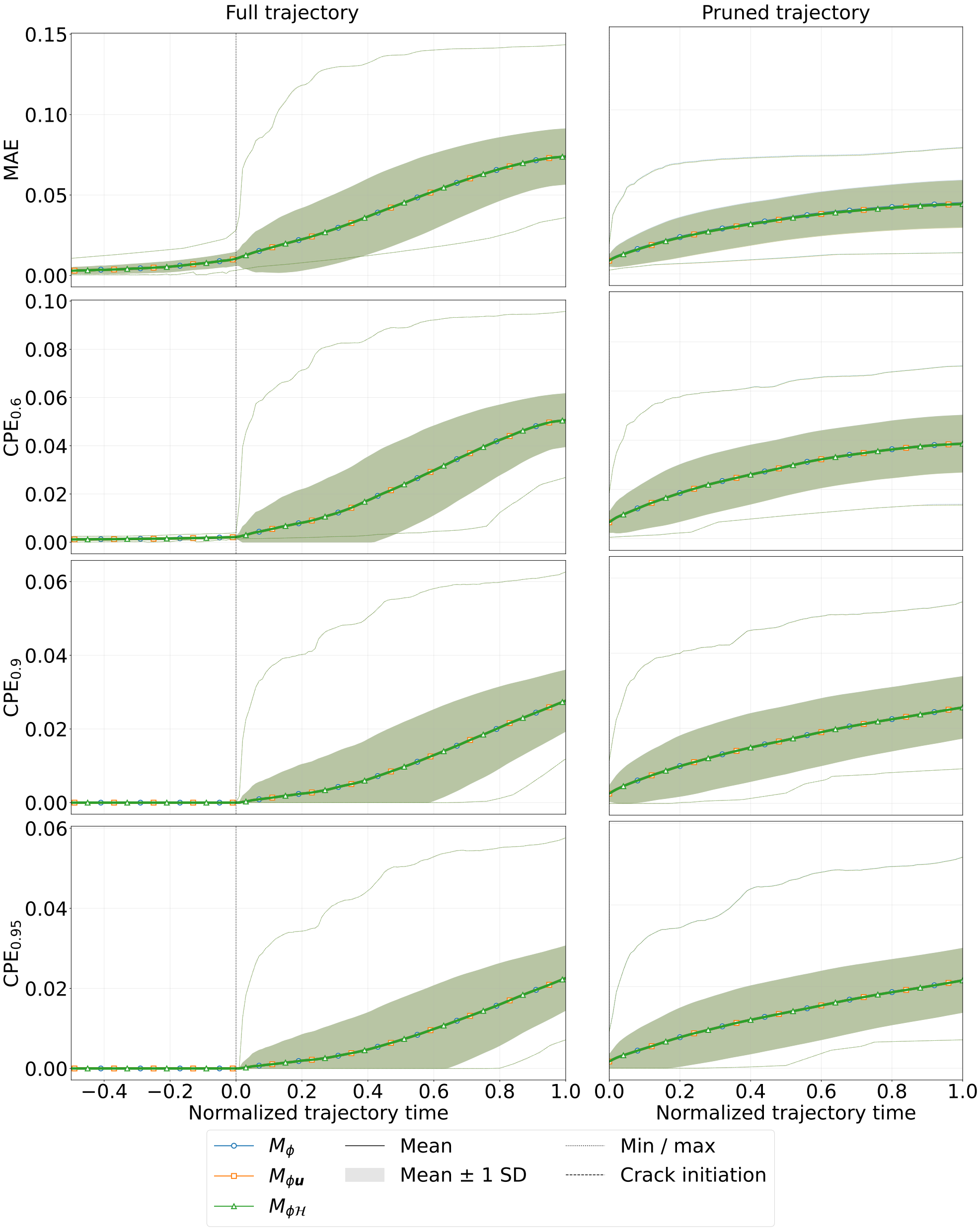


**Supp Fig. 5**: **Rollout error of the pretrained checkpoint with newly initialized field embeddings.** Rollout errors with respect to time step obtained by extending the base pretrained Walrus checkpoint with additional field embeddings initialized using the standard weight-initialization procedure. No additional training is performed. The left and right columns show full-trajectory and pruned-trajectory inference, respectively. Rows report the mean absolute error (MAE) and crack path error (CPE) at thresholds 0.6, 0.9, and 0.95. Results are shown for $M_{\phi}$, $M_{\phi \boldsymbol{u}}$, and $M_{\phi \mathcal{H}}$. Solid lines denote the trajectory-averaged error, shaded regions denote one standard deviation, and dotted lines show the minimum and maximum across trajectories. The vertical dashed line marks the onset of propagation. This experiment provides a control for adding new physical fields to the pretrained architecture without learning their embedding weights.

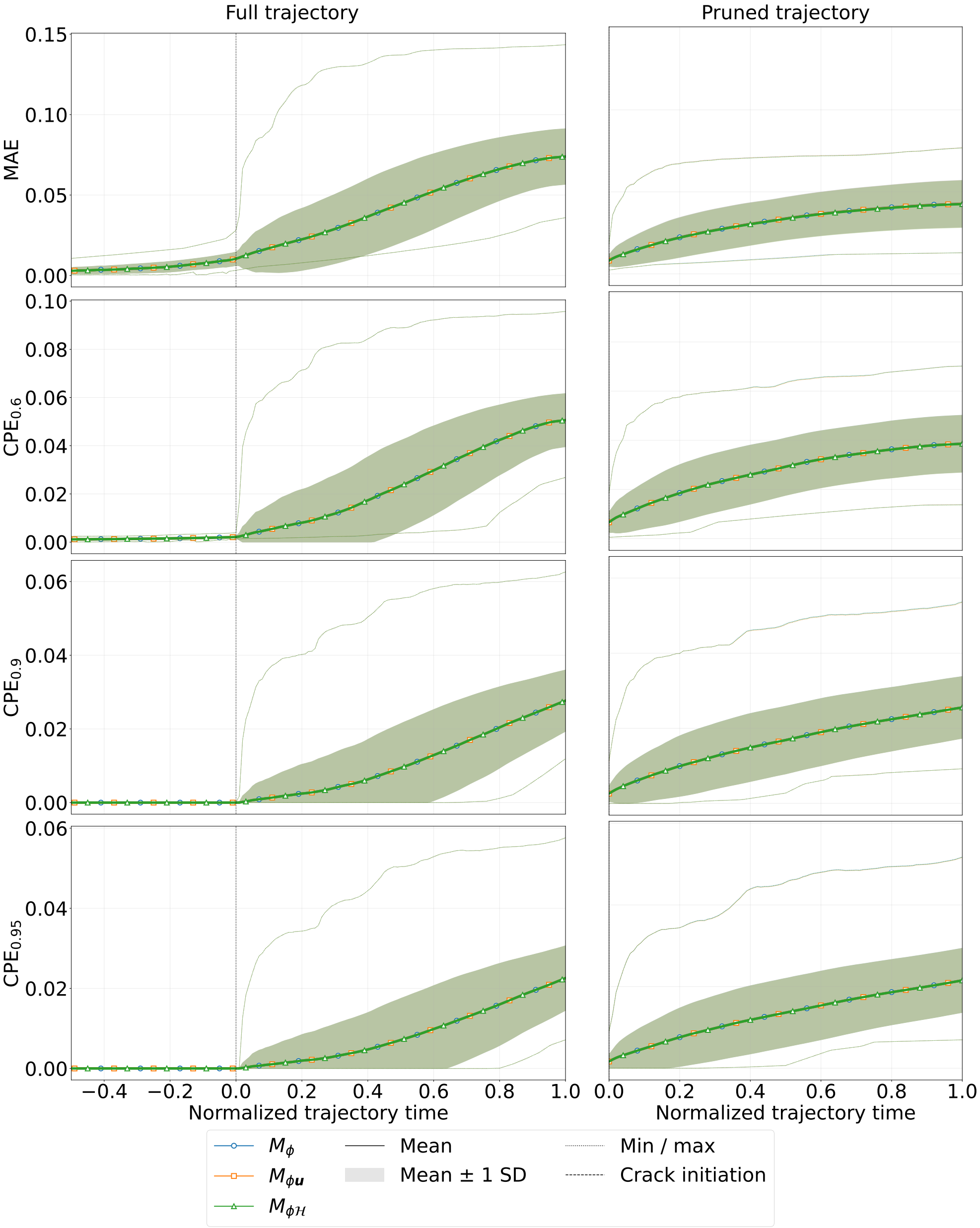


**Supp Fig. 6**: **Rollout error of the pretrained checkpoint with field embeddings transplanted from the fine-tuned models.** Rollout errors with respect to time step obtained by extending the base pretrained WALRUS checkpoint with field-specific embedding layers whose weights are transplanted from the corresponding fine-tuned models. All remaining parameters are retained from the base pretrained checkpoint, and no additional training is performed. The left and right columns show full-trajectory and pruned-trajectory inference, respectively. Rows report the mean absolute error (MAE) and crack path error (CPE) at thresholds 0.6, 0.9, and 0.95. Results are shown for $M_{\phi}$, $M_{\phi \boldsymbol{u}}$, and $M_{\phi \mathcal{H}}$. Solid lines denote the trajectory-averaged error, shaded regions denote one standard deviation, and dotted lines show the minimum and maximum across trajectories. The vertical dashed line marks the onset of propagation. This experiment isolates the contribution of the learned field-specific embeddings while keeping the remainder of the pretrained architecture unchanged.

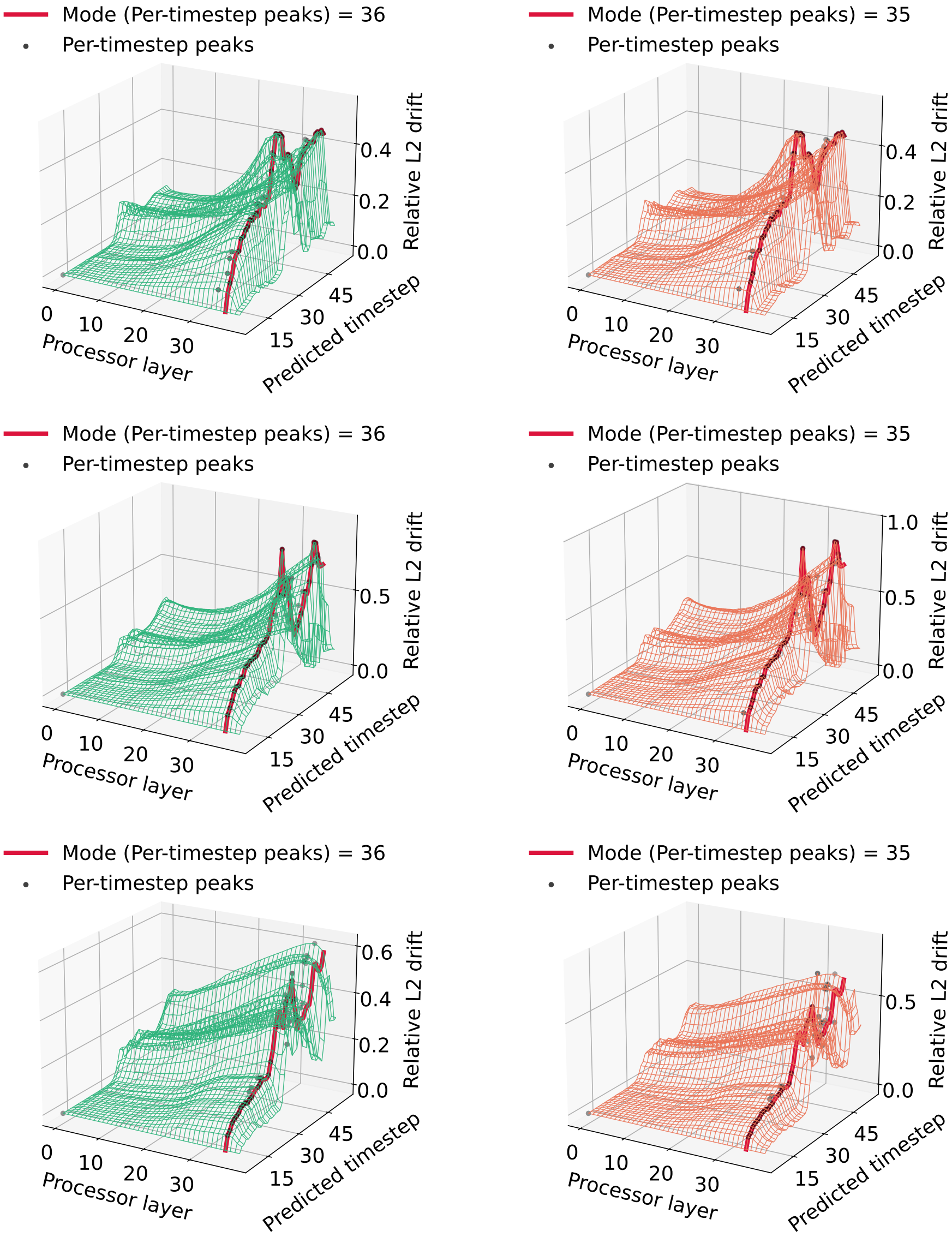


**Supp Fig. 7**: **Layer- and time-resolved latent drift for the three field sets.** Relative latent drift for $M_{\phi\mathcal{H}}$ (top), $M_{\phi}$ (middle), and $M_{\phi\boldsymbol{u}}$ (bottom). Each row compares autoregressive and teacher-forced representations across processor blocks and predicted timesteps. Black markers denote the block with maximum drift at each timestep, while the red line highlights the most frequently selected peak block for that model.

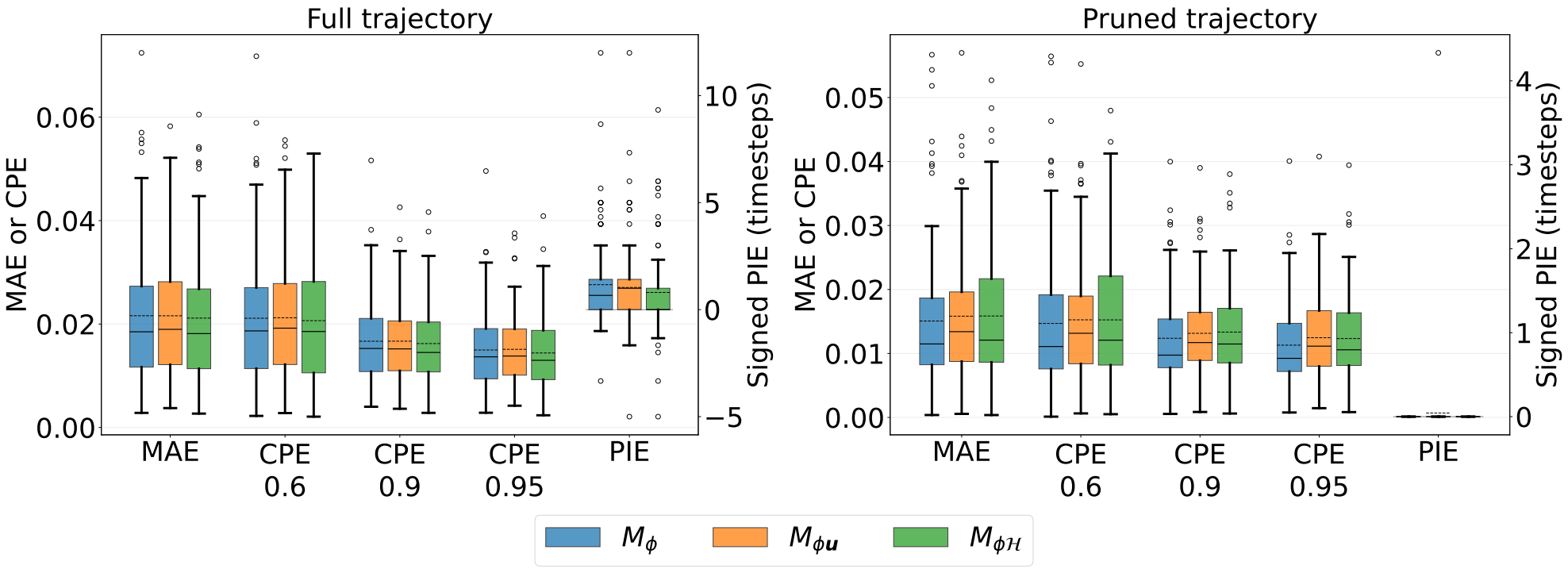


**Supp Fig. 8**: **Distributions of the final-frame error over the held-out trajectories.** Box plots of the MAE, the crack path error at thresholds 0.6, 0.9 and 0.95, and the signed propagation instant error (PIE, right axis; positive values are late predictions) for the full- and pruned-sequence trajectories. Boxes span the interquartile range with the median (solid) and mean (dashed); whiskers extend to $1.5 \times \text{IQR}$ and points beyond are outliers. Each per-trajectory value is the mean over three rollouts. Color denotes the field set: damage only, damage and displacement, and damage and history.

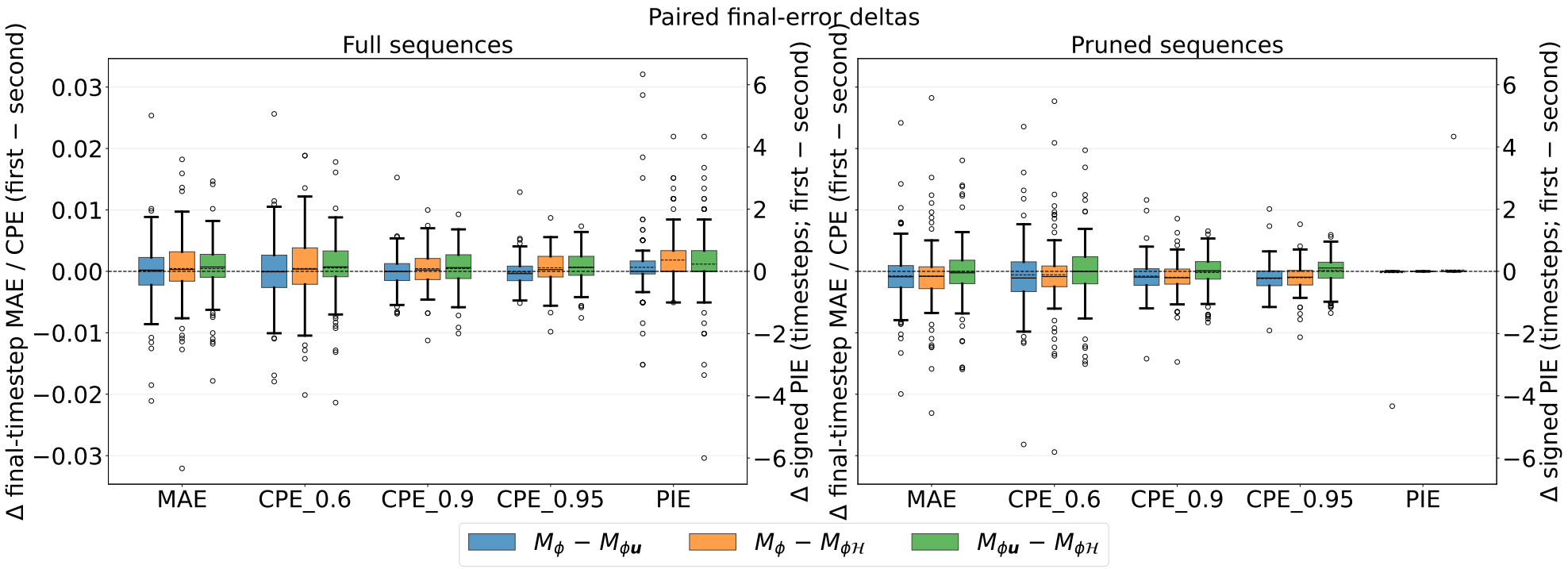


**Supp Fig. 9**: **Paired differences in final-frame error between field sets.** For each of the 100 held-out trajectories, the difference in error between two models is computed and shown as a box plot, for the full-sequence (left) and pruned-sequence (right) regimes and for the MAE, the crack path error at thresholds 0.6, 0.9 and 0.95, and the signed propagation instant error (PIE, right axis). Color denotes the pair: $M_{\phi}$ minus $M_{\phi \boldsymbol{u}}$, $M_{\phi}$ minus $M_{\phi \mathcal{H}}$, and $M_{\phi \boldsymbol{u}}$ minus $M_{\phi \mathcal{H}}$. For the MAE and CPE, a positive value indicates that the first model has the larger error; for the signed PIE, it indicates that the first model predicts the onset of propagation later. The dashed line marks zero.

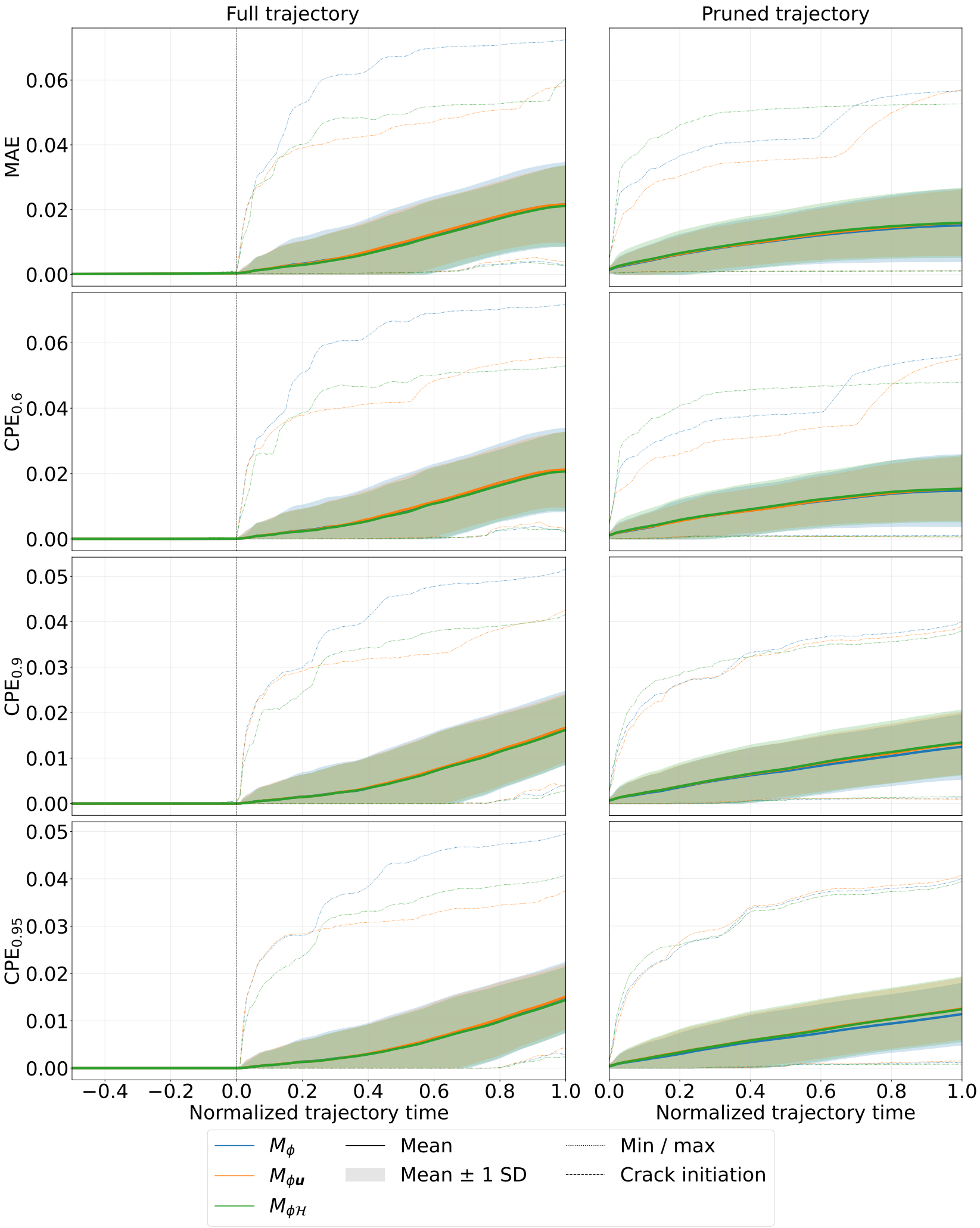


**Supp Fig. 10**: **Rollout error against normalized time.** Per-time-step error over the autoregressive rollout for the full-sequence (left) and pruned-sequence (right) regimes, with the MAE and the crack path error at thresholds 0.6, 0.9 and 0.95 in successive rows. Time is normalized for each trajectory such that 0 marks the ground-truth onset of propagation (vertical dashed line in the full-sequence panels, “crack initiation” in the legend) and 1 is the final frame. Negative times on the full-sequence axis are the loading stage. The pruned sequences begin at the onset. Solid curves are the mean over the 100 held-out trajectories, shaded bands are $\pm 1$ standard deviation, and dotted curves are the minimum and maximum. Color denotes the field set: damage only, damage and displacement, and damage and history.

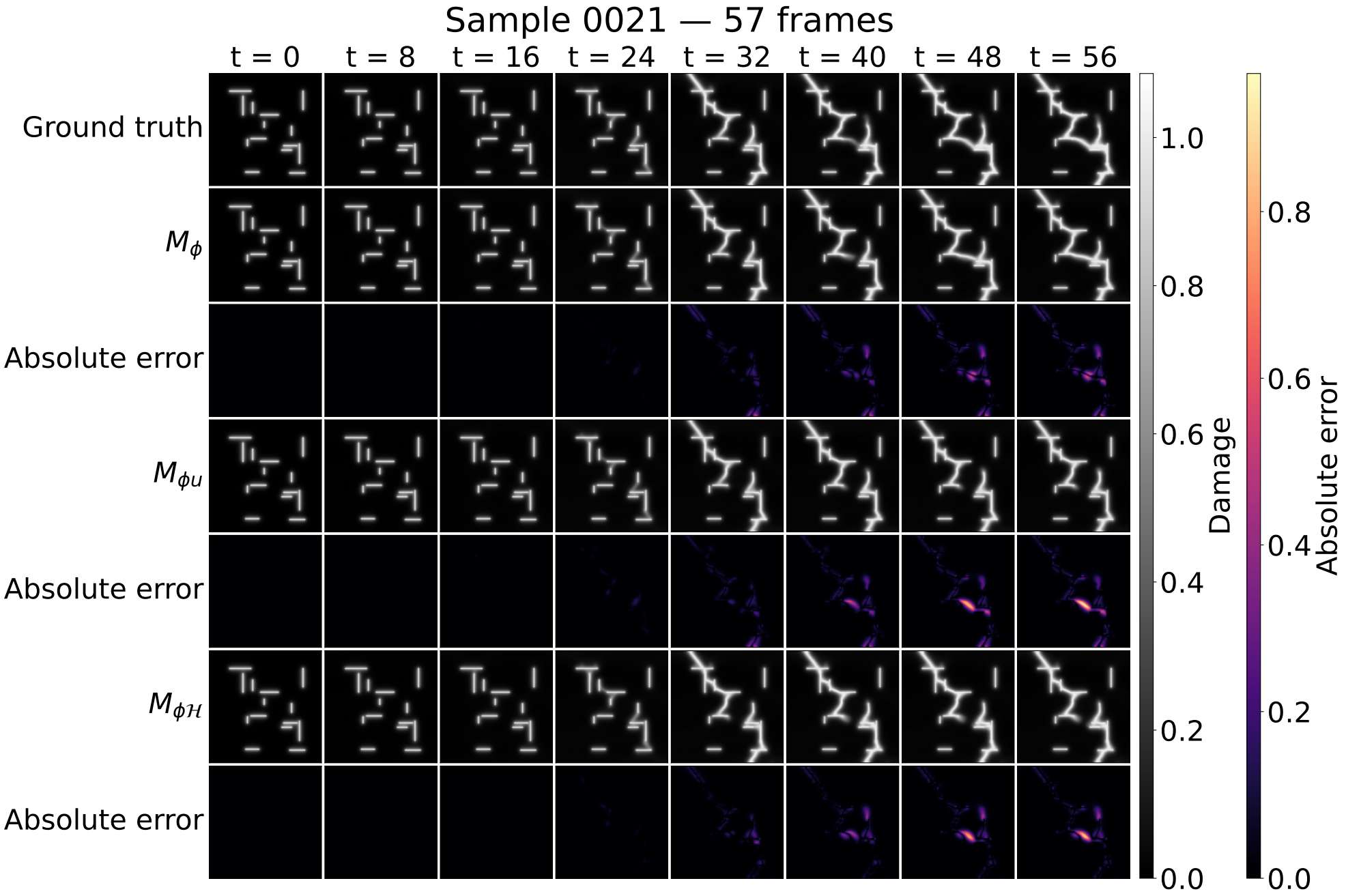


**Supp Fig. 11**: **Autoregressive rollout, full-sequence validation sample 21.** Columns are successive time steps; rows show the ground-truth damage field and the predictions of the damage-only ($M_{\phi}$), damage-and-displacement ($M_{\phi \boldsymbol{u}}$), and damage-and-history ($M_{\phi \mathcal{H}}$) models, each prediction followed by its absolute error against the ground truth.

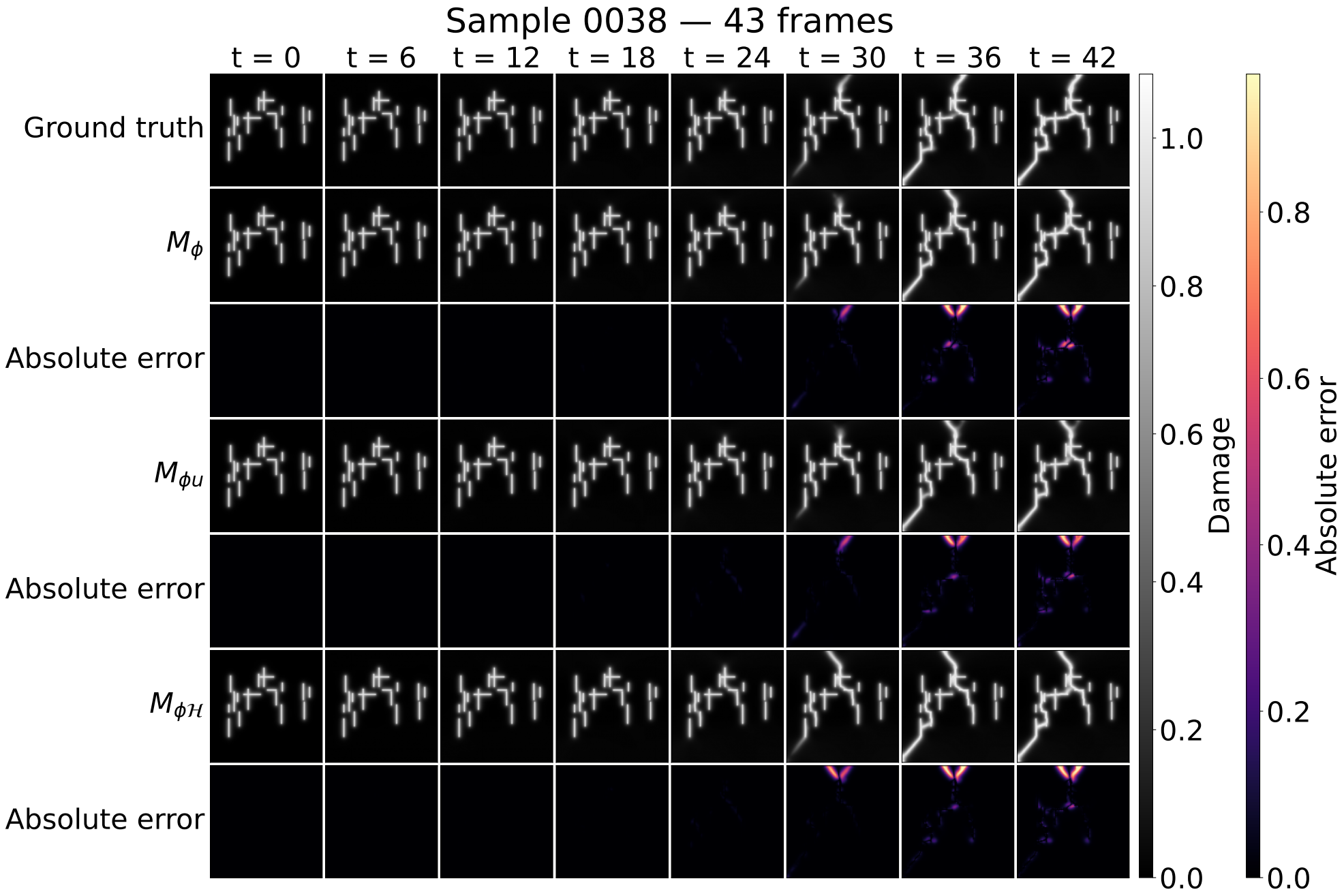


**Supp Fig. 12**: **Autoregressive rollout, full-sequence validation sample 38.** Layout as in Supp Fig. 11.

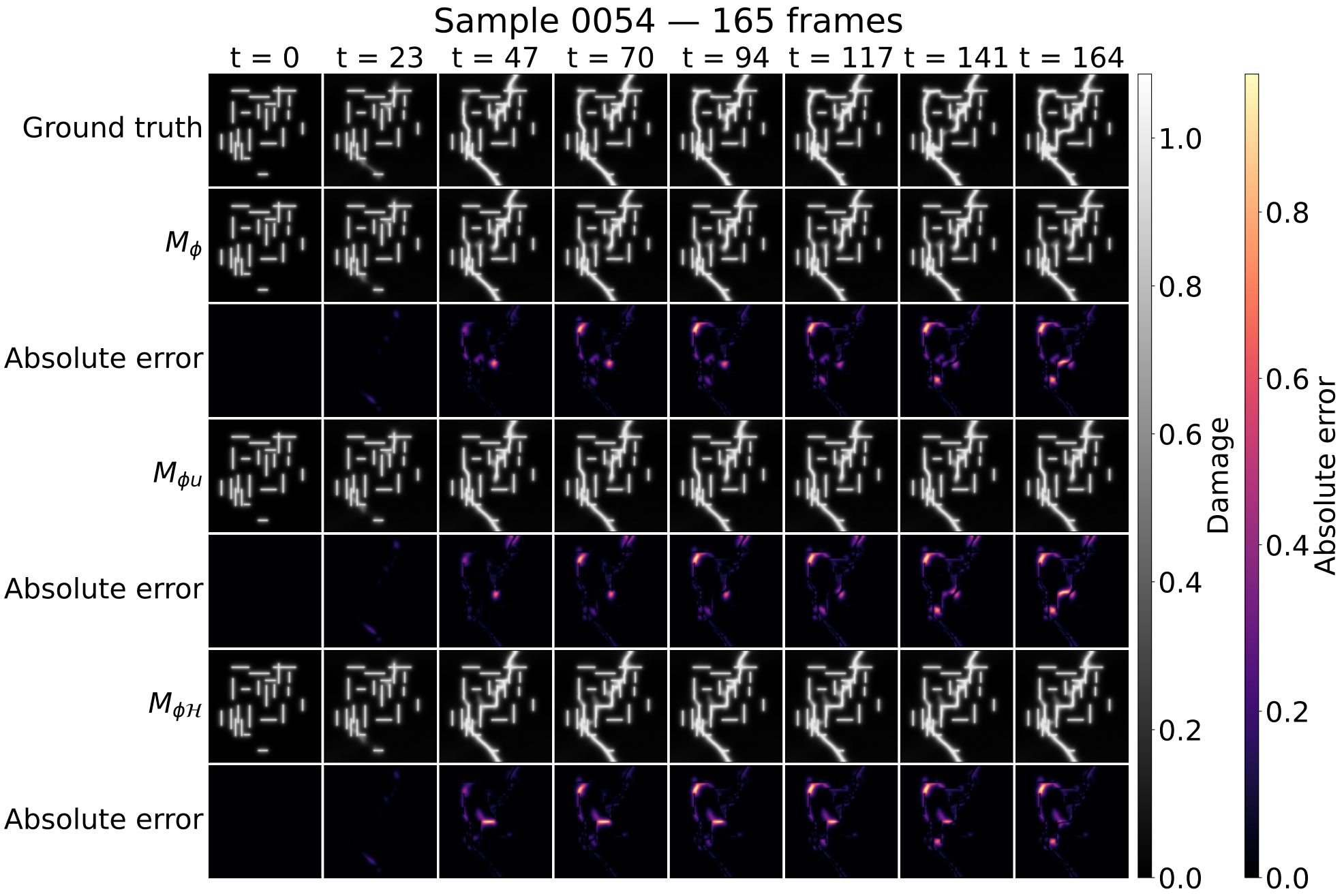


**Supp Fig. 13**: **Autoregressive rollout, full-sequence validation sample 54.** Layout as in Supp Fig. 11.

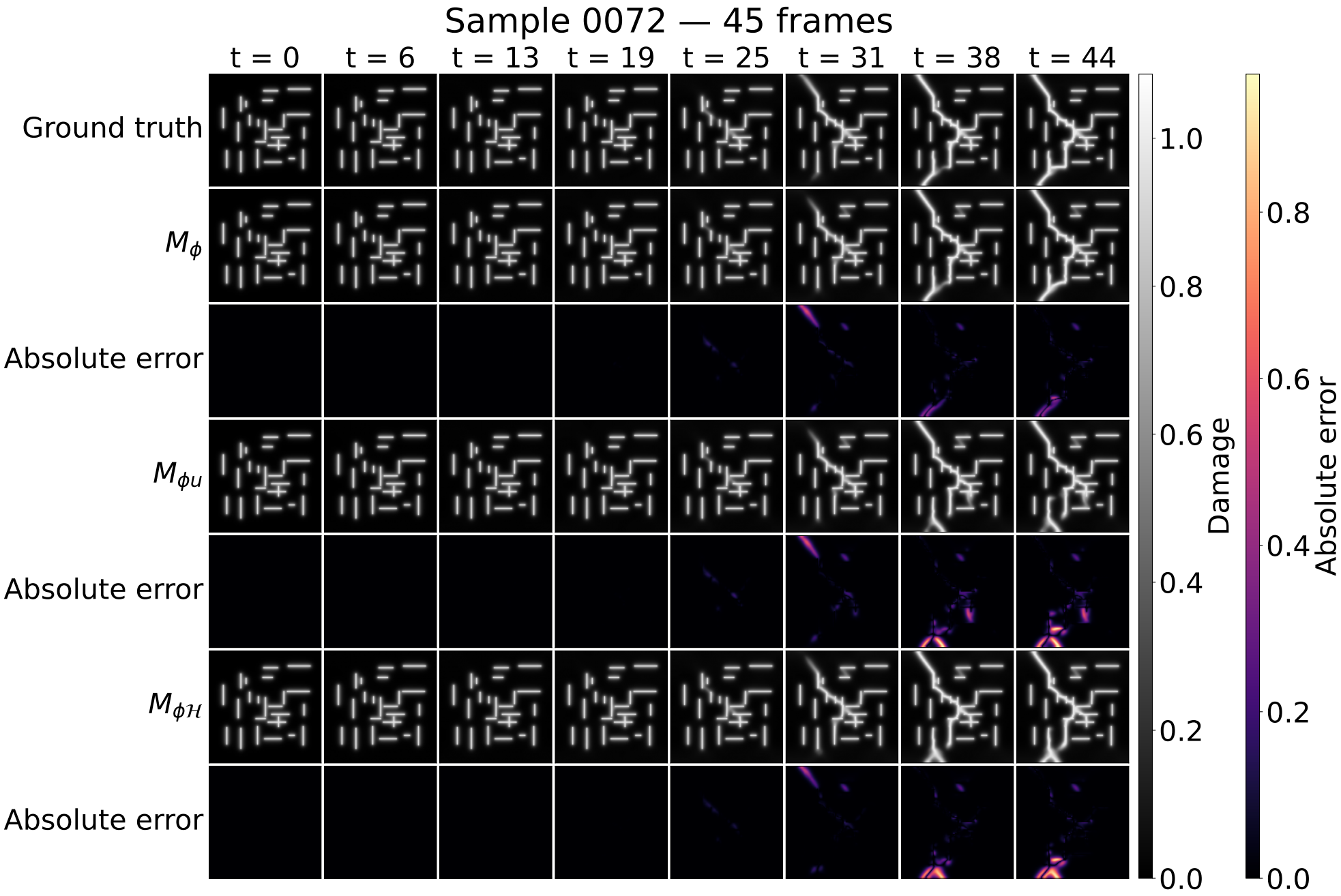


**Supp Fig. 14**: **Autoregressive rollout, full-sequence validation sample 72.** Layout as in Supp Fig. 11.

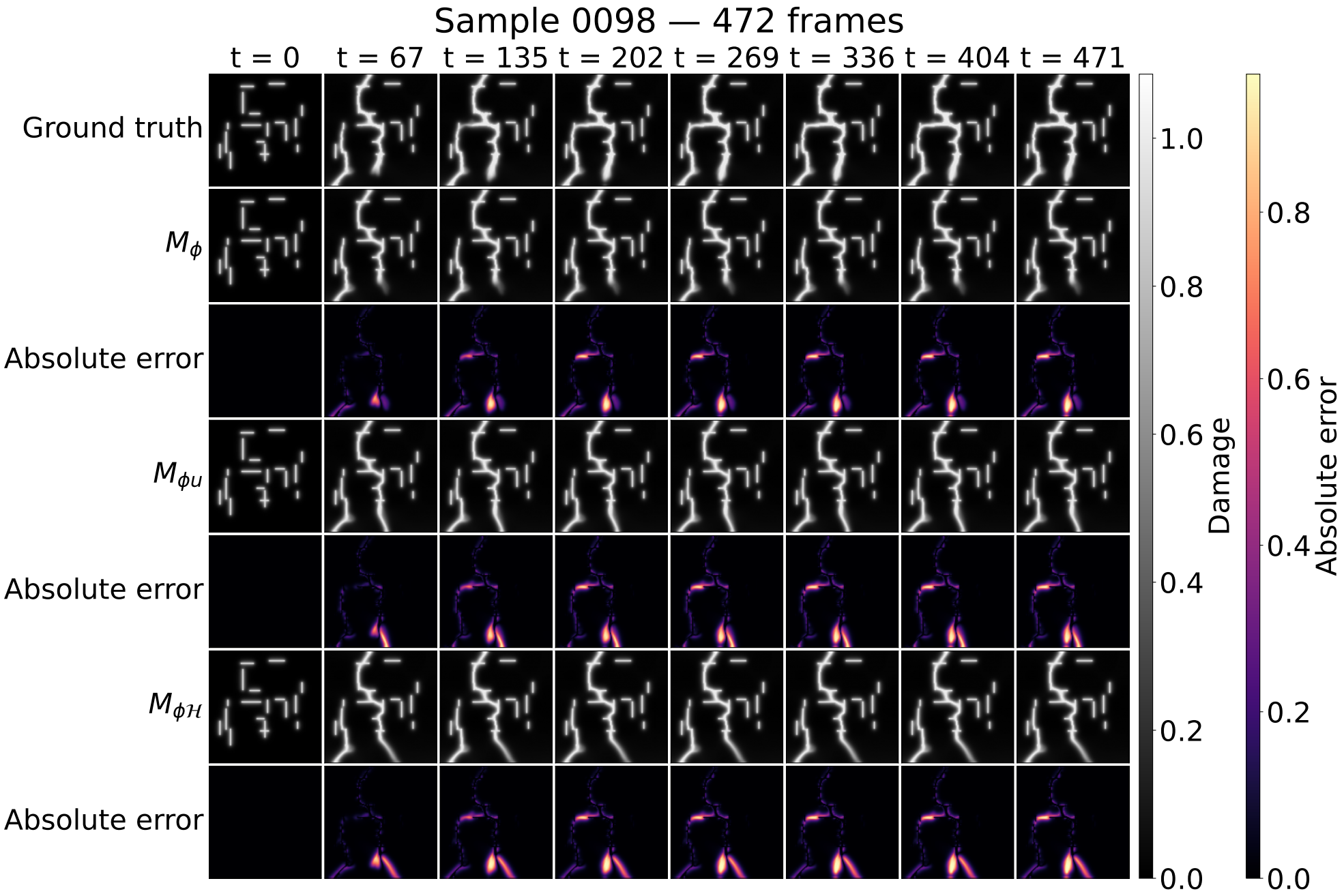


**Supp Fig. 15**: **Autoregressive rollout, full-sequence validation sample 98.** Layout as in Supp Fig. 11.


\end{document}